\documentclass[fleqn,usenatbib]{mnras}

\usepackage{newtxtext,newtxmath}
\usepackage[T1]{fontenc}

\DeclareRobustCommand{\VAN}[3]{#2}
\let\VANthebibliography\thebibliography
\def\thebibliography{\DeclareRobustCommand{\VAN}[3]{##3}\VANthebibliography}

\usepackage{graphicx}	% Including figure files
\usepackage{amsmath,bm,booktabs}

\newcommand{\lya}{Ly{\ensuremath{\alpha}} }
\newcommand{\HI}{\ensuremath{\textrm{H} \, \textsc{i}}}
\newcommand{\HII}{\ensuremath{\textrm{H} \, \textsc{ii}}}
\newcommand{\HeI}{\ensuremath{\textrm{He} \, \textsc{i}}}
\newcommand{\HeII}{\ensuremath{\textrm{He} \, \textsc{ii}}}
\newcommand{\HeIII}{\ensuremath{\textrm{He} \, \textsc{iii}}}
\newcommand{\bs}{\bm{s}}
\newcommand{\dd}{\mathrm{d}}
\newcommand{\Fbar}{\bar F}

\title[\texttt{platypus}: \lya Field Level Inference]{\texttt{platypus}: Cosmological Field Level Inference and Rapid Mock Generation for the Ly$\alpha$ Forest}

\author[B. Horowitz et al.]
{
Benjamin Horowitz$^{1,2,3}$\thanks{E-mail: bahorowitz@lbl.gov}, Kentaro Nagamine$^{4,5,6,7,8}$, Khee-Gan Lee$^{1,2}$, Yuri Oku$^{4}$
\\
$^{1}$Kavli IPMU (WPI), UTIAS, The University of Tokyo, Kashiwa, Chiba 277-8583, Japan \\
$^{2}$Center for Data-Driven Discovery, Kavli IPMU (WPI), UTIAS, The University of Tokyo, Kashiwa, Chiba 277-8583, Japan\\
$^{3}$Lawrence Berkeley National Lab, 1 Cyclotron Road, Berkeley, CA 94720, USA\\
$^{4}$Theoretical Astrophysics, Department of Earth and Space Science, Graduate School of Science, The University of Osaka, \\1-1 Machikaneyama, Toyonaka, Osaka, 560-0043, Japan\\
$^{5}$Theoretical Joint Research, Forefront Research Center, The University of Osaka, Toyonaka, Osaka 560-0043, Japan\\
$^{6}$Kavli IPMU (WPI), UTIAS, The University of Tokyo, Kashiwa, Chiba 277-8583, Japan\\
$^{7}$Department of Physics and Astronomy, University of Nevada, Las Vegas, 4505 S. Maryland Pkwy, Las Vegas, NV 89154-4002, USA\\
$^{8}$Nevada Center for Astrophysics, University of Nevada, Las Vegas, 4505 S. Maryland Pkwy, Las Vegas, NV 89154-4002, USA
}

\date{Accepted XXX. Received YYY; in original form ZZZ}

\pubyear{\the\year{}}

\begin{document}
\label{firstpage}
\pagerange{\pageref{firstpage}--\pageref{lastpage}}
\maketitle

\begin{abstract}

We introduce \texttt{platypus}, a fast, fully differentiable model of the \lya forest absorption for mock generation and field-level inference. The model paints gas density and temperature at the field level, computes the neutral-hydrogen abundance, and explicitly integrates the redshift-space optical depth, including peculiar velocities and thermal broadening. Implemented in JAX, it connects fast particle-mesh matter-field dynamics to absorption spectra through a compact set of calibrated gas parameters. Against phase-matched Nyx hydrodynamical simulations, \texttt{platypus} reduces the flux-field mean-squared error relative to the fluctuating Gunn--Peterson approximation (FGPA) by factors of $3.3$ at $z=3$ and $\sim5$ at $z=2$ on a $512^3$ mesh. We further demonstrate \texttt{platypus} on IllustrisTNG and CROCODILE simulations, showing improved flux statistics. Relative to the FGPA forward model, the \texttt{platypus}-based reconstruction preserves more small-scale power and phase information while maintaining comparable large-scale recovery. Finally, we use \texttt{platypus} as a painting method in a full explicit field-level inference pipeline, providing proof-of-concept cosmological constraints at the pixel level from mock \lya observables from a full hydrodynamical simulation. These results show that retaining the physics of peculiar velocity and thermal broadening improves both forward predictions and reconstruction within a common differentiable framework.

\end{abstract}

\begin{keywords}
galaxies : absorption lines -- intergalactic medium
\end{keywords}

%%%%%%%%%%%%%%%%%%%%%%%%%%%%%%%%%%%%%%%%%%%%%%%%%%

%%%%%%%%%%%%%%%%% BODY OF PAPER %%%%%%%%%%%%%%%%%%

\section{Introduction}
\label{sec:introduction}

The Ly$\alpha$ forest has emerged as a cornerstone of modern cosmology and astrophysics. First recognized in quasar spectra more than fifty years ago, it is now understood as the imprint of mildly overdense, photoionized hydrogen gas in the intergalactic medium (IGM). On large scales, the forest traces the underlying dark matter density field and thereby encodes information about the growth of structure in the Universe. Statistical analyses of the forest---such as Baryon Acoustic Oscillations and small-scale power---have been used to constrain the amplitude of matter fluctuations, neutrino masses, and warm dark matter scenarios \citep{croft1998, 2005ApJ...635..761M, 2013PhRvD..88d3502V}.

On smaller scales, the forest probes the thermal and ionization history of the IGM. Its statistical properties are sensitive to the timing and nature of hydrogen and helium reionization, as well as to the thermal feedback from galaxies and active galactic nuclei. Measurements of the line widths, flux PDF, and small-scale power have been used to infer the temperature--density relation of the IGM and its evolution across cosmic time \citep{2011MNRAS.410.1096B,lee:2015PDF,walther2019}. The forest also encodes signatures of feedback-driven winds and metal enrichment, thereby providing a bridge between large-scale cosmology and galaxy formation physics.

In recent years, massive spectroscopic surveys such as BOSS and eBOSS have elevated the Ly$\alpha$ forest into a precision large-scale structure probe. By measuring correlations across thousands of quasar sightlines, these surveys have mapped out the three-dimensional distribution of neutral hydrogen at redshifts $z \sim 2$--3, enabling the detection of baryon acoustic oscillations (BAO) in the forest \citep{2017A&A...603A..12B, 2021PhRvD.103h3533A}. The DESI survey is now extending these measurements to a substantially larger quasar sample, tightening the statistical requirements on forward models of the forest and broadening the range of applications for Ly$\alpha$ large-scale structure analyses \citep{desi2016}. 

Beyond one-dimensional absorption along individual quasar sightlines, recent surveys have begun to exploit the technique of Ly$\alpha$ tomography, which uses dense grids of background sources to reconstruct the three-dimensional structure of the IGM. The pioneering CLAMATO survey achieved the first tomographic maps of large-scale structure at $z\sim2$--3 by combining hundreds of faint background galaxies and quasars over $\sim 1$ deg$^2$ \citep{Lee2017,2022ApJS..263...27H}. More recently, the LATIS survey extended this effort with deeper coverage and higher source densities, enabling detailed studies of the relationship between galaxies and the cosmic web \citep{newman2020,Newman:2025}. Looking ahead, the PFS-Galaxy Evolution program on Subaru will dramatically increase the number of sightlines available for tomography, opening the possibility of mapping the IGM over tens of square degrees with sufficient resolution to study cosmic environments, galaxy--IGM interactions, and even the topology of reionization \citep{pfs-greene_2022}. These efforts establish Ly$\alpha$ tomography as a powerful complement to traditional forest statistics, offering a direct window into the three-dimensional cosmic web.

The combination of cosmological reach and astrophysical sensitivity makes the Ly$\alpha$ forest uniquely powerful, but it also demands accurate forward models that can bridge theory and observation across a wide dynamic range. To date, the most reliable predictions have come from cosmological hydrodynamical simulations, which self-consistently evolve dark matter and baryons under gravity, gas dynamics, and radiative processes. Such simulations capture the complex interplay between the density field, the thermal state of the intergalactic medium, and the (possibly varying) ionizing ultraviolet background that shapes the absorption features. They also allow explicit treatment of key astrophysical processes relevant for the forest, such as photoheating during reionization, collisional cooling, and the propagation of galactic or AGN-driven winds into the IGM. Because the forest encodes both large-scale clustering and small-scale line broadening, simulations must achieve high resolution while spanning cosmological volumes, making them computationally intensive. Despite this cost, hydrodynamical simulations such as \texttt{Nyx} \citep{2013nyx}, IllustrisTNG \citep{2019ComAC...6....2N}, and CROCODILE \citep{Oku22,Oku24} remain the standard against which analytic models and approximations are calibrated, providing the essential link between observed flux statistics and the underlying cosmological and astrophysical parameters. Conditional generative (i.e. machine learning) based painting methods trained on hydrodynamical simulations \citep{2022ApJ...929..160H,2022ApJ...941...42H,2025arXiv251019224H} can provide extremely accurate mappings, but require apriori assumptions on the underlying hydrodynamical model.

This motivates an intermediate class of models that are substantially cheaper than hydrodynamics, but sufficiently physical to preserve the field-level structure that is lost when the forest is reduced to a local density-to-flux mapping while maintaining generalization \citep{2022Sinigaglia,2024Sinigaglia}. The central insight motivating this work is that Ly$\alpha$ absorption is intrinsically a redshift-space, line-of-sight observable. Peculiar velocities and thermal motions do not merely perturb an already-defined flux field; they enter the optical-depth integral that produces the observable itself. We therefore retain this integral explicitly and replace the expensive hydrodynamical evolution with a small set of differentiable mappings from matter density to baryon density, temperature, and neutral fraction. We refer to the resulting model as \texttt{platypus}.

Beyond forward modeling, we test whether the same prescription supports inference of the underlying matter field and its physical parameters. For this, we want to be able to explore the combined parameter space of both initial conditions (i.e. early universe fluctuations) and astrophysical/cosmological model parameters. For this high-dimensional inference, we want to use differentiable models which leverage modern machine learning libraries (such as \texttt{JAX}) for end-to-end differentiation. We show that \texttt{platypus} naturally fits into existing frameworks for initial-condition reconstruction (the \texttt{TARDIS} method \citep{2019TARDIS,2021TARDISII}) and further show that we can jointly sample the initial-condition amplitudes, cosmological parameters, and IGM painting parameters. This hierarchical problem involves $\mathcal{O}(10)$ physical parameters and millions of initial-condition amplitudes/phases. Previous applications have focused on regimes where bias models accurately describe the observables \citep{2022Sinigaglia,2025JCAP...12..039S}; fitting a hydrodynamical target instead directly tests the consequences of model misspecification \citep{2022arXiv221114788H}.

%The goals of this paper are threefold:
%\begin{enumerate}
%    \item Implement an efficient, differentiable JAX calculation of the line-of-sight Lyman-$\alpha$ optical depth (Sec.~\ref{subsec:LyaForest}).
 %   \item Calibrate a compact physical painting model against hydrodynamical flux fields across numerical methods, redshifts, and resolutions, using the FGPA as a baseline (Secs.~\ref{sec:models}--\ref{sec:calibration}).
  %  \item Test whether improved forward modeling translates into more accurate MAP reconstruction and viable joint cosmological and astrophysical inference (Secs.~\ref{sec:tardis} and \ref{sec:fli}).
%\end{enumerate}
%We assess these goals with a common set of field-space, Fourier-space, and one-point diagnostics, defined in Sec.~\ref{subsec:metrics}. These distinguish recovery of fluctuation amplitudes from recovery of the phases needed for mock generation and reconstruction. Section~\ref{sec:simulations} describes the hydrodynamical reference simulations, and Sec.~\ref{sec:conclusions} discusses the resulting capabilities and limitations.

In this paper, we develop an efficient, differentiable JAX implementation of the line-of-sight Ly$\alpha$ optical-depth calculation (Sec.~\ref{subsec:LyaForest}) and combine it with a compact physical model for painting gas properties onto matter fields (Sec.~\ref{sec:models}). We calibrate and test this model against hydrodynamical simulations spanning different numerical methods, redshifts, and resolutions, using the FGPA as a baseline (Secs.~\ref{sec:simulations}--\ref{sec:calibration}). We then investigate whether improvements in forward-model accuracy translate into more accurate maximum a posteriori reconstruction of the initial density field (Sec.~\ref{sec:tardis}) and enable joint inference of cosmological and astrophysical parameters (Sec.~\ref{sec:fli}). Throughout, we use complementary field-space, Fourier-space, and one-point diagnostics (Sec.~\ref{subsec:metrics}) to assess both the statistical properties of the predicted flux and its correspondence with the reference structures, distinguishing agreement in fluctuation amplitudes from recovery of Fourier phases. We discuss the model's capabilities, limitations, and possible extensions in Sec.~\ref{sec:conclusions}.

\section{Methods}
\label{sec:methods}

\subsection{Notation and forward-model components}
\label{subsec:notation}

We write the matter overdensity as $\delta=\rho_m/\bar\rho_m-1$ and the line-of-sight peculiar velocity as $v_\parallel$. The gas fields are the baryon density $\rho_b$, temperature $T$, and neutral-hydrogen number density $n_{\HI}$. Their line-of-sight integration gives the dimensionless optical depth $\tau$ and transmitted flux
\begin{equation}
    F(\bm x)=F_c\exp[-\tau(\bm x)],\qquad \Fbar=\langle F\rangle,
    \label{eq:flux_transform}
\end{equation}
where $F_c$ is the spectra continuum level.
Unless stated otherwise, spatial coordinates and smoothing lengths are comoving, $v_\parallel$ is a physical peculiar velocity, and $n_{\HI}$ is a proper number density. We use $F_{\rm model}$ and $F_{\rm ref}$ for model and hydrodynamical reference flux fields, and $\mathbf d$ for noisy, sampled data. The painting parameters are collected in $\bphi$, while $\btheta$ denotes cosmological parameters. In the inverse problems, $\bs$ denotes the initial-condition amplitudes and $\delta_{\rm L}$ the associated linear density field; their prior coordinates are specified separately for MAP reconstruction (Sec.~\ref{subsec:tardis_overview}) and joint sampling (Sec.~\ref{subsec:priors}).

The calculation has three stages: a density field realization supplies $(\delta,v_\parallel)$; the painting model supplies $(\rho_b,T)$; and the ionization and line-of-sight calculation supplies $F$. Section~\ref{subsec:LyaForest} describes the last stage, and Sec.~\ref{sec:models} specifies the fast approximations used for the first two.

\begin{figure*}
    \centering
    \includegraphics[width=0.99\linewidth]{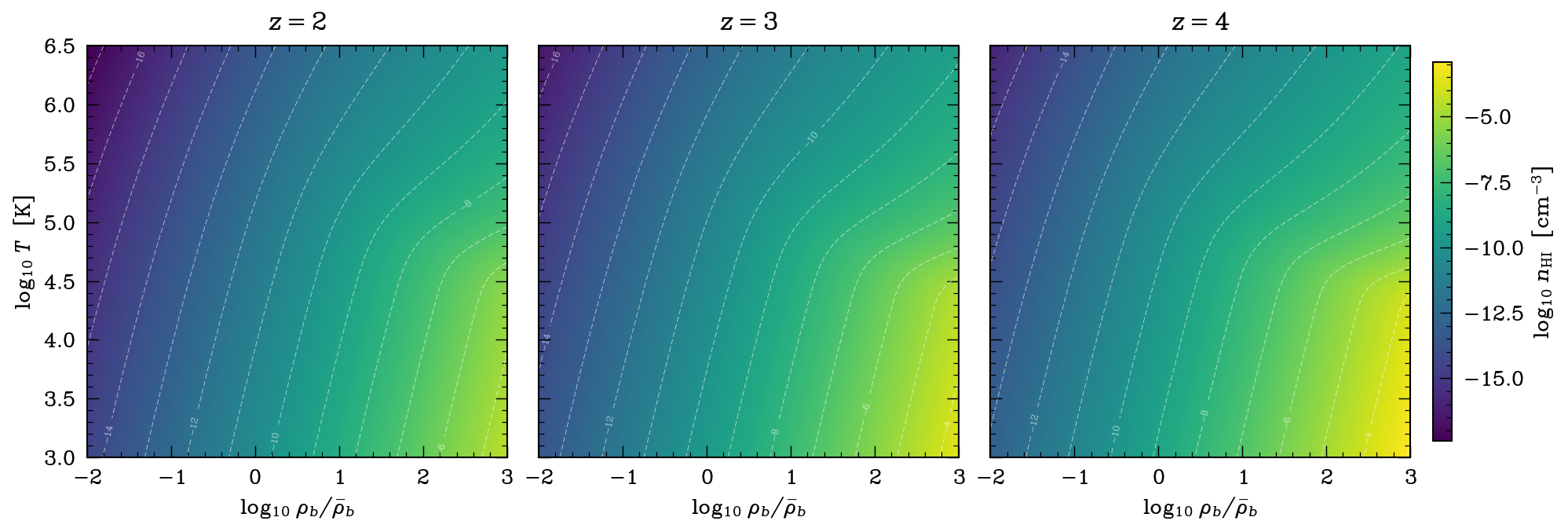}
    \caption{Equilibrium neutral-hydrogen density returned by the precomputed \textsc{Gimlet} ionization solver as a function of baryon density and temperature at $z=2$, 3, and 4, using the ``middle'' ultraviolet-background model of \citet{2017ApJ...837..106O}. The strong curvature of the contours illustrates why a single density power law cannot capture the full density--temperature dependence of the neutral fraction over the dynamic range relevant to the forest.}
    \label{fig:eos_nhi}
\end{figure*}

\begin{figure}
    \centering
    \includegraphics[width=0.99\linewidth]{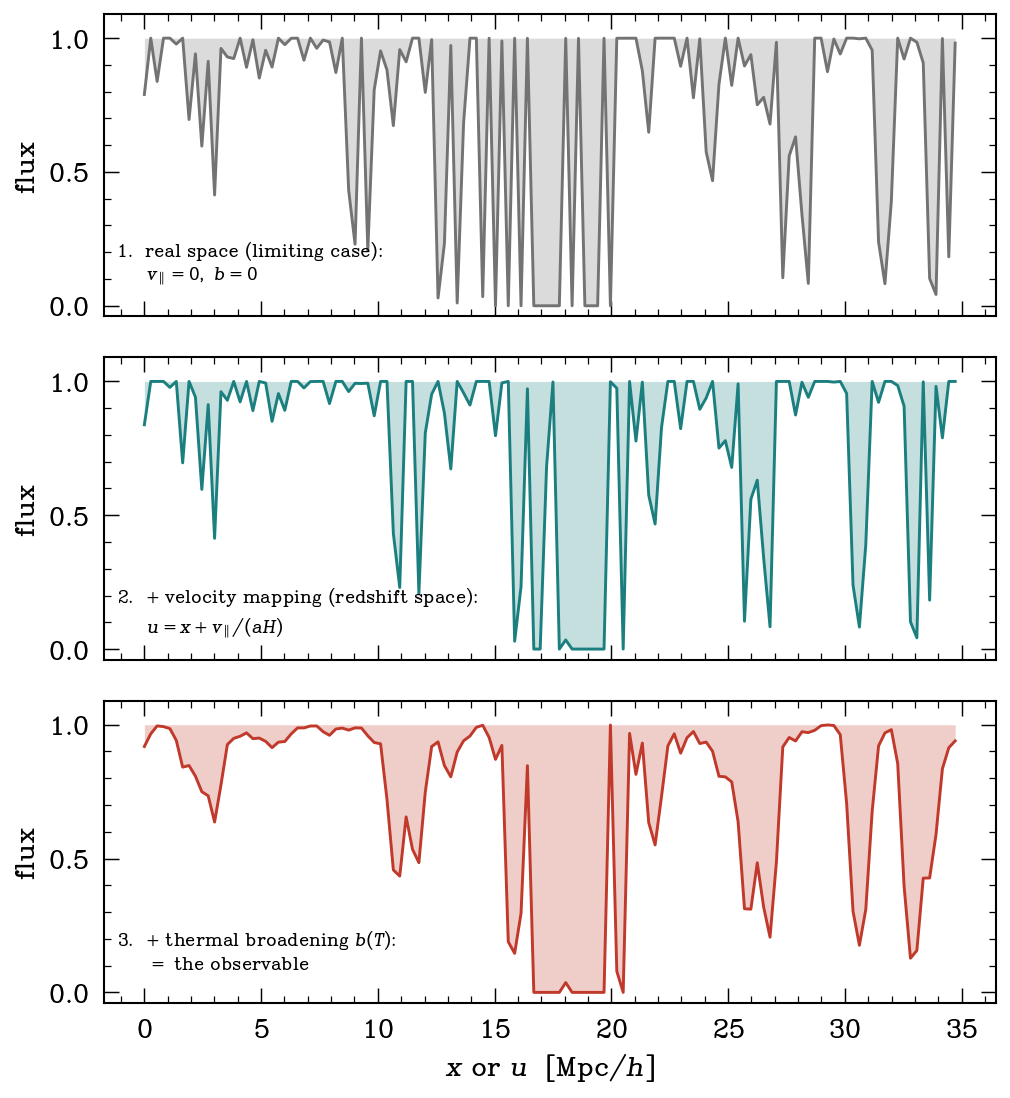}
    \caption{A schematic hierarchy of the ingredients entering the observed Ly$\alpha$ forest along a single skewer. The upper panel shows a real-space mapping ($v = 0$), the middle panel adds the line-of-sight velocity remapping into redshift space, and the lower panel additionally includes temperature-dependent thermal broadening to obtain the observable transmitted-flux structure. The comparison motivates retaining the redshift-space line-of-sight integral rather than treating velocities and thermal effects as a final correction to a local FGPA field.}
    \label{fig:lya_ladder}
\end{figure}

\subsection{Ly$\alpha$ Forest}
\label{subsec:LyaForest}

The underlying \lya physics and line-of-sight integration methods are presented in \citet{Lukic2014,McQuinn2016} and were made differentiable in a \texttt{tensorflow} version, \texttt{THALAS}, in \citet{2024A&C....4800858D}. Here we briefly summarize this work and highlight numerical changes to \texttt{THALAS} to improve memory performance and speed.

The first step in our calculation of the \lya forest is to determine the neutral hydrogen density, $n_{\HI}$, as a function of the baryon density $\rho_b$ and temperature $T$. The code \textsc{Gimlet} evolves six atomic species (\HI, \HII, \HeI, \HeII, \HeIII, and $e^-$). Assuming ionization equilibrium, these abundances satisfy the coupled system of equations \citep{Lukic2014}:
\begin{equation}
  \begin{aligned}
    & \left( \Gamma_{e, \HI} n_e + \Gamma_{\gamma, \HI} \right) n_{\HI}
      = \alpha_{\rm r, \HII} n_e n_{\HII} \\[1.5mm]
    & \left( \Gamma_{e, \HeI} n_e + \Gamma_{\gamma, \HeI} \right) n_{\HeI}
      = \left( \alpha_{\rm r, \HeII} + \alpha_{\rm d, \HeII} \right)
      n_e n_{\HeII} \\[1.5mm]
    & \left[ \Gamma_{\gamma, \HeII} + \left(\Gamma_{e, \HeII}
      + \alpha_{\rm r, \HeII} + \alpha_{\rm d, \HeII} \right)
      n_e \right] n_{\HeII} \\[1.5mm]
    & \qquad = \alpha_{\rm r, \HeIII} n_e n_{\HeIII}
      + \left( \Gamma_{e, \HeI} n_e + \Gamma_{\gamma, \HeI} \right)
      n_{\HeI}.
  \end{aligned}
  \label{eq:equil_species_long}
\end{equation}
Here, the radiative recombination rates $\alpha_{\rm r}$, dielectronic recombination rates $\alpha_{\rm d}$, and collisional ionization rates $\Gamma_e$ are strong functions of $T$ \citep{2011arXiv1105.2039H}, and the system is closed by equations enforcing conservation of charge and the total hydrogen and helium abundances. The photoionization rates ($\Gamma_\gamma$ terms) are captured by the ultraviolet background model, in particular we use the ``TREECOOL\_middle" rates described in \citet{2017ApJ...837..106O}.\footnote{We note that in the redshift studied here ($z \sim 2 -3$) for \lya measurements there are fairly small changes over photoheating models explored in \citet{2017ApJ...837..106O}. To the extent one is interested in implementing different UVB models, one should refit the various model parameters explored here.}

We do not solve Eq.~\eqref{eq:equil_species_long} directly at runtime. Instead, we take \textsc{Gimlet}'s $n_{\HI}$ solver and precompute its values over a grid in $\log_{10}\rho_b \in [-2,3]$ and $\log_{10}(T/{\rm K}) \in [3,6]$. We then interpolate this table with a first-order interpolation method to apply to our models. This procedure efficiently reproduces the neutral-hydrogen density while avoiding differentiation through the nonlinear equilibrium solver.

Figure~\ref{fig:eos_nhi} shows the resulting equilibrium table over the portion of density--temperature space used here. Neutral hydrogen increases rapidly toward denser, cooler gas, but the contours are visibly non-separable and change with redshift through the adopted ultraviolet background. In the diffuse IGM, this behavior can be approximated locally by a power law, which underlies the success of FGPA-like prescriptions on large scales. Across the full field, however, the curvature of the equilibrium relation and the presence of thermally broadened, velocity-shifted absorption features motivate retaining $\rho_b$ and $T$ as distinct intermediate fields.

The other key ingredient is that the observable is assembled along the line of sight. Figure~\ref{fig:lya_ladder} illustrates this hierarchy showing that a local real-space mapping captures the broad association between density peaks and absorption, velocity remapping changes both the locations and apparent widths of features, and thermal broadening couples neighboring spectral pixels. The latter two operations are therefore naturally treated inside the optical-depth integral rather than as a scalar correction to the final flux.

Once $n_{\HI}$ is specified, the optical depth at frequency $\nu$ is
\begin{equation}
    \tau_\nu=\int n_{\HI}\,\sigma_\nu\,\dd r,
    \label{eq:tau_nu}
\end{equation}
where $\sigma_\nu$ is the absorption cross-section and $\dd r$ is the proper path length. For a Doppler profile,
\begin{equation}
    \tau_\nu=\frac{\pi e^2 f_\alpha}{m_e c}
    \int\frac{n_{\HI}}{\sqrt{\pi}\,\Delta\nu_D}
    \exp\!\left[-\left(\frac{\nu-\nu_0}{\Delta\nu_D}\right)^2\right]\dd r,
    \label{eq:tau_doppler}
\end{equation}
where $f_\alpha$ is the \lya oscillator strength, $\nu_0$ the local line-centre frequency, $\Delta\nu_D=(b_{\rm th}/c)\nu_\alpha$, and
\begin{equation}
    b_{\rm th}=\sqrt{\frac{2k_{\rm B}T}{m_{\rm H}}},\qquad
    \lambda_\alpha=\frac{c}{\nu_\alpha}.
    \label{eq:doppler_width}
\end{equation}
The rest frequency is $\nu_\alpha$, while bulk velocities shift $\nu_0$ along the skewer. We retain the Doppler core here; damping wings require a Voigt-profile extension (Appendix~\ref{app:LLS}).

To make the velocity mapping explicit, let $v_H=aHx_\parallel$ be the Hubble-flow velocity coordinate within a snapshot, where $a$ and $H$ are the scale factor and expansion rate. Then $\dd r=a\,\dd x_\parallel=\dd v_H/H$, and the absorption contributed by a cell is centered at $v_H+v_\parallel(v_H)$. The optical depth at spectral velocity $v$ is
\begin{equation}
    \begin{aligned}
    \tau(v)={}&\frac{\pi e^2 f_\alpha\lambda_\alpha}{m_e c H}
    \int\frac{n_{\HI}(v_H)}{\sqrt{\pi}\,b_{\rm th}(v_H)}\\
    &\quad\times\exp\!\left[-\left(\frac{v-v_H-v_\parallel(v_H)}{b_{\rm th}(v_H)}\right)^2\right]\dd v_H.
    \end{aligned}
    \label{eq:tau_v}
\end{equation}
For piecewise-constant density, temperature, and peculiar velocity within each cell, the cell integral is analytic:
\begin{equation}
    \tau_j=\frac{\pi e^2 f_\alpha\lambda_\alpha}{2m_e c H}
    \sum_i n_{\HI,i}
    \left[\operatorname{erf}(y_{i-1/2,j})-\operatorname{erf}(y_{i+1/2,j})\right],
    \label{eq:tau_discrete}
\end{equation}
\begin{equation}
    y_{i\pm1/2,j}=\frac{v_j-v_{H,i\pm1/2}-v_{\parallel,i}}{b_{{\rm th},i}}.
    \label{eq:velocity_offset}
\end{equation}
Here $j$ indexes spectral pixels, $i$ indexes skewer cells, and $v_{H,i\pm1/2}$ denotes a cell edge. The factor $1/2$ in Eq.~\eqref{eq:tau_discrete} follows from integrating the normalized Gaussian in Eq.~\eqref{eq:tau_v}.
% EDITOR CHECK: verify that the implementation uses the same normalized
% Gaussian convention. The original displayed erf sum omitted this factor 1/2.

The original THALAS implementation evaluated Eq.~\eqref{eq:tau_discrete} by forming a dense cell-by-pixel matrix, with memory cost $\mathcal{O}(N_{\rm cells}N_{\rm pixels})$. We instead compute each cell's central spectral pixel, evaluate the error-function differences within a compact window of $N_{\rm win}$ pixels (typically $\sim60$), and scatter--add the contributions into the optical-depth array. This reduces the intermediate memory cost to $\mathcal{O}(N_{\rm cells}N_{\rm win})$. Within the retained window, the expression is unchanged; agreement with the full sum depends on making the omitted Gaussian tails negligible. The discrete window indices are held fixed during differentiation, while the retained weights depend continuously on $n_{\HI}$, $T$, and $v_\parallel$ through Eqs.~\eqref{eq:tau_discrete} and \eqref{eq:velocity_offset}. The resulting flux follows from Eq.~\eqref{eq:flux_transform}.

\subsection{Field-space and Fourier-space diagnostics}
\label{subsec:metrics}

We use the same diagnostics for forward-model calibration, MAP reconstruction, and posterior samples. For a scalar field $X$ and its reference $X_{\rm ref}$, the field-space mean-squared error and root-mean-squared error are
\begin{equation}
    \begin{aligned}
    \operatorname{MSE}(X,X_{\rm ref})&=\frac{1}{N_{\rm vox}}\sum_p[X_p-X_{{\rm ref},p}]^2,\\
    \operatorname{RMSE}&=\sqrt{\operatorname{MSE}}.
    \end{aligned}
    \label{eq:field_metrics}
\end{equation}
For flux, we distinguish $F$ from the mean-normalized flux contrast $\delta_F=F/\Fbar-1$. Power spectra of these fields differ by a constant normalization at nonzero $k$, so the convention and mean-flux normalization must be held consistent within each comparison.

Let $\widetilde X(\bm k)$ be the Fourier transform of the mean-subtracted field and $\mathcal K(k)$ a shell of modes with similar $|\bm k|$. Using the same Fourier normalization for both fields, define
\begin{align}
    P_X(k)&\propto\langle|\widetilde X|^2\rangle_{\mathcal K(k)},\nonumber\\
    P_{X X_{\rm ref}}(k)&\propto\left\langle\operatorname{Re}\!\left[\widetilde X\widetilde X_{\rm ref}^{*}\right]\right\rangle_{\mathcal K(k)}.
    \label{eq:power_spectra}
\end{align}
The common proportionality constant cancels in the transfer function and cross-correlation coefficient,
\begin{align}
    \mathcal T(k)&=\sqrt{\frac{P_X(k)}{P_{X_{\rm ref}}(k)}},
    \label{eq:transfer}\\
    r(k)&=\frac{P_{X X_{\rm ref}}(k)}{\sqrt{P_X(k)P_{X_{\rm ref}}(k)}}.
    \label{eq:cross_correlation}
\end{align}
Unit transfer indicates matching fluctuation amplitudes, while $r=1$ indicates perfect mode correlation. Since matching power alone does not imply matching phases, the two diagnostics must be interpreted together. In particular, high-$k$ power where $r$ is small does not demonstrate recovery of the reference structures.

For inference, we also compare the residual model-error power to the pixel-noise power,
\begin{equation}
    \mathcal R(k)=\frac{P_\Delta(k)}{P_N(k)},
    \label{eq:residual_noise}
\end{equation}
where $\Delta$ is the difference between the model and reference fields after applying the likelihood's pixel operator, and $P_N$ is evaluated with the same convention. Section~\ref{subsec:fli_likelihood} specifies this residual and the resolution criterion. Flux PDFs and absorber statistics provide complementary tests of the nonlinear mapping (Sec.~\ref{subsec:absorbers}).

\section{Analytical Models}
\label{sec:models}

\subsection{Fluctuating Gunn--Peterson Approximation}
\label{subsec:FGPA}

The fluctuating Gunn--Peterson approximation (FGPA) is a widely used analytic framework for modeling the \lya forest that connects the observed transmitted flux to the underlying matter density field. Building on the original Gunn--Peterson effect \citep{Gunn1965}, which describes absorption by a uniform intergalactic medium, the FGPA assumes that the neutral hydrogen fraction is set by a balance between photoionization from a uniform UV background and recombination, and that the gas follows a simple temperature--density relation. Under these assumptions, the optical depth to \lya absorption can be expressed as a power-law function of the local density field
\begin{equation}
\label{eq:fgpa}
    \tau_{\rm real}=A_{\rm FGPA}(1+\delta_\sigma)^{\beta}, 
\end{equation}
where $\delta_\sigma$ is the matter overdensity smoothed at $\sigma$ length scale, $A_{\rm FGPA}$ the optical-depth amplitude, and $\beta$ an effective density exponent, distinct from the explicit temperature exponent $\gamma$ in Eq.~\eqref{eq:platypus_temp}. The FGPA painting parameters are therefore $\bphi_{\rm FGPA}=\{A_{\rm FGPA},\beta,\sigma\}$. This mapping allows one to transform dark matter density fields from N-body simulations into approximate flux skewers without performing full hydrodynamical calculations. While the FGPA neglects shocks, feedback, and inhomogeneous reionization effects, it has proven remarkably successful at reproducing large-scale statistical properties of the forest.

We note that a number of extensions to the FGPA have been proposed to incorporate smoothing, redshift-space distortions, or additional effective bias parameters.\citep{2022Sinigaglia,2022ApJ...938..123K,2024Sinigaglia} Our comparison below is therefore not intended to claim that every FGPA-like model is equivalent. Instead, we use a deliberately standard local power-law baseline and apply the same redshift-space particle-painting machinery used in existing fast-mock and reconstruction work. This isolates the gain obtained by replacing the local optical-depth prescription with a physical neutral-fraction calculation and explicit line-of-sight integration.

To map our optical depth to redshift space, we use the grid-based method first introduced by \citet{2019TARDIS}, which has since been used for mock generation in \cite{2023MNRAS.524.1008H}. In this approach, the dark matter particles and line of sight velocity are deposited onto a grid using a cloud-in-cell (CIC) painting routine. The dark matter density is then converted to real space optical depth using Eq.~\eqref{eq:fgpa}. A uniform grid of particles is initialized, and the corresponding optical depth and line-of-sight velocity are interpolated from the grid using CIC readout. The particles are displaced in the LOS direction according to the corresponding velocity, and redshift-space distorted optical depth is then constructed by CIC painting the deformed grid particles treating the optical depth as a mass/weight term.

We note that this approach, despite being analytically simpler than the \texttt{platypus} method in Sec.~\ref{subsec:LOSIntegrated}, involves expensive intermediate states to accurately account for the RSD.

\subsection{LOS Integrated Model: \texttt{platypus}}
\label{subsec:LOSIntegrated}

Our central model, which we refer to as \texttt{platypus} (and which appears as the ``hybrid'' model in our public codebase), retains the physical ingredients of the full Ly$\alpha$ calculation of Sec.~\ref{sec:methods} while remaining fast and fully differentiable. Rather than collapsing the gas physics into a single power law as in the FGPA (Sec.~\ref{subsec:FGPA}), \texttt{platypus} constructs physical baryon density and temperature fields from the input matter field and then performs the explicit line-of-sight optical-depth integral described in Sec.~\ref{subsec:LyaForest}.

Given a matter overdensity field $\delta$ --- obtained either directly from a hydrodynamical simulation or from a fast N-body/particle-mesh realization --- we build the baryon density and temperature according to
\begin{align}
\rho_b &= A\,\left(\tilde{\rho}_{\sigma_r} + \rho_{\rm floor}\right)\left[1 + f_{\rm HCD}(\delta, \delta_c)\right], \label{eq:platypus_rho}\\
T &= T_0\,\left(\tilde{\rho}_{\sigma_t}/\langle \tilde{\rho}_{\sigma_t}\rangle\right)^{\gamma}, \label{eq:platypus_temp}
\end{align}
where $\tilde{\rho}_{\sigma_r}$ and $\tilde{\rho}_{\sigma_t}$ denote the input density field smoothed on \emph{independent} comoving scales $\sigma_r$ (a Jeans smoothing scale) and $\sigma_t$ (a thermal smoothing scale), $A$ sets the overall amplitude, $\rho_{\rm floor}$ has the same units as the smoothed density and regularizes voids, and $\gamma$ is the exponent of the temperature--density mapping with amplitude $T_0$. Thus $\gamma$ denotes the exponent itself, rather than the conventional index in $T\propto\rho_b^{\gamma_{\rm IGM}-1}$. The final term in Eq.~\eqref{eq:platypus_rho}, controlled by $A_{\rm HCD}$ and the density threshold $\delta_c$, is a physically motivated enhancement $1 + f_{\rm HCD}$ of the gas density in peaks of the matter field, providing a differentiable handle on high-column-density absorbers. For examples in the main body of this work, we have set $f_{\rm HCD}=0$, but we further explore this term in Appendix \ref{app:LLS}.

The neutral hydrogen density $n_{\HI}(\rho_b, T)$ is then obtained from the precomputed \textsc{Gimlet} equilibrium table (Sec.~\ref{subsec:LyaForest}), and the redshift-space optical depth is evaluated with the scatter--add line-of-sight integrator, including the line-of-sight peculiar velocity field and thermal Doppler broadening. The transmitted flux is given by Eq.~\eqref{eq:flux_transform}, with optical depth from Eq.~\eqref{eq:tau_discrete}. The painting parameter vector is $\bphi=\{A,\gamma,T_0,\sigma_r,\sigma_t,\}$, with optional additional parameters describing damped systems (Appendix~\ref{app:LLS}).

Because every step (i.e. smoothing, the EOS interpolation, the line-of-sight integral, and the flux transform) is implemented in JAX, the map from $(\delta, v_\parallel)$ to $F$ is end-to-end differentiable. This enables gradient-based calibration (Sec.~\ref{sec:calibration}), field-level reconstruction (Sec.~\ref{sec:tardis}), and Hamiltonian Monte Carlo sampling (Sec.~\ref{sec:fli}).

\subsection{FastPM/JaxPM}
\label{subsec:pm}

Particle-mesh (PM) simulations provide a useful compromise between the large volumes required for survey applications and the phase accuracy needed for field-level comparisons. By solving gravity on a mesh and using a modest number of time steps, PM methods reproduce the large- and intermediate-scale matter and velocity fields at a small fraction of the cost of a full high-resolution $N$-body or hydrodynamical run. They are consequently natural dynamical backbones for \lya mock generation since the expensive part of the calculation is reduced to evolving the collisionless matter field, while the baryonic and spectroscopic response is supplied by a calibrated painting model.

In this work we use FastPM for matched forward evolutions and JaxPM for the differentiable reconstruction experiments. JaxPM implements the same basic PM operations in JAX, so derivatives of a loss function can be propagated from the predicted absorption field through the \lya model, the particle-mesh evolution, and ultimately to the initial conditions. This end-to-end gradient is essential for the high-dimensional optimization problem considered in Sec.~\ref{sec:tardis}, where the number of inferred initial-condition phases is comparable to the number of voxels in the simulation volume.

\section{Simulation Comparisons}
\label{sec:simulations}

We test the analytic approximations against hydrodynamical simulations that deliberately span very different numerical methods and baryonic prescriptions. We note that we are not attempting to directly compare the simulations since their cosmologies, volumes, resolutions, ultraviolet backgrounds, and sub-grid physics are not matched. Instead, the diversity of the test set provides a stress test of how much of the hydrodynamical flux field can be absorbed by the compact parameterization of Sec.~\ref{subsec:LOSIntegrated}. Nyx provides a high-resolution Eulerian IGM benchmark; TNG50 tests the model in a moving-mesh simulation with strong galaxy and AGN feedback; and CROCODILE/Osaka tests an SPH calculation over a much larger volume.

\subsection{Nyx}
\label{subsec:nyx}
We employ simulation data from Nyx, a massively parallel multiphysics code, designed for studies of the intergalactic medium and widely adopted in recent IGM research \citep{2019TARDIS,davies2019,walther2019}. The code provides a detailed treatment of both dark matter and hydrodynamical evolution. Nyx \citep{2013nyx} evolves dark matter as self-gravitating Lagrangian particles, while baryons are modeled as an ideal gas distributed on a uniform Cartesian grid. Gas dynamics are solved with a second-order piecewise parabolic method, enabling accurate shock capturing.

In addition to solving the Euler equations and gravity, the simulations incorporate the key physical processes relevant for the Ly$\alpha$ forest. These include primordial hydrogen--helium chemistry, inverse Compton cooling from the cosmic microwave background, and energy losses from atomic collisions \citep{2015nyxlya}. All cells are assumed to be optically thin to ionizing radiation, and radiative feedback is represented by a spatially uniform, time-dependent ultraviolet background, specified through tabulated photoionization and photoheating rates \citep{Haardt2012}. Such simulations are commonly used as forward models in many modern inference studies of the \lya power spectrum \citep{Boera2019, walther2019, PDB2020, rogers2020,walther2021}. While these tables provide effective heating to prevent the overcooling of clusters, the Nyx simulations used do not include a broader feedback prescription (i.e., AGN or star formation) or inhomogeneous reionization, which can induce large-scale fluctuations in temperature and the UV background. 

For this case, we adopt a standard $\Lambda$CDM cosmology consistent with the latest cosmic microwave background constraints \citep{Planck2020}: $\Omega_{\rm m}$=0.27, $\Omega_\Lambda$=0.69, $\Omega_{\rm b}$=0.0487, $h$=0.675, $\sigma_8$=0.80, and $n_s$=0.965. The hydrogen and helium mass abundances are chosen in agreement with CMB measurements and Big Bang nucleosynthesis \citep{Coc2013}, with $X_p$=0.76 and $Y_p$=0.24. Each simulation covers a comoving box of $20\,h^{-1}\mathrm{Mpc}$, resolved with $N = 1024^{3}$ dark matter particles and gas cells, yielding a spatial resolution of $\sim 20\,h^{-1}\mathrm{kpc}$. This setup meets the convergence requirements for percent-level accuracy in Ly$\alpha$ forest statistics \citep{2015nyxlya}.

\begin{figure*}
    \centering
    \includegraphics[width=0.80\linewidth]{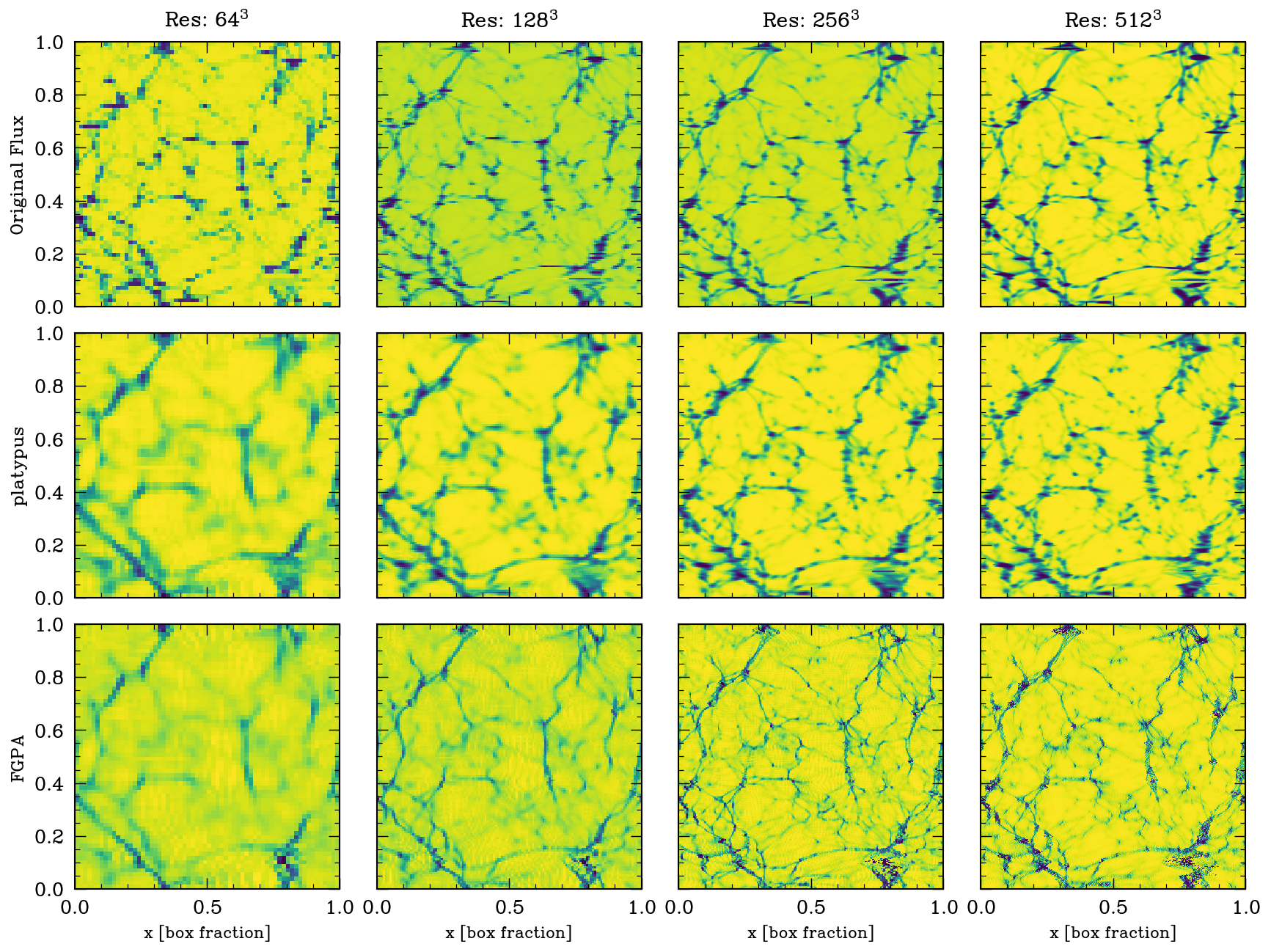}
    \includegraphics[width=0.80\linewidth]{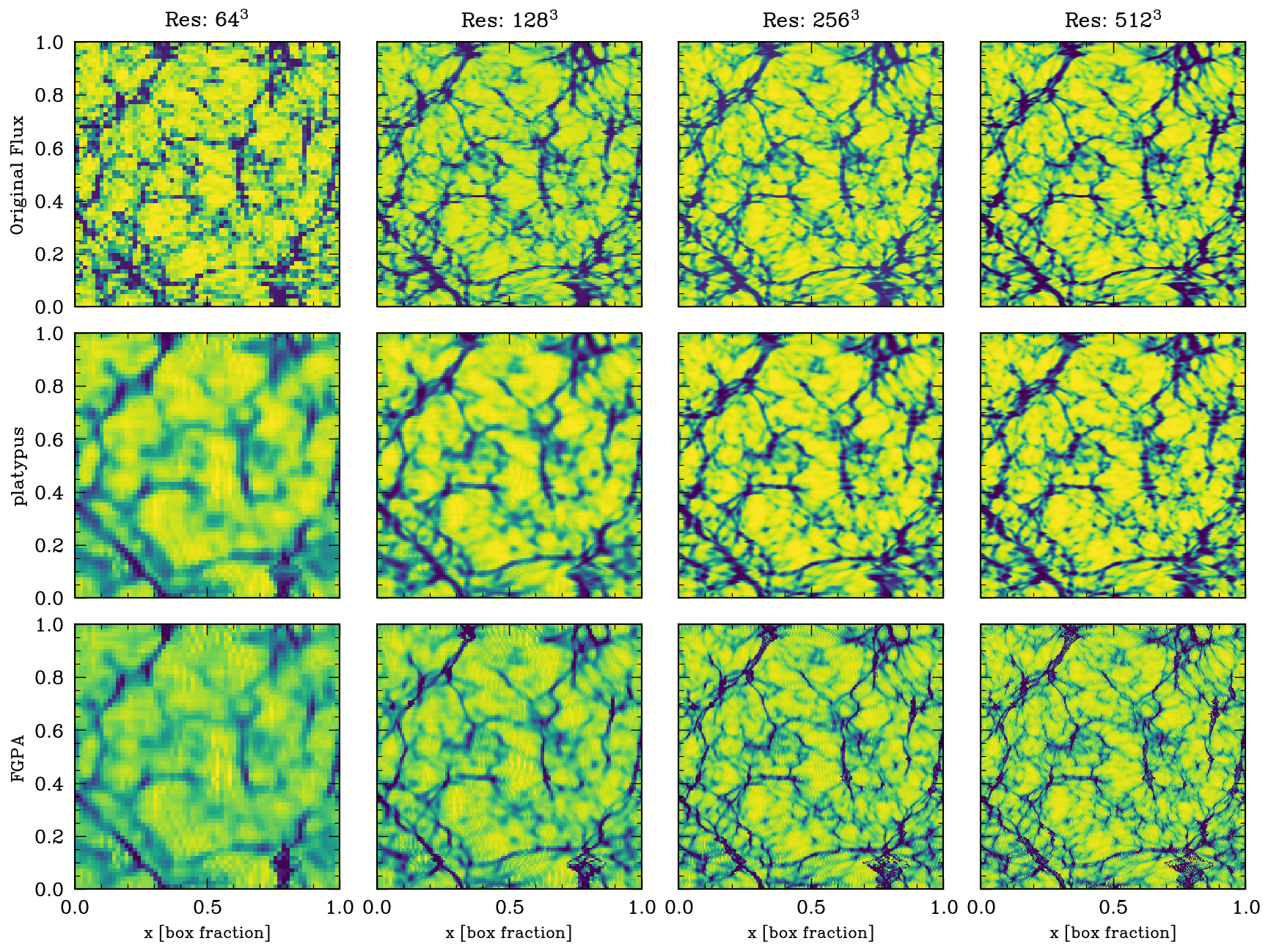}
    \caption{Central slices of the Nyx ($25$ $h^{1}$ Mpc side length) redshift-space transmitted-flux field (top row of each redshift block) and the corresponding best-fit \texttt{platypus} and FGPA predictions as the matched particle-mesh resolution is increased from $64^3$ to $512^3$. The upper three rows show $z=2$ and the lower three rows $z=3$. At coarse resolution, both models are dominated by the smoothing scale of the PM field. As the resolution increases, \texttt{platypus} recovers progressively more of the narrow absorption network and local flux contrast of the hydrodynamical target, whereas the FGPA prediction retains the large-scale morphology but increasingly misses small-scale structure.}
    \label{fig:nyx_slices}
\end{figure*}

\begin{figure}
    \centering
    \includegraphics[width=0.99\linewidth]{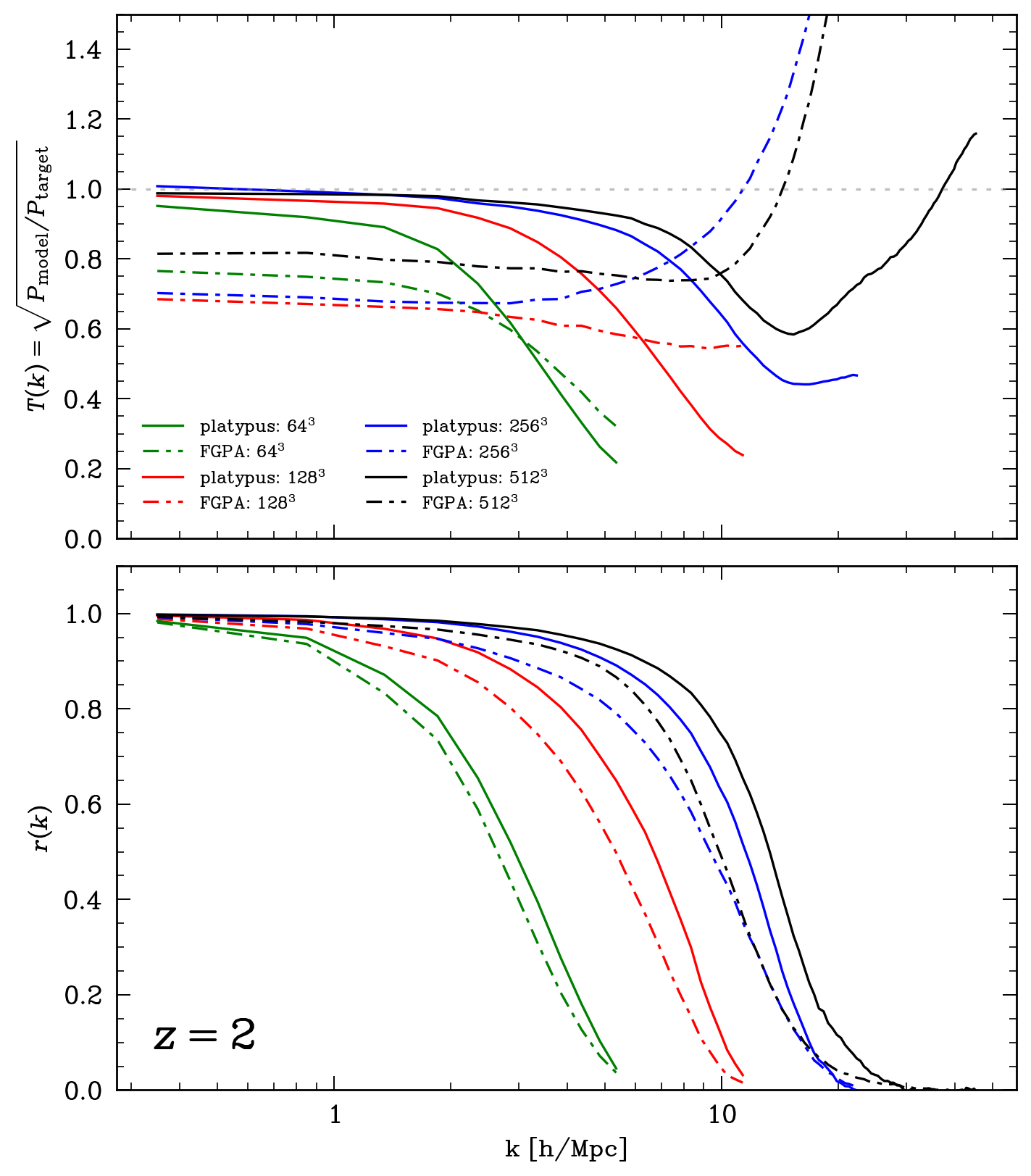}
    \caption{Fourier-space comparison to the Nyx flux field at $z=2$ for the same resolution sequence as Fig.~\ref{fig:nyx_slices}. Top: transfer function $\mathcal T(k)$ (Eq.~\eqref{eq:transfer}), measuring the recovered fluctuation amplitude. Bottom: cross-correlation coefficient $r(k)$ (Eq.~\eqref{eq:cross_correlation}), measuring mode agreement with the reference. Both models agree well on large scales; increasing the PM resolution pushes the decorrelation scale to higher $k$, while \texttt{platypus} maintains a transfer function closer to unity over a broader range before the finite-resolution cutoff.}
    \label{fig:nyx_stats_z2}
\end{figure}

\begin{figure}
    \centering
    \includegraphics[width=0.99\linewidth]{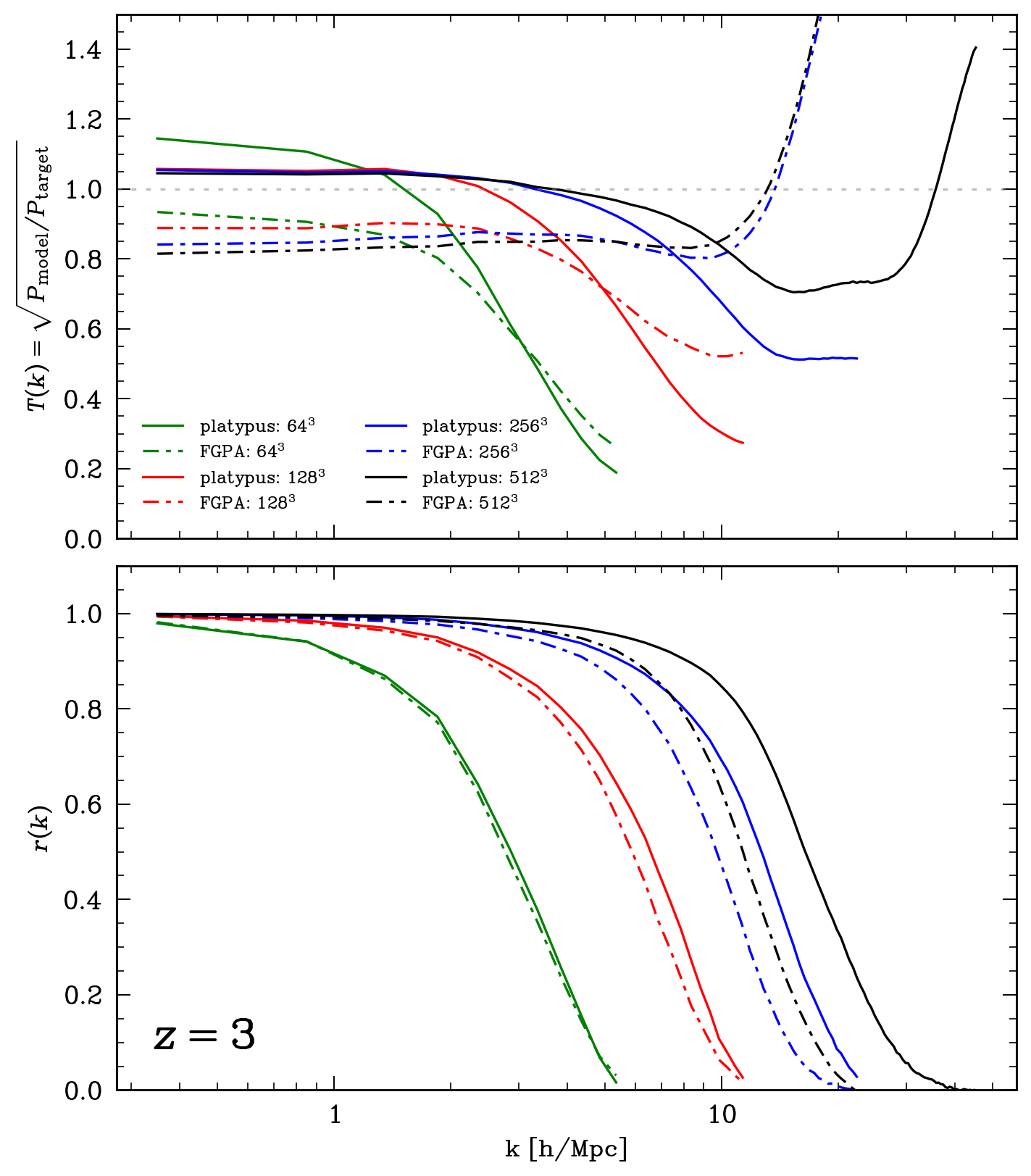}
    \caption{As Fig.~\ref{fig:nyx_stats_z2}, but for the Nyx field at $z=3$. The same resolution trend is present where large-scale phases are recovered by both prescriptions, but the explicit line-of-sight model better maintains the target amplitude as progressively smaller-scale modes are included. The rapid high-$k$ changes in $\mathcal{T}(k)$ occur after the corresponding fields have substantially decorrelated and should therefore be interpreted together with the lower-panel $r(k)$.}
    \label{fig:nyx_stats_z3}
\end{figure}

\subsection{TNG50}
\label{subsec:tng50}

The IllustrisTNG project \citep{2018MNRAS.473.4077P,2019ComAC...6....2N} is a suite of large, cosmological magneto-hydrodynamical simulations designed to study galaxy formation and large-scale structure. It is built on the AREPO moving-mesh code \citep{2010MNRAS.401..791S,2019ascl.soft09010S}, which combines the accuracy of a finite-volume Godunov scheme with adaptive mesh motion to follow gas flows with high fidelity. TNG self-consistently evolves collisionless dark matter, stars, and black holes alongside magnetized baryonic gas, and incorporates radiative cooling and heating in the presence of a uniform, time-dependent UV background. The simulations include detailed sub-grid models for star formation, stellar evolution, and feedback from both supernovae and active galactic nuclei (AGN), with the AGN model switching between thermal ``quasar'' and kinetic ``wind'' modes depending on accretion state. These ingredients enable TNG to reproduce a wide range of galaxy and intergalactic medium properties, making it a workhorse for modern galaxy formation studies.

Within the TNG suite, TNG50 \citep{2019MNRAS.490.3234N} represents the highest-resolution run, evolving a $\sim$50 comoving Mpc box with over $2 \times 2160^{3}$ resolution elements. This corresponds to baryonic mass resolution of $\sim 8.5 \times 10^{4}\,M_\odot$ and spatial resolution in dense gas of $\sim 70$--140 parsecs, sufficient to resolve internal galactic structure and morphological detail. Despite its modest volume compared to TNG100 and TNG300, TNG50 allows the study of galaxy populations with unprecedented physical resolution in a cosmological context, producing realistic disk galaxies, stellar populations, and circumgalactic medium properties. The suite as a whole spans multiple box sizes and resolutions, ensuring statistical power at large scales while retaining the ability to zoom in on small-scale physical processes.

\subsection{CROCODILE/Osaka}
\label{subsec:crocodile}

The CROCODILE/Osaka  simulations\footnote{\url{https://sites.google.com/view/crocodilesimulation/}} are a set of cosmological hydrodynamical runs carried out with the GADGET4-Osaka code \citep{Oku22,Oku24}, a smoothed particle hydrodynamics (SPH) framework augmented with updated feedback models. 
In this work, we use their L100N1024\_Fiducial run snapshot at $z=2.2$ (a comoving $100$~$h^{-1}$Mpc box with $2\times 1024^3$ particles for gas and dark matter, and particle masses of $1.26\times 10^7\,h^{-1}\,M_\odot$ and $6.74\times 10^7\,h^{-1}\,M_\odot$, respectively).
Dark matter is treated with collisionless particles, while baryons are evolved with a pressure--energy formulation of SPH that accounts for radiative cooling, heating from a uniform UV background, star formation, stellar evolution, and chemical enrichment. A key feature is the implementation of a metallicity- and redshift-dependent, top-heavy stellar initial mass function, which produces substantially stronger supernova energy injection at early times. This feature is particularly relevant for Ly$\alpha$ forest studies, as it affects the heating and chemical enrichment of the intergalactic medium.
The impact of SN feedback in CROCODILE has been examined in detail by \citet{Granizo26}, and the simulation dataset has been used to study dwarf galaxies \citep{Tomaru26}, baryon distribution via FRB sightlines \citep{Zhang25}, extreme quasar overdensities \citep{Kuwayama26}, and self-interacting dark matter \citep{Kihara26}. 

In addition to supernovae, CROCODILE includes a thermal AGN feedback model that drives large, metal-rich outflows extending up to megaparsec scales, further influencing the distribution of metals and thermal state of the circumgalactic and intergalactic medium. The simulations reproduce key galaxy observables, such as galaxy stellar mass functions, star-formation rates, and mass--metallicity relations, while also predicting distinct enrichment signatures in the IGM. For Ly$\alpha$ applications, this combination of enhanced feedback and flexible IMF modeling enables the exploration of how early star formation and AGN activity regulate the ionization, temperature, and metal distribution of diffuse gas, providing complementary insights to grid-based IGM codes like Nyx.

\section{Fitting Model Parameters}
\label{sec:calibration}

We now calibrate the analytic models to hydrodynamical Ly$\alpha$ fields. Depending on the available products, we take the input matter and velocity fields either directly from the hydrodynamical realization or from phase-matched FastPM/JaxPM evolutions. We note that specific values of the fitted parameters are volume- and resolution-dependent and should not be taken as a controlled comparison.

%Because the simulations make different choices for cosmology, volume, resolution, and sub-grid physics, we do not interpret differences in fitted parameters as a controlled inter-simulation comparison. Our objective is instead to determine whether the same compact forward-model family remains flexible when the target flux field and the underlying numerical method are changed.

\begin{table}
\centering
\caption{Field-space mean-squared error of the best-fit FGPA and \texttt{platypus} models, fit to the redshift-space Nyx flux field at $z=3$ in a $20\,h^{-1}$Mpc box. The advantage of \texttt{platypus} grows with resolution.}
\label{tab:nyx_res}
\begin{tabular}{lccc}
\hline
Resolution & FGPA & \texttt{platypus} & improvement \\
\hline
$64^3$  & 0.0307 & 0.0306 & $1.0\times$ \\
$128^3$ & 0.0271 & 0.0221 & $1.2\times$ \\
$256^3$ & 0.0230 & 0.0114 & $2.0\times$ \\
$512^3$ & 0.0261 & 0.0078 & $3.3\times$ \\
\hline
\end{tabular}
\end{table}

\begin{figure*}
    \centering
    \includegraphics[width=0.95\linewidth]{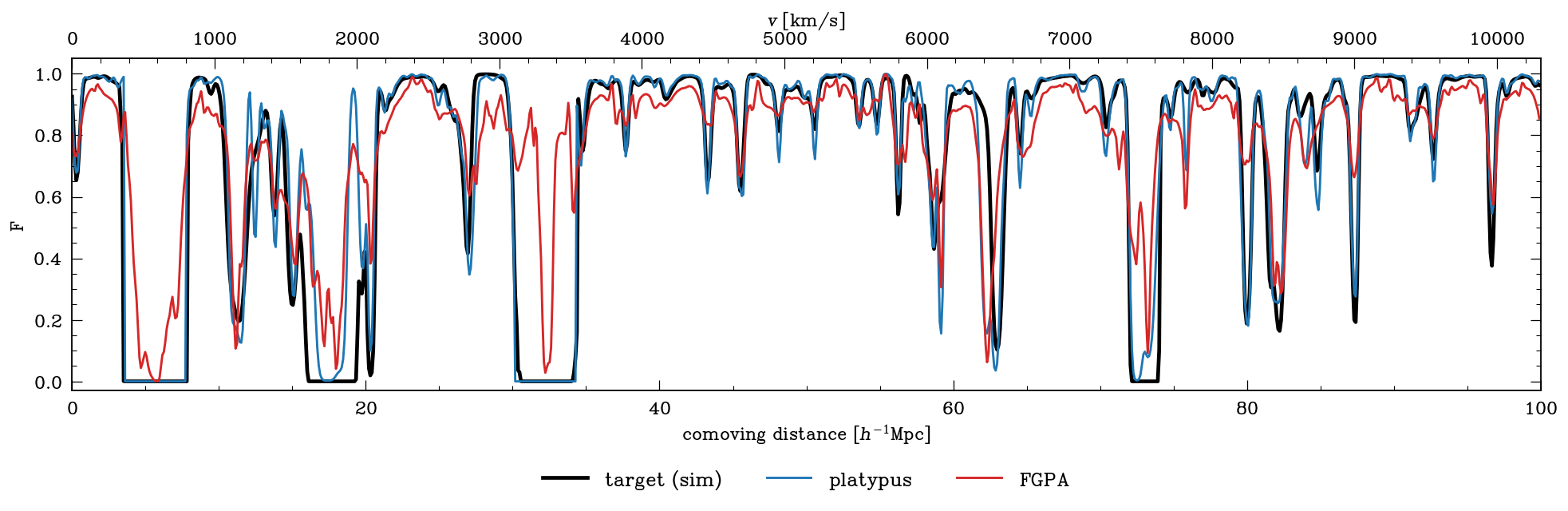}
    \caption{Transmitted flux along an example sightline through the
    reference simulation (black), compared with the best fit FGPA (red) and 
    \texttt{platypus} model (blue) prescriptions. The horizontal coordinate is
    comoving line-of-sight distance. The FGPA best fit is unable to properly capture the broad absorption features in the simulation and the fit results in residual low-level absorption across the LOS.}
    \label{fig:fgpaplatypus}
\end{figure*}

\begin{figure*}
    \centering
    \includegraphics[width=0.99\linewidth]{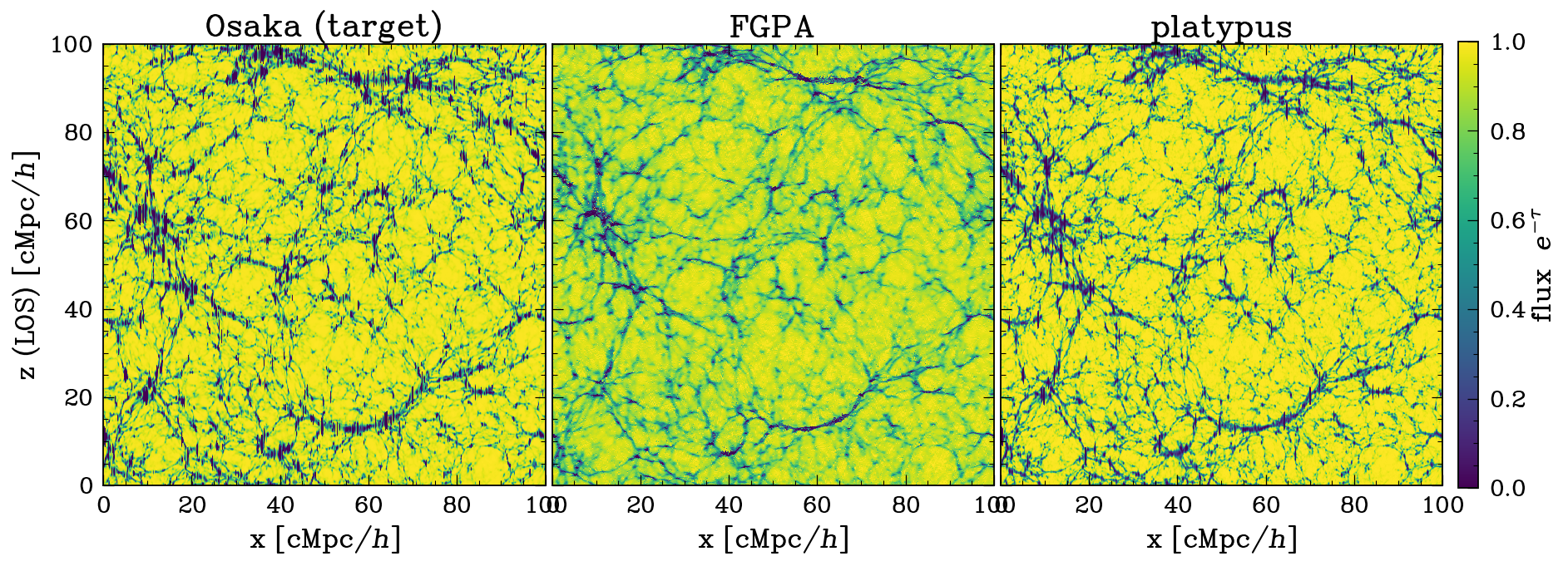}
    \caption{A slice through the CROCODILE/Osaka transmitted-flux target (left) and the best-fit FGPA (middle) and \texttt{platypus} (right) fields. Both approximations recover the large-scale web, but the FGPA prediction is visibly smoother and misses a substantial fraction of the narrow, high-contrast absorption structure. The line-of-sight model restores much of this fine structure and yields a lower field-space RMSE.}
    \label{fig:osaka_slices}
\end{figure*}

\begin{figure}
    \centering
    \includegraphics[width=0.90\linewidth]{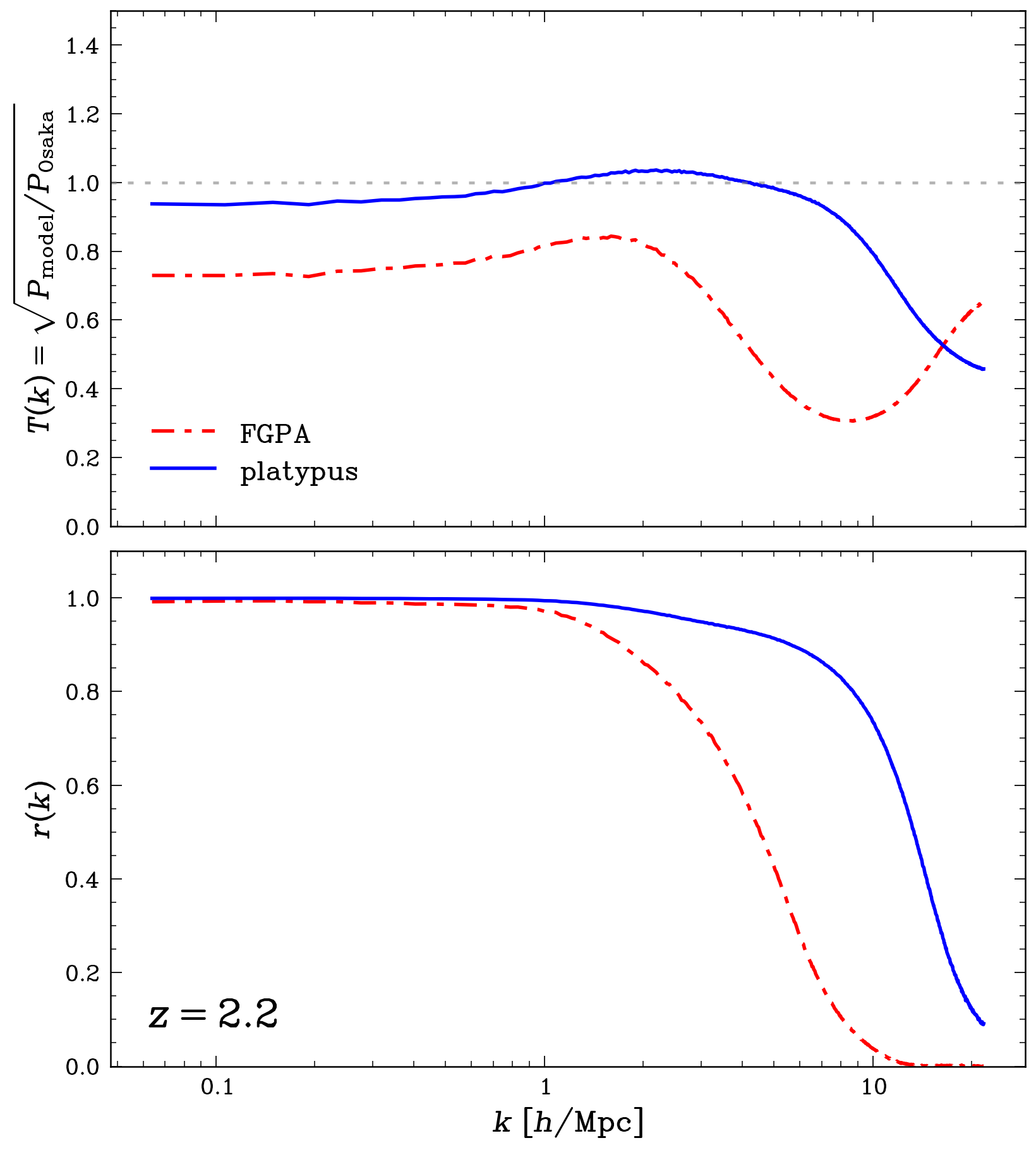}
    \centering
    \includegraphics[width=0.90\linewidth]{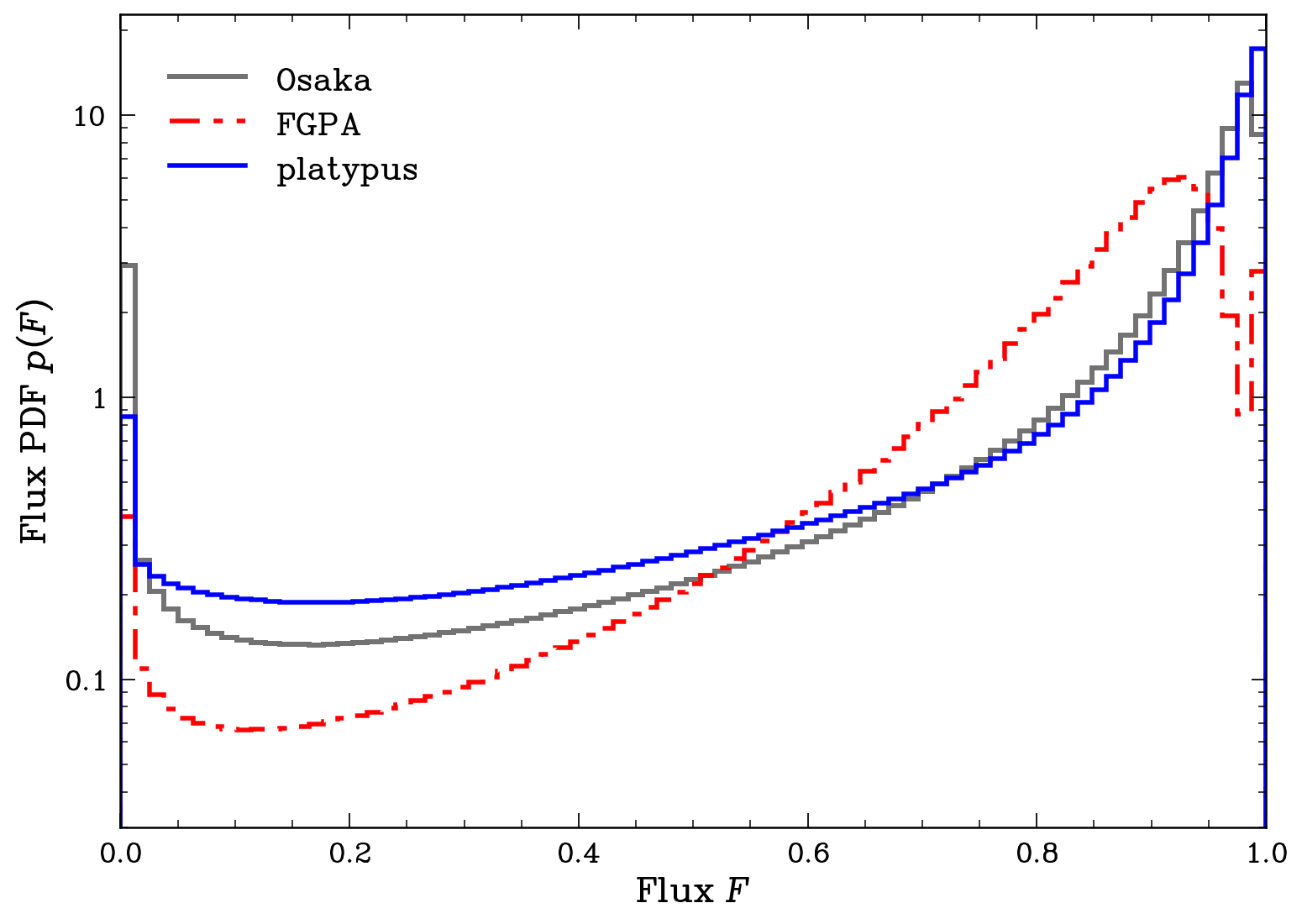}
    \caption{Statistical comparison for the CROCODILE/Osaka field at $z=2.2$. Upper panels: transfer function $\mathcal{T}(k)$ and cross-correlation coefficient $r(k)$ for FGPA and \texttt{platypus}. Lower panel: one-point transmitted-flux PDF, with the hydrodynamical Osaka target shown in black. \texttt{platypus} remains close to unit transfer and near-perfect phase correlation to appreciably higher $k$ than FGPA, and it follows the target PDF much more closely through the intermediate-flux range.}
    \label{fig:osaka_stats}
\end{figure}

\begin{figure}
    \centering
    \includegraphics[width=0.99\linewidth]{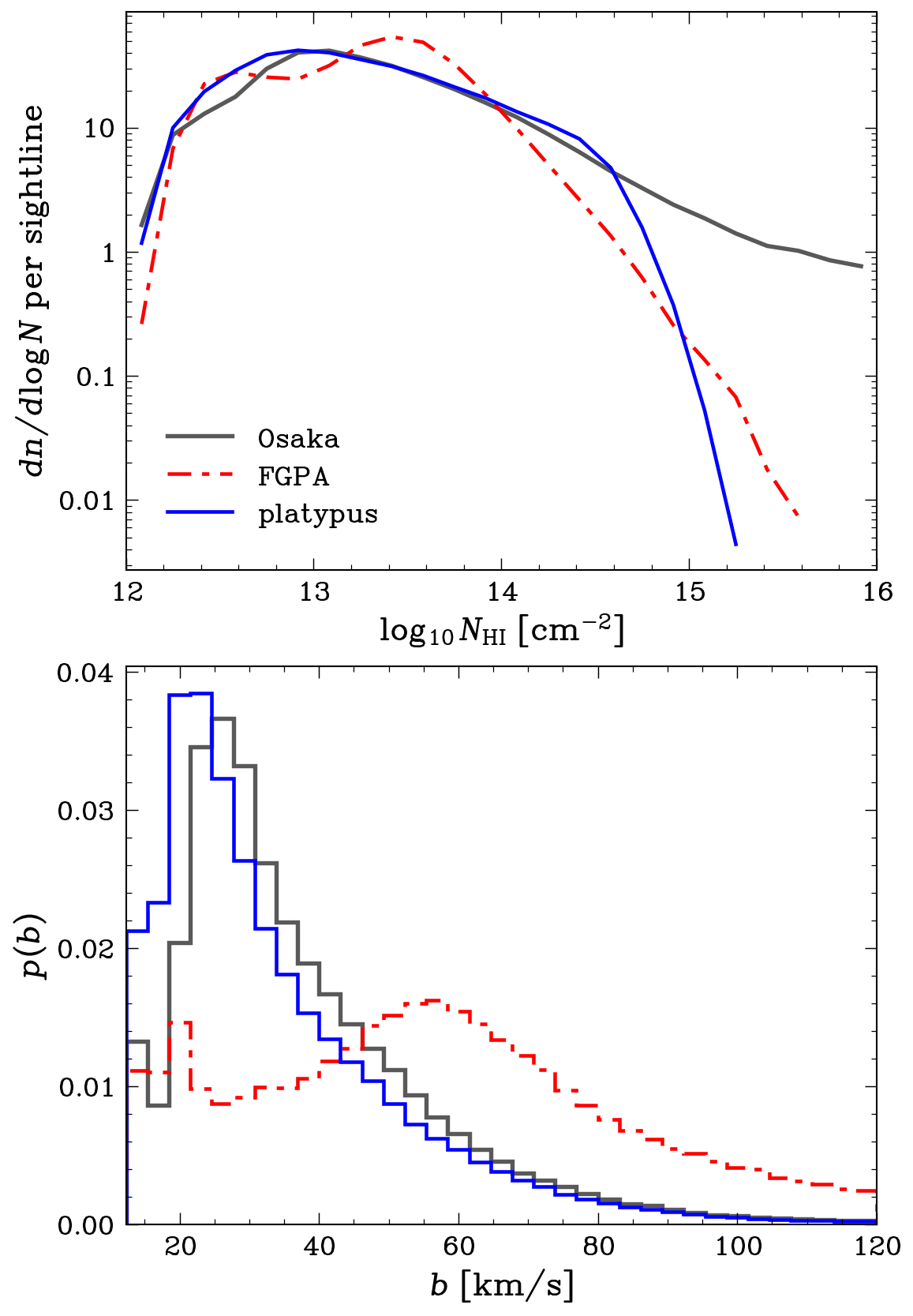}
    \caption{Absorber-level statistics for the CROCODILE/Osaka field at $z=2.2$, obtained from line decomposition of individual skewers. Top: column-density distribution function $\mathrm{d}n/\mathrm{d}\log_{10} N_{\rm HI}$ per sightline for the hydrodynamical CROCODILE/Osaka target (black), FGPA (red dot-dashed) and \texttt{platypus} (blue). Bottom: distribution of Doppler parameters $b$ of the identified lines. \texttt{platypus} tracks the target column-density distribution over the optically thin range $N_{\rm HI}\lesssim10^{14.5}\,{\rm cm^{-2}}$ and reproduces the peak and width of the $b$-parameter distribution, whereas FGPA over-produces lines near $N_{\rm HI}\sim10^{13.5}\,{\rm cm^{-2}}$ and yields a much broader $b$ distribution with a spurious secondary population at $b\sim50$--$60\,{\rm km\,s^{-1}}$. Both approximations fall below the target above $N_{\rm HI}\sim10^{15}\,{\rm cm^{-2}}$, the regime targeted by the high-column-density enhancement of Appendix~\ref{app:LLS}.}

    \label{fig:osaka_absorbers}
\end{figure}

\subsection{Fitting Method and Likelihood}
\label{subsec:calibration_objectives}

The appropriate calibration objective depends on the eventual use of the model. For mocks intended for tomography, one-point statistics, or higher-order analyses, phase information matters and a field-level objective is the most direct choice. We therefore minimize the flux MSE of Eq.~\eqref{eq:field_metrics}, holding the input matter and velocity fields fixed:

\begin{equation}
\label{eq:like_field}
\mathcal J_{\rm field}(\bphi)=\frac{1}{N_{\rm vox}}\sum_p
\left[F_{{\rm model},p}(\bphi\mid\delta,v_\parallel)-F_{{\rm ref},p}\right]^2.
\end{equation}

For applications in which only summary statistics need to be matched, the same differentiable pipeline can instead optimize a downstream statistic such as a power spectrum, correlation function, or flux PDF. This is useful when calibrating directly to the statistics entering survey analyses. As a representative example, we use the spherically averaged three-dimensional power spectrum, adopting a $k^2$ weighting and the power-spectrum convention of Sec.~\ref{subsec:metrics}. The $k^2$ weighting gives greater relative weight to higher-$k$ bins and increases sensitivity to small-scale modeling error:

\begin{equation}
\label{eq:like_power}
\mathcal J_{\rm power}(\bphi)=\sum_\ell k_\ell^2
\left[P_{F_{\rm model}}(k_\ell;\bphi)-P_{F_{\rm ref}}(k_\ell)\right]^2.
\end{equation}

Here $\ell$ indexes the fitted wavenumber bins. Both Eqs.~\eqref{eq:like_field} and \eqref{eq:like_power} are non-negative calibration losses, rather than normalized probabilistic likelihoods. The $1/N_{\rm vox}$ factor makes $\mathcal J_{\rm field}$ equal to the reported MSE and does not change its optimum. For optimization we restrict the model parameters to broad physically allowed intervals. We use log-uniform priors for both FGPA ($A_\textrm{fgpa}\in[10^{-3},20]$, $b_\textrm{fgpa}\in[0.5,4]$, $\sigma_\textrm{fgpa}\in[10^{-3},10]$) and and \texttt{platypus} ( $A\in[10^{-3},20]$, $\gamma\in[0.1,4]$, $T_0\in[10^{3},2\times10^{5}]$, $\sigma_t\in[10^{-3},10]$, $\sigma_r\in[10^{-3},10]$). To find the best-fit parameters, we use the Adam optimizer with a learning rate of 0.01 for 1000 steps. To explore the loss surface, we do ten random restarts in the prior volume and choose the lowest loss parameter set. %We emphasize, however, that because \texttt{platypus} is fully differentiable, nothing restricts us to point estimates and we have verified that the same forward model supports gradient-based posterior exploration via Hamiltonian Monte Carlo as well as ensemble MCMC, and that Fisher forecasts follow directly from the model Jacobian.

\subsection{Nyx}

\label{subsec:nyxfit}

The Nyx simulation provides a useful testbed for detailed study of the resolution-dependent performance of the \texttt{platypus} model vs. FGPA. 

We take the initial particle positions ($z\sim 100$) from the Nyx simulation at side-length of $25$ $h^{-1}$ Mpc, downsample them to various levels ($64^3$, $128^3$, $256^3$ and the original $512^3$) and evolve them to $z=3.0$ and $z=2.0$ to match the available Nyx snapshots using FastPM. We save both the density field and the LOS velocity field for application of RSD. Both models are then fit to the redshift-space Nyx flux field, using both the field-level objective (Eq.~\eqref{eq:like_field}) and the $k^2$-weighted power objective (Eq.~\eqref{eq:like_power}).

We find that the two models perform comparably at the coarsest resolution ($64^3$), but that \texttt{platypus} increasingly outperforms the FGPA as the resolution is increased and small-scale structure and thermal broadening become resolved. Table~\ref{tab:nyx_res} summarizes the field-space mean-squared error of the best-fit models at $z=3$. The \texttt{platypus} residual falls by roughly a factor of three relative to FGPA at the native $512^3$ resolution, while the FGPA residual saturates with resolution. We observe the same qualitative trend at $z=2$, with the improvement reaching a factor of $\sim$5 at $512^3$. This behavior is expected since the FGPA power law cannot simultaneously capture the density dependence of the neutral fraction and the thermal/velocity broadening of the small-scale field, whereas the explicit equation-of-state mapping and line-of-sight integral in \texttt{platypus} do so by construction. In the power-space fits, both models drive the $k^2$-weighted loss to small values, but \texttt{platypus} reaches lower field \emph{and} power residuals simultaneously.

The spatial morphology of the redshift-space flux in Fig.~\ref{fig:nyx_slices} makes the resolution dependence particularly clear. At $64^3$ (corresponding to 0.39 $h^{-1}$ Mpc side-length), the PM evolution has already erased most of the narrow absorption features, so the additional physical freedom of \texttt{platypus} has little structure on which to act, and the two models are nearly indistinguishable in the global error. By $256^3$--$512^3$, however, the input density and velocity fields contain a network of filaments and compact peaks whose redshift-space imprint is visible in the Nyx target. The \texttt{platypus} slices reproduce both the location and contrast of substantially more of this network, whereas the FGPA field is visually smoother and tends to distribute absorption too uniformly around the same large-scale structures.

Figures~\ref{fig:nyx_stats_z2} and \ref{fig:nyx_stats_z3} separate amplitude errors from phase errors. On large scales, $r(k)$ remains close to unity for both prescriptions, demonstrating that the PM dynamics correctly locate the dominant structures. The differences become important near the resolution-dependent nonlinear scale. Increasing resolution moves the fall-off in $r(k)$ to larger $k$ for both models, while the \texttt{platypus} transfer function stays closer to the target amplitude over the correlated range. The apparent high-$k$ upturns in some transfer curves occur only once $r(k)$ is small, and thus correspond to power with little phase coherence rather than genuine recovery of the hydrodynamical field. This illustrates why the paired diagnostics of Eqs.~\eqref{eq:transfer} and \eqref{eq:cross_correlation} are more informative for mock generation than the power spectrum alone.

\subsection{CROCODILE/Osaka Simulation Comparisons}
\label{subsec:multisim}

%three codes spanning very different numerical schemes and box sizes: the grid-based Nyx ($20\,h^{-1}$Mpc), TNG50 ($\sim 35\,h^{-1}$Mpc), and the SPH-based CROCODILE/Osaka run ($100$~$h^{-1}$Mpc). In each case we fit both models to the redshift-space flux field and compare the residual flux-field root-mean-squared error on central slices.

%For Nyx and the Osaka/CROCODILE runs, \texttt{platypus} reduces the flux-field RMSE by roughly a factor of two relative to FGPA (e.g. Osaka $512^3$: RMSE $0.20$ vs $0.35$; Nyx: $0.062$ vs $0.134$). 

%The TNG50 case highlights the limits of a single smooth temperature--density mapping in a feedback-dominated field. Such regimes are natural targets for the LLS/DLA density-enhancement terms of Appendix~\ref{app:LLS}. We additionally compare the one-dimensional line-of-sight and three-dimensional flux-contrast power spectra of the three simulations directly, providing a common statistical baseline against which both approximations are calibrated.

To demonstrate the flexibility of \texttt{platypus} across simulation methods, we perform field-level fits against the SPH-based CROCODILE/Osaka run ($100$~$h^{-1}$Mpc). We show an example line of sight in Fig. \ref{fig:fgpaplatypus}, where the \texttt{platypus} method captures both the strong absorption features as well as the overall mean-flux significantly better than the FGPA fit. In Fig.~\ref{fig:osaka_slices}, the FGPA recovers the locations of the dominant filaments but broadens them and suppresses much of the small-scale contrast. The \texttt{platypus} field contains a denser network of narrow absorption features and more closely resembles the target by eye. The Fourier diagnostics in Fig.~\ref{fig:osaka_stats} tell the same story since the \texttt{platypus} transfer function remains near unity over the scales on which the model and target are strongly correlated, while FGPA loses both amplitude and phase coherence at substantially lower $k$. The flux PDF provides an independent test of the nonlinear mapping. Here the line-of-sight model follows the hydrodynamical distribution through most of the intermediate-flux range, whereas FGPA underproduces those pixels and shifts probability toward the high-transmission tail. Matching both the phase-sensitive statistics and the PDF is important for applications to tomography, where the same mock realization is used to define structures and environments rather than only to estimate a covariance matrix.

\subsection{Absorber-level statistics}
\label{subsec:absorbers}

The two-point and one-point statistics above test the flux field as a whole; a complementary and more demanding test is whether the models reproduce the population of \emph{individual} absorbers, since the widths and strengths of lines are set directly by the temperature, small-scale density structure and peculiar velocity gradients that the two prescriptions treat differently. 

We therefore decompose a random subset of $N_{\rm los}$ skewers from each field into discrete absorption lines. Lines are identified as local minima of the transmitted flux lying between successive local maxima [with $F_{\min} < 0.95$ and a minimum separation of one pixel], and each component is fit with a Gaussian optical-depth profile,
\begin{equation}
    \begin{aligned}
    \tau(v)&=\sum_i \tau_{0,i}\,\exp\!\left[-\left(\frac{v-v_i}{b_i}\right)^2\right],\\
    \tau_{0,i}&=\frac{\sqrt{\pi}\,e^2f_\alpha\lambda_\alpha}{m_ec}\,\frac{N_{{\rm HI},i}}{b_i}.
    \end{aligned}
    \label{eq:line_decomp}
\end{equation}
where $v_i$, $b_i$ and $N_{{\rm HI},i}$ are the line centre, Doppler parameter and column density, and the prefactor evaluates to $\tau_0 \simeq 0.76\,(N_{\rm HI}/10^{13}\,{\rm cm^{-2}})\,(b/10\,{\rm km\,s^{-1}})^{-1}$ for H\,\textsc{i} Ly$\alpha$. The Gaussian form uses the same Doppler kernel as Eq.~\eqref{eq:tau_v} and is adequate for the optically thin and mildly saturated lines that dominate the forest at these column densities; we do not attempt to recover damping wings, which only become relevant for $N_{\rm HI} \gtrsim 10^{17}\,{\rm cm^{-2}}$. Blended features are fit jointly by allowing neighbouring components to overlap, and the fit is initialized from the flux minimum and the half-width of the feature [and refined by least squares in $\tau$]. Applying the identical decomposition to the target and both model fields keeps the line-finding procedure consistent across the comparison.

\begin{figure*}
    \centering
    \includegraphics[width=1.00\linewidth]{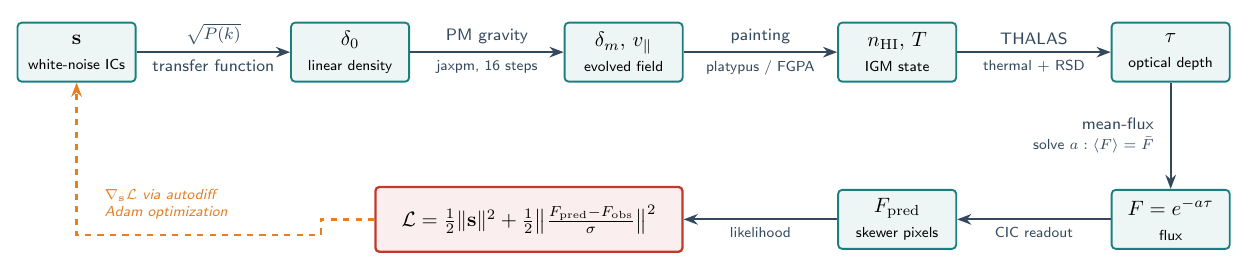}
    \caption{Differentiable TARDIS forward model used for the reconstruction tests. Whitened initial-condition amplitudes $s$ are transformed to a linear density field, evolved with a 16-step JaxPM particle-mesh solver to obtain the matter density and line-of-sight velocity, and painted into an IGM state using either \texttt{platypus} or FGPA. THALAS performs the thermal and redshift-space optical-depth calculation, after which a scalar optical-depth normalization is solved to reproduce the chosen mean flux. The flux field is sampled at the observed skewer pixels and combined with the Gaussian initial-condition prior in the loss. Automatic differentiation propagates the likelihood gradient back to $s$, which is optimized with Adam.}
    \label{fig:tardisflow}
\end{figure*}
From the resulting line catalogue we form two summary statistics. The first is the column-density distribution function per sightline,
\begin{equation}
    \frac{\dd n}{\dd\log_{10}N_{\rm HI}} = \frac{1}{N_{\rm los}}\,\frac{\Delta n(\log_{10}N_{\rm HI})}{\Delta\log_{10}N_{\rm HI}},
    \label{eq:cddf}
\end{equation}
i.e.\ the mean number of lines per skewer per dex in $N_{\rm HI}$. Because the Osaka target and its two model predictions are evaluated at the same redshift and skewer length, we omit the usual absorption-distance normalization ${\rm d}X$ and compare per-sightline counts directly. The second is the normalized distribution of fitted line Doppler parameters $p(b)$, which are distinct from the local thermal width $b_{\rm th}$, which encodes thermal broadening (Eq.~\eqref{eq:doppler_width}), pressure smoothing, and velocity-gradient contributions to the line widths and is therefore a sensitive probe of the temperature--density relation and of how redshift-space structure is assembled along the line of sight. Figure~\ref{fig:osaka_absorbers} compares both statistics. \texttt{platypus} follows the Osaka column-density distribution across the optically thin regime and reproduces the location and width of the $b$-parameter peak at $b \simeq 25$--$30\,{\rm km\,s^{-1}}$, as expected from a model that carries an explicit temperature field into the optical-depth integral. The FGPA field, by contrast, has no temperature or thermal-broadening degree of freedom and its line widths are set entirely by the smoothing of the density field and by the particle-displacement RSD scheme of Sec.~\ref{subsec:FGPA}, which spreads absorption over several pixels and yields a much broader $p(b)$ with a spurious secondary population near $b \sim 55\,{\rm km\,s^{-1}}$, together with an excess of intermediate-strength lines at $N_{\rm HI} \sim 10^{13.5}\,{\rm cm^{-2}}$. Both models under-produce the strongest systems, $N_{\rm HI} \gtrsim 10^{15}\,{\rm cm^{-2}}$, consistent with $f_{\rm HCD}=0$ in the fits presented here; this is the regime the density-enhancement term of Appendix~\ref{app:LLS} is designed to address.

%The high-density enhancement introduced in Appendix~\ref{app:LLS} is one such extension; temperature scatter or explicit environmental dependence would be natural next steps if feedback-dominated simulations are a primary calibration target.

%\subsection{Fitting to Observed Power Spectra: Sherwood}

%Finally, to connect directly to survey-level statistics, we fit \texttt{platypus} to the three-dimensional flux power spectrum of the Sherwood-Forest simulation suite at $z=2.8$. Because a single simulation box cannot span the full dynamic range of interest, we implement a \emph{joint multi-box} likelihood that combines a large box (constraining $k\sim0.3$--$1\,h\,{\rm Mpc}^{-1}$) with a small, high-resolution box (constraining $k\sim1$--$3\,h\,{\rm Mpc}^{-1}$) in a single differentiable objective, with a per-box parameter multiplier allowing for residual box-dependent calibration. The gradient-based fit recovers a single physical parameter set that reproduces the flux power spectrum across the combined range $k\sim0.3$--$3\,h\,{\rm Mpc}^{-1}$.

\section{Initial Density Reconstruction with TARDIS}
\label{sec:tardis}

The forward-model comparisons above ask whether the hydrodynamical flux field can be generated from a known matter realization. Tomographic inference is more demanding since only a sparse subset of noisy line-of-sight pixels is observed, and the matter field itself must be inferred. We therefore embed \texttt{platypus} in the Tomographic Absorption Reconstruction and Density Inference Scheme (TARDIS; \citealt{2019TARDIS,2021TARDISII}), which optimizes the initial conditions of a cosmological volume so that the evolved forward model matches the observed absorption skewers.
\subsection{TARDIS Optimization Overview}
\label{subsec:tardis_overview}

Figure~\ref{fig:tardisflow} summarizes the calculation. The optimization variables are whitened primordial initial-condition amplitudes $\bs$, for which the negative log Gaussian prior is $\|\bs\|^2/2$ up to a constant. A cosmological transfer function converts these amplitudes to the linear density field, JaxPM evolves the particles to the target redshift and returns the matter density and line-of-sight velocity, and the IGM painting stage maps those fields to $n_{\rm HI}$ and $T$. We compare two otherwise identical pipelines: an ``FGPA reconstruction'', closely corresponding to the original TARDIS prescription, and a ``\texttt{platypus} reconstruction'' using the line-of-sight model previously introduced. Our line of sight integration code then produces the redshift-space optical depth and flux, and a global optical-depth rescaling is solved to enforce the adopted mean transmission.  

We denote the sampling and pixel-averaging operator by $\mathcal B_q$, where the integer $q$ sets the coarsening factor and $\ell_{\rm pix}=qL/N$ for a native grid of $N$ cells per side in a box of comoving length $L$. For cubic averaging followed by readout at the observed positions,
\begin{equation}
  (\mathcal B_qF)(\bm X)=\frac{1}{q^3}\sum_{\bm x\in\mathrm{pix}_q(\bm X)}F(\bm x),
\qquad \ell_{\rm pix}=q\frac{L}{N}.
\label{eq:pixel_operator}
\end{equation}

% EDITOR CHECK: the q^3 normalization above preserves the draft's cubic
% binning equation. If the code averages only along a skewer, replace it
% by 1/q and define pix_q as a one-dimensional pixel group.
%--------------------------------------------------------------------------------------------------------------

All steps are implemented in JAX with differentiable functions, so gradients of the posterior objective with respect to the full initial-condition field are obtained by automatic differentiation through both JaxPM and the \lya forward model. The point of this experiment is not just to improve the fit to the observed pixels since an overly flexible mapping could do so without recovering the correct three-dimensional phases. We therefore evaluate the reconstructions using unsmoothed field slices and the phase and amplitude diagnostics in Eqs.~\eqref{eq:cross_correlation} and \eqref{eq:transfer}. 

\begin{figure*}
    \centering
    \includegraphics[width=0.9\linewidth]{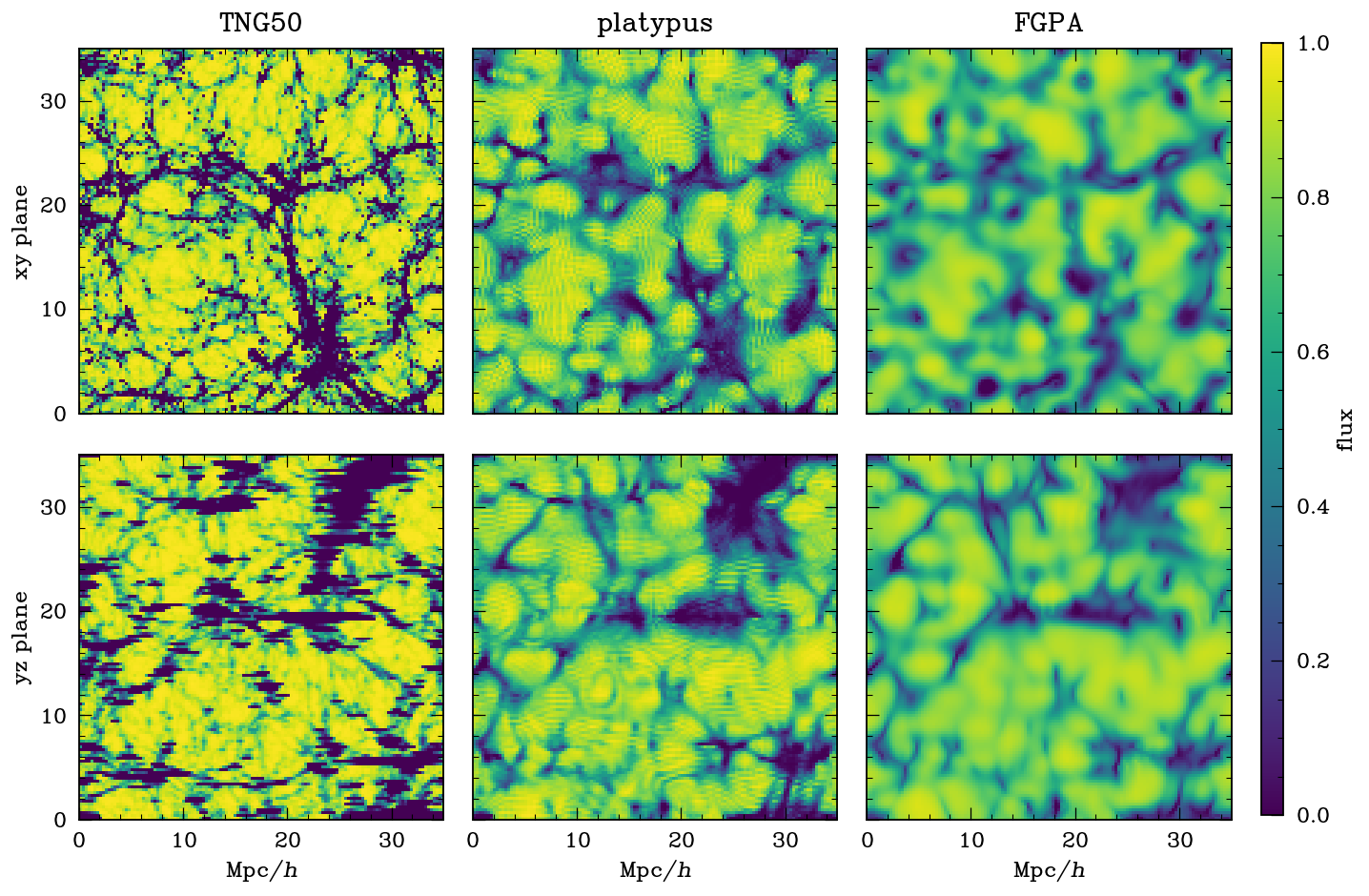}
    \caption{Unsmoothed transmitted-flux slices for the TARDIS mock reconstruction test. The left column shows the TNG50 target in two orthogonal planes; the middle and right columns show the fields generated from the \texttt{platypus}- and FGPA-based reconstructed initial conditions, respectively. Both reconstructions recover the dominant large-scale absorption structures from the sparse skewer data, but the \texttt{platypus} solution retains visibly sharper filaments and more small-scale contrast.}
    \label{fig:tardis_slices}
\end{figure*}

\begin{figure}
    \centering
    \includegraphics[width=0.99\linewidth]{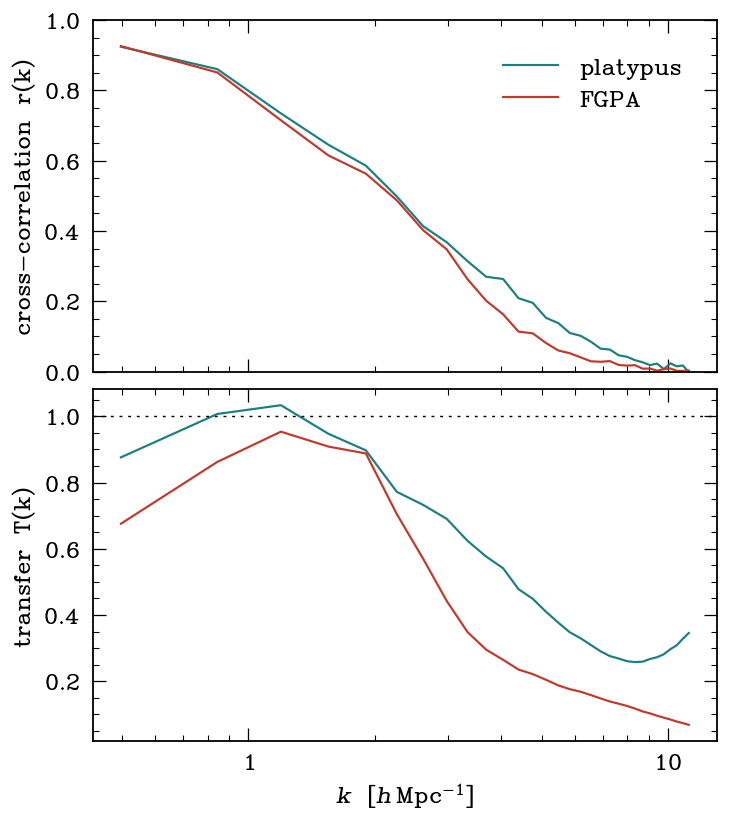}
    \caption{Fourier-space reconstruction diagnostics for the TARDIS comparison in Fig.~\ref{fig:tardis_slices}. Top: cross-correlation coefficient $r(k)$ (Eq.~\eqref{eq:cross_correlation}) between reconstructed and reference flux fields. Bottom: transfer function $\mathcal T(k)$ (Eq.~\eqref{eq:transfer}), measuring the recovered fluctuation amplitude. The two forward models give very similar large-scale phase recovery, while the \texttt{platypus} reconstruction retains higher correlation and substantially more power on intermediate and small scales.}
    \label{fig:tardis_stats}
\end{figure}

\subsection{Reconstruction from TNG50}
\label{subsec:tardis_recon}
For the reconstruction we minimize the negative log posterior, represented schematically in Fig.~\ref{fig:tardisflow},

\begin{equation}
  \begin{aligned}
  \mathcal L_{\rm MAP}(\bs)&=-\ln p(\bs\mid\mathbf d,\btheta,\bphi)\\
  &=\frac{1}{2\sigma_N^2}\sum_{p\in\mathcal P_{\rm obs}}
  \left[(\mathcal B_qF)_p-d_p\right]^2\\
  &\quad+\frac{1}{2}\|\bs\|^2+\mathrm{const}.
  \end{aligned}
  \label{eq:map_objective}
\end{equation}
Here $\mathcal P_{\rm obs}$ is the set of observed skewer pixels and $\sigma_N$ is their assumed independent Gaussian noise standard deviation. For this demonstration, we use 500 randomly placed sight-lines in the box, corresponding to an average sight-line separation of 1.57 $h^{-1}$ Mpc and a signal to noise drawn from a distribution ranging from 2 to 10, following \citet{2019TARDIS}. This is an idealized high-density survey configuration corresponding to next-generation ELTs.

The first variable-dependent term in Eq. \ref{eq:map_objective} is the negative log pixel likelihood, and the second is the standard-normal initial-condition prior. Cosmology and painting parameters are fixed in this MAP problem. At each evaluation, a scalar optical-depth normalization $A_\tau$ is solved so that $\langle\exp(-A_\tau\tau_0)\rangle$ matches the adopted mean transmission, using the conditioning described in Eq.~\eqref{eq:mean_flux_conditioning}. This separates the information carried by spatial fluctuations from an overall mean-flux calibration and prevents the optimizer from using the initial density amplitude simply to absorb a global normalization offset.

The qualitative reconstruction is shown in Fig.~\ref{fig:tardis_slices}. Both pipelines recover the positions of the broad absorption complexes, demonstrating that the large-scale information is already robust to the choice of IGM prescription. The difference appears in the texture within and around those structures. The FGPA reconstruction is smoother and tends to merge neighboring features, while the \texttt{platypus} reconstruction contains sharper filamentary absorption and a wider range of local flux values. Because the panels are shown without an additional smoothing kernel, this comparison exposes differences in the forward model that would be partially hidden in conventional several-$h^{-1}$Mpc-smoothed tomography maps.

The Fourier diagnostics in Fig.~\ref{fig:tardis_stats} quantify this behavior. The cross-correlation coefficients of the two reconstructions are nearly identical on the largest scales and remain high through $k\sim 1\,h\,\mathrm{Mpc}^{-1}$, indicating that replacing the FGPA does not compromise the modes for which the sparse data are already informative. At larger $k$, the \texttt{platypus} curve remains systematically above the FGPA curve, showing that the improved forward model preserves phase information deeper into the nonlinear regime. The transfer functions differ more strongly with \texttt{platypus} staying near unit response around the best-constrained scales and then declines gradually, whereas the FGPA reconstruction loses amplitude much more rapidly. Around a few $h\,\mathrm{Mpc}^{-1}$, the recovered amplitude in the \texttt{platypus} reconstruction is roughly a factor of two larger than for FGPA, consistent with the additional small-scale structure visible in Fig.~\ref{fig:tardis_slices}.

This analysis demonstrates the practical reason for fitting the forward model at the field level. Two prescriptions can reproduce similar large-scale flux statistics while implying different gradients with respect to the initial conditions. In a reconstruction, those gradients determine which three-dimensional structures are favored between the observed sightlines. A more faithful redshift-space mapping therefore improves not only mock spectra but also the inverse map from absorption to matter, particularly near the resolution scale where thermal broadening, peculiar velocities, and nonlinear neutral-fraction physics become comparable to the tomographic information content.

\section{Field Level Inference with \texttt{platypus}}
\label{sec:fli}

Having established MAP reconstruction at fixed cosmology in Sec.~\ref{sec:tardis}, we now infer the initial-condition amplitudes $\bs$, cosmological parameters $\btheta$, and painting parameters $\bphi$ jointly. The forward model is unchanged; the likelihood, prior parameterization, and sampling strategy are specified below. Coverage tests, feedback-model comparisons, and marginalization over observational systematics remain for future work. 

Our approach in this section closely follows that in \citet{2025JCAP...12..039S}. In that work, they performed field-level cosmological inference by jointly sampling initial conditions, galaxy bias, and cosmological parameters. Notably, however, that approach and related work \citep{2024PhRvL.133v1006N,2025arXiv250909673A,2026A&A...711A..94A} has mostly been limited to self-consistent or nearly self-consistent modeling; i.e. both the mock tested and the forward model are both bias models. By construction, these approaches are limited to the perturbative and mildly nonlinear regime. In this section, we use a Nyx hydrodynamical simulation for our data, which should lead us to expect model mis-specification to bias our results to some degree. 

Note that we do not attempt the same inference task with the FGPA procedure. The significant power deficit and scale mismatch shown in Fig.~\ref{fig:nyx_stats_z2} would result in significant biases and poor convergence properties.

%Our explorations currently indicate that attempting to jointly fit the initial conditions, the gas parameters, the cosmological parameters with broad priors is numerically challenging as the chains quickly diverge in the current setup. We therefore limit ourselves to the more modest task of using Nyx-like priors.

\subsection{Forward model to flux}
\label{subsec:mean_flux}

We apply the mean-flux conditioning already used for the MAP reconstruction (Sec.~\ref{subsec:tardis_recon}). The raw optical depth $\tau_0$ is rescaled at every model evaluation:
\begin{align}
    \tau(\bm x)&=A_\tau\tau_0(\bm x;\bs,\btheta,\bphi),\nonumber\\
    \frac{1}{N^3}&\sum_{\bm x}\exp[-A_\tau\tau_0(\bm x)]=\Fbar.
    \label{eq:mean_flux_conditioning}
\end{align}
As is standard for \lya forest mocks \citep[e.g.][]{2015nyxlya}, $A_\tau$ is determined by the adopted mean transmission rather than sampled independently. We use 20 unrolled, bracketed Newton iterations, following the TARDIS forward model \citep{2019TARDIS}, so the dependence of $A_\tau$ on $(\bs,\btheta,\bphi)$ is included in the gradients. This conditions out the overall optical-depth amplitude associated with the photoionization rate, $\Omega_{\rm b}$, and gas-density normalization; the gas normalization is consequently fixed to its $\Omega_{\rm b}$-consistent value in the joint fit.

%--------------------------------------------------------------------------------------------------------------
\subsection{Likelihood}
\label{subsec:fli_likelihood}

The pixel likelihood is the same Gaussian data term used in Eq.~\eqref{eq:map_objective}, now evaluated while varying all three parameter blocks:
\begin{equation}
    \begin{aligned}
    \ln\mathcal L(\mathbf d\mid\bs,\btheta,\bphi)
    ={}&-\frac{1}{2\sigma_N^2}\sum_{p\in\mathcal P_{\rm obs}}
    \left[(\mathcal B_qF)_p-d_p\right]^2\\
    &+\mathrm{const}.
    \end{aligned}
    \label{eq:pixel_likelihood}
\end{equation}
The field prior enters separately in Sec.~\ref{subsec:sampling}. We add a resolution criterion based on $\mathcal R(k)$ from Eq.~\eqref{eq:residual_noise}. The skewer pixel size $\ell_{\rm pix}$ is chosen such that the forward-model error, measured at the true initial conditions and cosmology on a hydrodynamic reference simulation, is below the noise for all wavenumbers the likelihood resolves:
\begin{equation}
  \mathcal R(k)<1\quad\text{for}\quad k<k_{\rm Ny}^{\rm pix}=\frac{\pi}{\ell_{\rm pix}}.
  \label{eq:resolution_criterion}
\end{equation}
\begin{equation}
      \Delta=\mathcal B_qF(\bs_{\rm true},\btheta_{\rm true},\bphi)-\mathcal B_qF_{\rm ref}.
      \label{eq:model_residual}
\end{equation}
  where $P_N(k)$ is the power spectrum of the pixel noise (averaged over noise realizations). Model error that exceeds the noise at resolved scales can bias the reconstructed field and, through the field prior, the cosmology. We test for this mechanism using the diagnostics in Sec.~\ref{subsec:validation}.

%--------------------------------------------------------------------------------------------------------------
\subsection{Parameterisation and priors}
\label{subsec:priors}

Unlike the standard-normal coordinates used for fixed-cosmology MAP reconstruction (Eq.~\eqref{eq:map_objective}), we will use a sampling coordinates that carries a mode-dependent prior variance. The primordial linear density is written in terms of a real, Fourier-packed field $\bs$ with a cosmology-dependent, preconditioned transfer:
\begin{equation}
  \delta_{\rm L}(\bm k) = \frac{\sqrt{P_{\rm L}(k;\btheta)}}{S(\bm k;\btheta)}\; s(\bm k),\qquad s(\bm k)\sim\mathcal{N}\!\left(0,\,S^2(\bm k;\btheta)\right),
\label{eq:preconditioned_field}
\end{equation}
  so that $\delta_{\rm L}\sim\mathcal{N}(0,P_{\rm L})$ for any $S$ (the packed real representation and the cosmology-dependent transfer follow \citealt{2025JCAP...12..039S}). The scale is chosen to approximate the posterior width of each mode, generalizing the dynamic Kaiser preconditioning of \citet{2025JCAP...12..039S}, in which $n_{\rm eff}B(k)$ is the tracer number density per cell and the Kaiser factor follows \citet{1987MNRAS.227....1K},
\begin{equation}
  \begin{aligned}
  S^2(\bm k;\btheta)&=1+n_{\rm eff}B(k)\big[D(a)(1+f(a)\mu^2)\big]^2\\
  &\quad\times P_{\rm L}(k;\btheta),\qquad \mu=\hat{\bm k}\cdot\hat{\bm n}.
  \end{aligned}
\label{eq:preconditioning}
\end{equation}
  Here $\hat{\bm n}$ is the line-of-sight direction and $B(k)$ is a static per-$k$ measured amplitude. Because $S$ follows $P_{\rm L}(k;\btheta)$, well-measured modes do not have to move when the cosmology moves. With $B=0$ (pure prior whitening) the posterior Hessian of $\bs$ has a condition number $\mathcal{O}(10^5)$; with the measured $B$ it is $\mathcal{O}(10)$.

To calibrate the scale in Eq.~\eqref{eq:preconditioning}, at the MAP field $\bs^\star$ (fixed $\btheta,\bphi$) the curvature of $\ln p$ is estimated per logarithmic $k$-shell $\mathcal{K}$ with random unit vectors $v$ supported on the shell and finite differences of the gradient,
\begin{equation}
  c_{\mathcal{K}} = \mathrm{median}_v\;\frac{v^{\sf T}\big[\nabla\ln p(\bs^\star-\epsilon v)-\nabla\ln p(\bs^\star+\epsilon v)\big]}{2\epsilon},
  \label{eq:shell_curvature}
\end{equation}
  \begin{equation}
  S_{\rm meas}(k) = \max\!\big(\sqrt{c_{\mathcal{K}}},\,1\big),
\label{eq:measured_scale}
\end{equation}
  We combine Eqs.~\eqref{eq:shell_curvature} and \eqref{eq:measured_scale} to set
\begin{equation}
  B(k) = \frac{S_{\rm meas}^2(k)-1}{n_{\rm eff}\,\big[D(1+f\mu^2)\big]^2 P_{\rm L}(k;\btheta_{\rm fid})},
\label{eq:preconditioning_amplitude}
\end{equation}
  interpolated log-linearly in $k$. This is a shell-averaged diagonal approximation of the posterior Hessian, in the spirit of the mass-matrix choices of Hamiltonian field-level samplers \citep{2013MNRAS.432..894J}.
  
Cosmological parameters are sampled in standardised coordinates through the truncated-normal transport of \citet{2025JCAP...12..039S},
\begin{equation}
  \theta = \mu_\theta + \varsigma_\theta\,\Phi^{-1}\!\Big(\Phi(a_\theta) + \Phi(x)\,\big[\Phi(b_\theta)-\Phi(a_\theta)\big]\Big),
  \label{eq:parameter_transport}
\end{equation}
  \begin{equation}
  a_\theta=\frac{\theta_{\rm low}-\mu_\theta}{\varsigma_\theta},\ b_\theta=\frac{\theta_{\rm high}-\mu_\theta}{\varsigma_\theta},
\label{eq:transport_bounds}
\end{equation}
  with $x\sim\mathcal N(0,1)$ and $\Phi$ the standard-normal cumulative distribution function. The bounds in Eq.~\eqref{eq:transport_bounds} specify the truncation.

The transport scale $\varsigma_\theta$ must keep the posterior at $|x|\lesssim$ a few. For small $\varsigma_\theta$ the log-Jacobian $\ln|\dd\theta/\dd x|$ becomes numerically singular in single precision far in the tails. We use $\varsigma_\theta=0.1$ as a compromise to balance numerical stability and sample mixing.

For $\mathcal N$ we use mean and variance; for $\mathcal{TN}_{[l,u]}$ we quote the parent-normal mean and variance with truncation to $[l,u]$. Thermal/painting parameters have narrow priors motivated by independent fits of the same painting to Nyx simulations used in Sec.~\ref{subsec:nyxfit}: 
\begin{equation}
  \begin{aligned}
  \gamma&\sim\mathcal N(1.667,0.0035^2),\\
  T_0&\sim\mathcal{TN}_{[0,\infty)}\big(2.5\times10^4\,{\rm K},8\times10^3\,{\rm K}\big).
  \end{aligned}
\label{eq:thermal_priors}
\end{equation}
  smoothing scales $\sigma_t,\sigma_r\sim\mathcal{TN}_{[0,\infty)}$ with means and widths of order the grid scale. $T_0$ is sampled in units of $10^4$\,K so that all sampled coordinates are $\mathcal{O}(1)$.

%--------------------------------------------------------------------------------------------------------------
\subsection{Initialisation}
\label{subsec:initialisation}

We initialize our chains starting with the MAP field, using a similar process as described in Sec.~\ref{sec:tardis}. In particular, we find $\bs^\star = \arg\max_{\bs}\big[\ln\mathcal{L} + \ln p(\bs)\big]$ at fiducial $(\btheta,\bphi)$, as in optimisation-based field-level reconstructions \citep{seljak2017towards,2018Horowitz,2019TARDIS}. Since the MAP is Wiener-like, well-measured large-scale modes are recovered in phase but strongly shrunk ($\sqrt{\langle s^{\star2}\rangle_{\mathcal{K}}}\approx 0.1$--$0.5$). Started from $\bs^\star$, chains recover the amplitude of the largest-scale modes only over many hundreds of iterations, and a free $\sigma_8$ follows the shrunk field. The starting field is rescaled per $k$-shell:
\begin{equation}
    s_0(\bm k)=\frac{s^\star(\bm k)}{\sqrt{\langle|s^\star|^2\rangle_{\mathcal K(k)}}}.
    \label{eq:chain_initialisation}
\end{equation}
This preserves the MAP phases while restoring unit shell variance in the rescaled coordinates. In the preconditioned parameterization of Eq.~\eqref{eq:preconditioned_field}, the prior variance of $s$ is $S^2$ rather than unity, so the coordinate on which this initialization acts must be specified consistently.
% EDITOR CHECK: confirm whether Eq. (chain_initialisation) is applied to
% s itself or to the unit-prior coordinate u=s/S. If applied to u, the
% corresponding s_0 includes a factor S(k;theta_fid). The original rule
% is retained here rather than changing the stated sampling algorithm.

%--------------------------------------------------------------------------------------------------------------
\subsection{Sampling}
\label{subsec:sampling}

 Combining our likelihood term and prior for the parameters, the target density in the sampled cosmological coordinates $\bm z$, with $\btheta=\btheta(\bm z)$ from Eq.~\eqref{eq:parameter_transport}, is
 \begin{equation}
 \begin{aligned}
  \ln p(\bs,\bm z,\bphi\mid\mathbf d)
  ={}&\ln\mathcal L(\mathbf d\mid\bs,\btheta(\bm z),\bphi)\\
  &+\ln\mathcal N(\bs;0,\operatorname{diag}S^2(\btheta(\bm z)))\\
  &+\ln p(\btheta(\bm z))+\ln p(\bphi)\\
  &+\ln\left|\det\frac{\partial\btheta}{\partial\bm z}\right|+\mathrm{const}.
  \end{aligned}
 \label{eq:joint_posterior}
\end{equation}
 The data term is Eq.~\eqref{eq:pixel_likelihood}; the field prior is Eq.~\eqref{eq:preconditioned_field}, including its cosmology-dependent normalization. The Jacobian is included because Eq.~\eqref{eq:joint_posterior} is a density in $\bm z$, whereas $p(\btheta)$ is defined in physical coordinates. We sample the field $\bs$ and the parameters $(\btheta,\bphi)$ jointly with the No-U-Turn Sampler \citep[NUTS;][]{2011arXiv1111.4246H} as implemented in \textsc{BlackJAX} \citep{2024arXiv240210797C}.

Warm-up proceeds in two stages. (i) Field-only window adaptation \citep{2017JSS....76....1C} at fixed $(\btheta,\bphi)$ gives a diagonal inverse mass matrix $M^{-1}_{\bs}$ and step size $\epsilon_1$. (ii) Joint warm-up with the metric frozen,
\begin{equation}
  M^{-1} = \mathrm{diag}\big(M^{-1}_{\bs},\ \varsigma_{\phi,\rm post}^2,\ \varsigma_{z,\rm post}^2\big),
\label{eq:sampling_metric}
\end{equation}
  where the parameter entries are set from expected posterior widths in the sampled coordinates $(\bphi,\bm z)$, and only the step size is adapted by dual averaging \citep{nesterov2009primal,2011arXiv1111.4246H} towards acceptance $0.8$.
% CHECK: target acceptance used for the chains of Fig. fig:fli_corner.
Adapting the full metric during this stage is avoided since the cosmology transient drives the field variance estimate to $\sim10^{-3}$ and the chain onto a ridge. Divergent transitions (i.e. spikes in energy along integrated path, see \citet{2017arXiv170102434B}) are counted as zero acceptance and never advance the state. Trajectories are capped at $2^7-1$ leapfrog steps. We run five chains that share the data and the starting field but use independent sampler seeds, each with 200 warm-up transitions and up to 800 samples, and stack them after discarding burn-in.
% CHECK: four chains have 800 samples, one has 704.

%--------------------------------------------------------------------------------------------------------------
\subsection{Validation and evaluation criteria}
\label{subsec:validation}

We evaluate the joint inference at three levels: forward-model agreement at the truth, sampler convergence, and posterior predictive recovery. The data are the $z=2$ redshift-space flux of a Nyx simulation in a $25\,h^{-1}{\rm Mpc}$ box ($\Omega_{\rm m}=0.27$, $\sigma_8=0.80$), modeled on a $128^3$ mesh with the likelihood of Eq.~\eqref{eq:pixel_likelihood} evaluated on pixels of $\ell_{\rm pix}=1.56\,h^{-1}{\rm Mpc}$ with pixel noise of $\sigma_N=0.2$. In other words, this is a uniform grid of $\sim 256$ sightlines with $1.56\,h^{-1}{\rm Mpc}$  transverse spacing and assuming a spectrograph resolving power of $R\equiv \lambda/\Delta\lambda\approx 1000$.
This corresponds roughly to a survey targeting $r\approx 25$ magnitude background sources over a CLAMATO-like footprint--- easily achievable with next-generation 30m+ class telescopes (see \citealt{Lee2014Theory}).

The painting parameters are held at the values calibrated on this simulation (Sec.~\ref{subsec:nyxfit}) by priors of fractional width $0.25$ per cent, so that the sampled degrees of freedom are effectively the field and $(\Omega_{\rm m},\sigma_8)$. Attempting to fit both the parameter and the field with broad priors results in poor mixing and will require additional treatment beyond the scope of this work. 

Before sampling, we evaluate the forward model at the true initial conditions and cosmology. The transfer and cross-correlation are those of Eqs.~\eqref{eq:transfer} and \eqref{eq:cross_correlation}, and the residual-to-noise ratio is that of Eq.~\eqref{eq:residual_noise} at the likelihood resolution. The residual of Eq.~\eqref{eq:model_residual} has an rms of $0.022$, about $11$ per cent of the noise, and $\mathcal R(k)=0.02$--$0.06$ at all resolved $k$, so the criterion of Eq.~\eqref{eq:resolution_criterion} is met by more than an order of magnitude.

\begin{figure}
    \centering
    \includegraphics[width=0.99\linewidth]{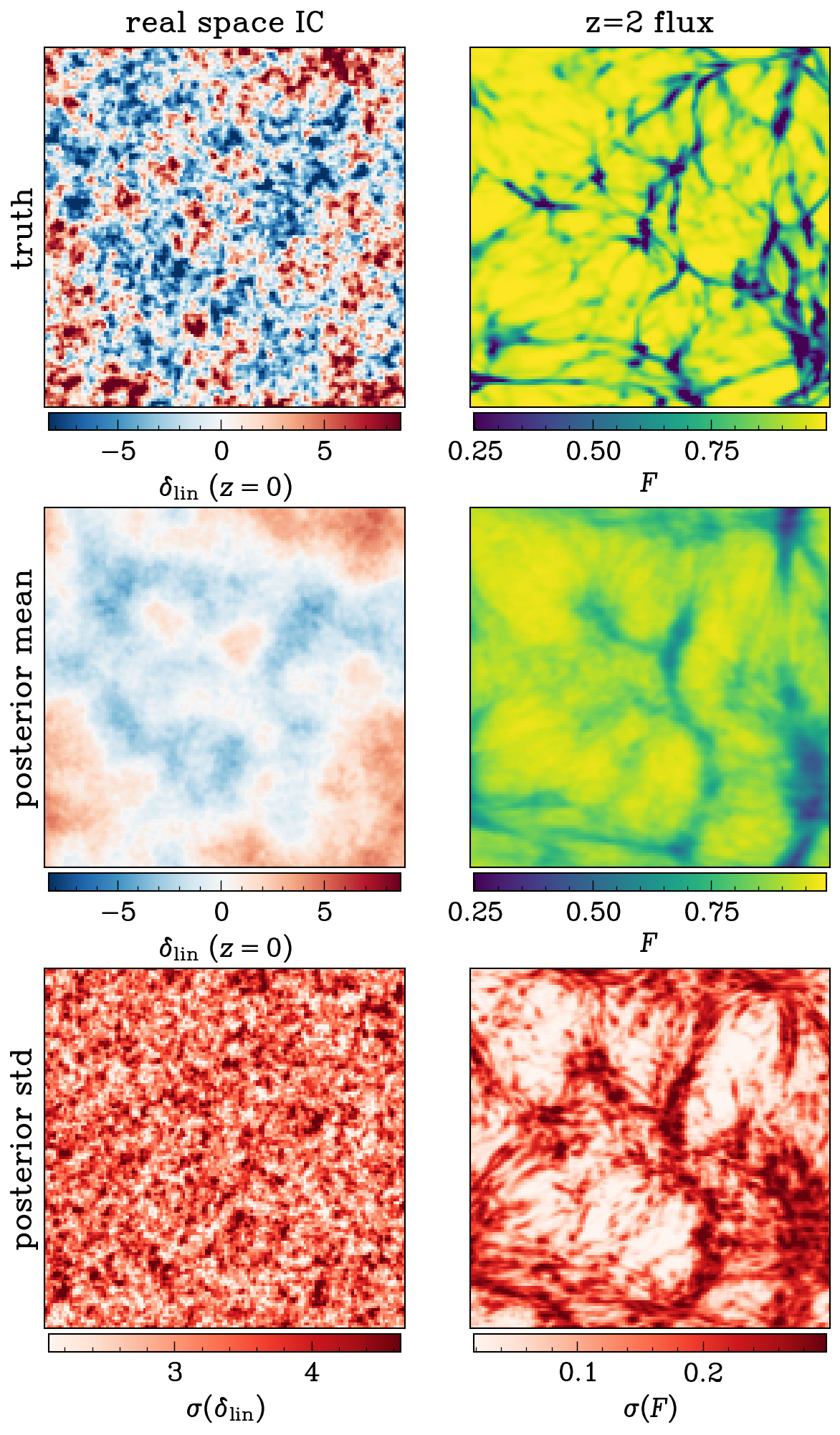}
    \caption{Field-level posterior from the joint NUTS run of Sec.~\ref{sec:fli}. Columns show the real-space linear initial conditions $\delta_{\rm L}$ (extrapolated to $z=0$, left) and the $z=2$ transmitted flux $F$ (right); rows show the truth from the Nyx simulation (top), the posterior mean (middle) and the per-voxel posterior standard deviation (bottom) for the same slice. The posterior mean recovers the large-scale phases of both fields but is visibly smoothed, as expected for a Wiener-like estimate in which poorly constrained small-scale modes are suppressed toward zero. The posterior standard deviation of the flux is largest in and around the absorbing filaments, while that of the initial conditions remains close to the prior width on the smallest scales.}
    \label{fig:fli_fields}
\end{figure}

\begin{figure}
    \centering
    \includegraphics[width=0.99\linewidth]{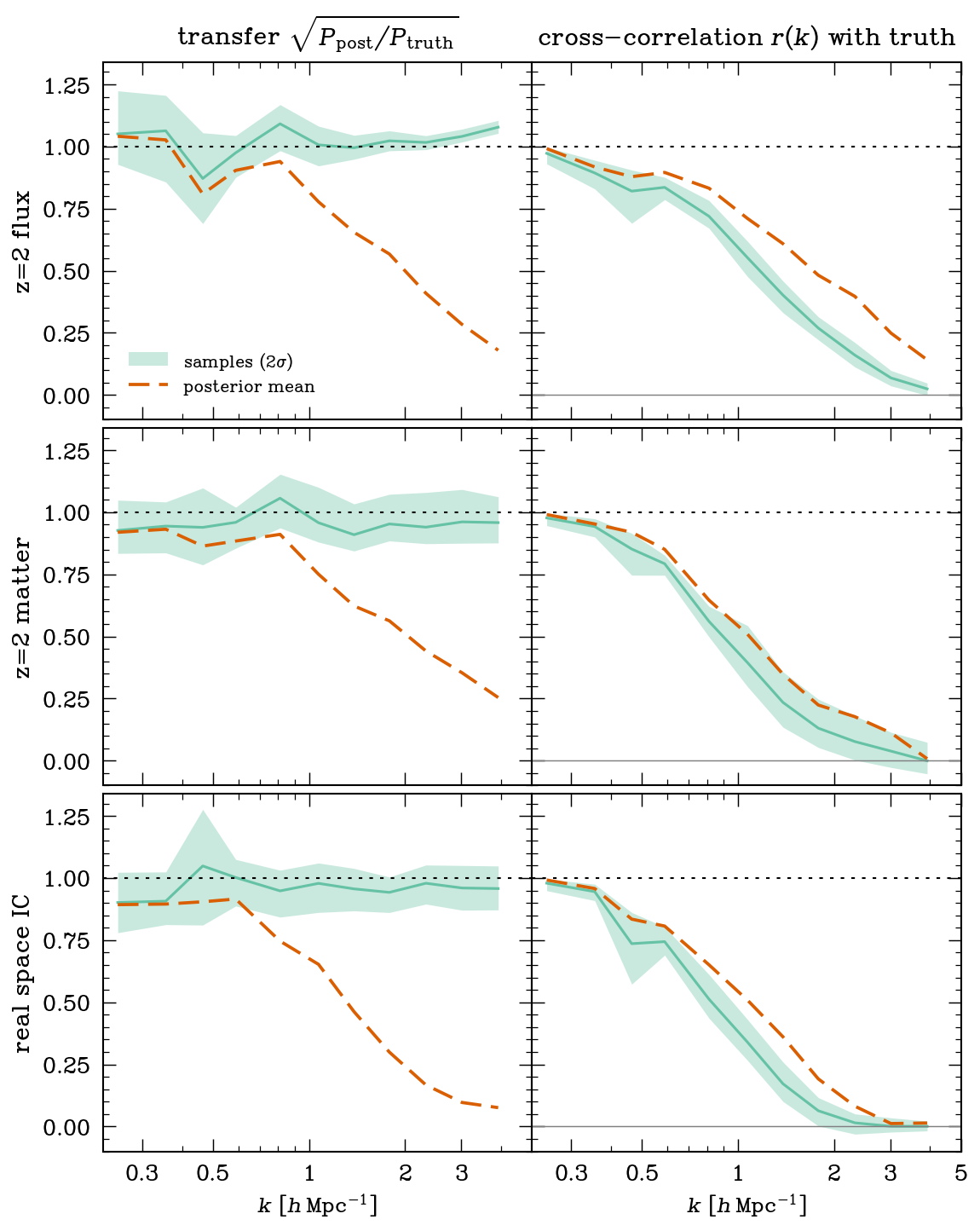}
\caption{Fourier-space diagnostics of the posterior samples relative to the true fields, as defined in Eqs.~\eqref{eq:transfer} and \eqref{eq:cross_correlation}. Left: transfer function $\mathcal T(k)$; right: cross-correlation coefficient $r(k)$ with the truth. Rows show the $z=2$ flux, the $z=2$ matter density and the real-space initial conditions. Shaded bands give the $2\sigma$ range over individual posterior samples and the dashed curve the posterior mean. Individual samples retain a transfer function near unity at all resolved $k$, whereas the posterior mean is progressively suppressed toward small scales where the data are uninformative. The cross-correlation declines smoothly from $r\simeq1$ on the largest scales to $r\simeq0$ by $k\sim3$--$4\,h\,{\rm Mpc}^{-1}$.}
    \label{fig:fli_spectra}
\end{figure}

Figures~\ref{fig:fli_fields} and \ref{fig:fli_spectra} show the field posterior and its Fourier diagnostics, using the conventions of Sec.~\ref{subsec:metrics}. Individual posterior samples and the posterior mean are assessed separately because averaging suppresses uncertain modes even when the samples retain their expected power.

\begin{figure*}
    \centering
    \includegraphics[width=0.85\linewidth]{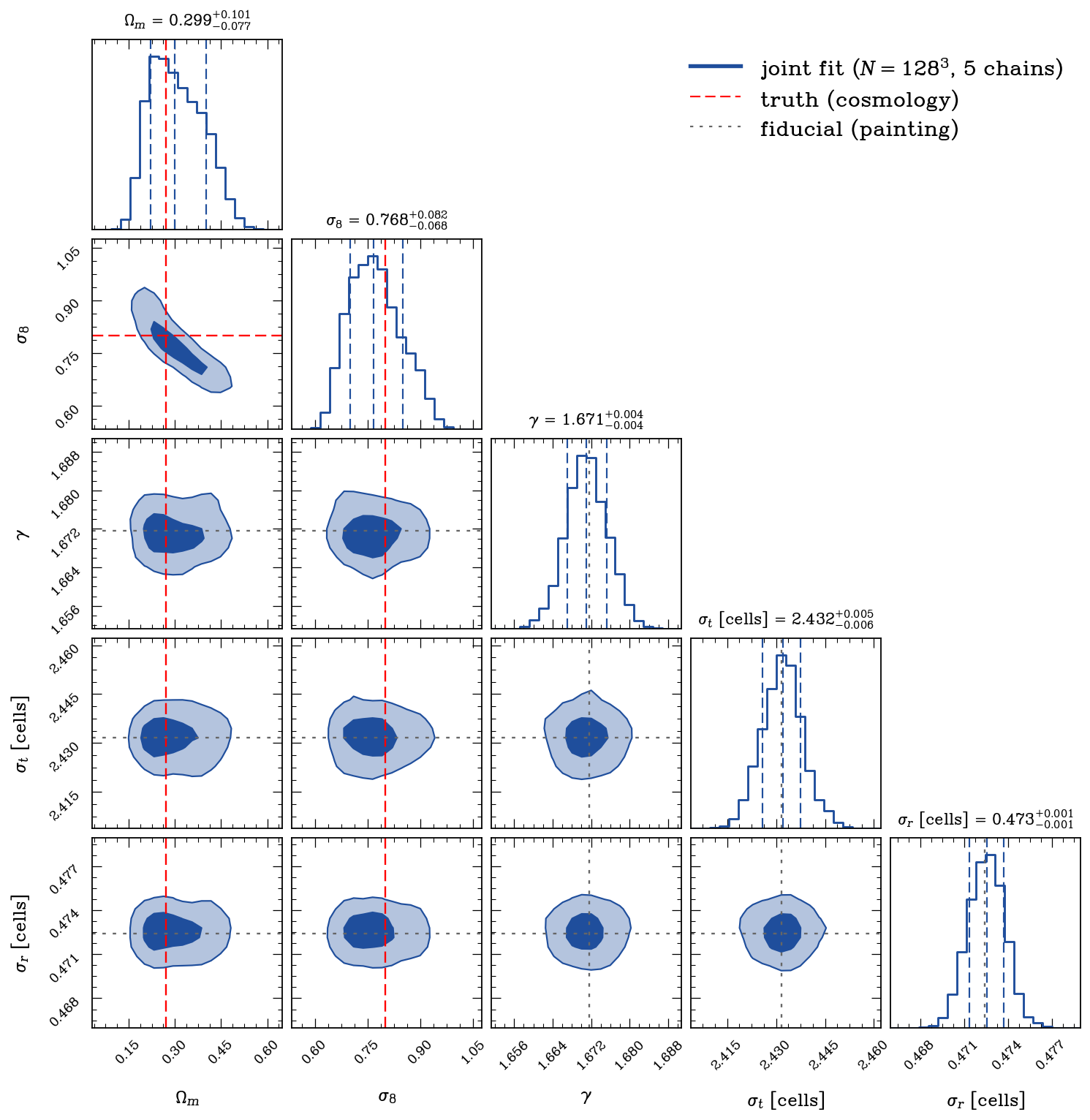}
\caption{Marginal posterior distributions of the cosmological parameters $(\Omega_{\rm m},\sigma_8)$ and the \texttt{platypus} painting parameters $(\gamma,\sigma_t,\sigma_r)$ from the joint field-level fit to the Nyx flux field on a $128^3$ grid, with the initial-condition modes marginalized over. Five chains with independent sampler seeds are stacked. Contours enclose 68 and 95 per cent of the samples. Red dashed lines mark the true cosmology of the simulation and grey dotted lines the calibrated painting values. We recover $\sigma_8=0.768^{+0.082}_{-0.068}$ and $\Omega_{\rm m}=0.299^{+0.101}_{-0.077}$, both consistent with the truth. The painting constraints are set by the tight informative priors.}
    \label{fig:fli_corner}
\end{figure*}

The marginalized constraints from the five stacked chains (Fig.~\ref{fig:fli_corner}) are $\sigma_8=0.768^{+0.082}_{-0.068}$ and $\Omega_{\rm m}=0.299^{+0.101}_{-0.077}$, consistent with the simulation cosmology. The two parameters are strongly anticorrelated (correlation coefficient $-0.91$). Individual chains sit at different positions along this direction, with means between $(\Omega_{\rm m},\sigma_8)=(0.24,0.81)$ and $(0.41,0.70)$, while the combination measured across it,
\begin{equation}
  S\equiv\sigma_8\left(\frac{\Omega_{\rm m}}{0.27}\right)^{0.18},
  \label{eq:S_ridge}
\end{equation}
is stable, $S=0.75$--$0.83$ against a true value of $0.80$. For this case, the painting parameters do not correlate with the cosmology in the stacked sample ($|\rho|<0.05$); with $0.25$ per cent priors a one-sigma change in any of them moves $\Omega_{\rm m}$ or $\sigma_8$ by less than a tenth of the posterior width. This single test therefore demonstrates feasibility with the strong painting prior, but does not demonstrate coverage across realizations or robustness to the painting calibration--- we leave this to future work.

\subsubsection{Sampler health and convergence}

For every chain we monitor the number of divergent transitions, the mean acceptance probability, and the fraction of transitions that terminate at the tree-depth cap. None of the five chains has a divergent transition, and the mean acceptance after burn-in is $0.66$--$0.73$. All transitions, however, reach the cap of $2^7-1$ leapfrog steps, which indicates that the trajectories are shorter than the longest correlation length of the posterior and that successive samples are strongly correlated along its least constrained direction.

We quantify this with the split-$\hat R$ statistic \citep{GelmanRubin92,Vehtari21}, computed over $m$ half-chains of length $n$, and with the bulk effective sample size obtained from the chain-averaged autocorrelation $\rho_t$, truncated with Geyer's initial positive sequence \citep{Geyer92,Vehtari21},
\begin{equation}
  \hat R=\sqrt{\frac{\tfrac{n-1}{n}W + \tfrac{1}{n}B}{W}},\qquad
  \mathrm{ESS}=\frac{m\,n}{1+2\sum_{t=1}^{t_{\max}}\rho_t},
\label{eq:convergence_diagnostics}
\end{equation}
where $W$ is the mean within-chain variance and $B/n$ the variance between chain means. The effective sample size of $\sigma_8$ is $12$--$20$ per chain, about $80$ for the stack, and we find $\hat R=1.63$, $1.47$ and $1.53$ for $\Omega_{\rm m}$, $\sigma_8$ and $S$. The between-chain variance is dominated by the position of each chain along the $\Omega_{\rm m}$--$\sigma_8$ degeneracy, which individual chains traverse only once or twice in $800$ samples. The stacked posterior is shown in Fig.~\ref{fig:fli_corner}.

The field itself equilibrates much faster than the cosmological parameters. We follow its burn-in through the transfer and coherence of the sampled linear density with the true initial conditions, evaluated per $k$-shell $\mathcal K$ for each block of samples,
\begin{equation}
  \mathcal{T}_{\mathcal{K}} = \sqrt{\frac{\langle|\delta_{\rm L}|^2\rangle_{\mathcal{K}}}{\langle|\delta_{\rm L}^{\rm true}|^2\rangle_{\mathcal{K}}}},\qquad
  r_{\mathcal{K}} = \frac{\langle\mathrm{Re}(\delta_{\rm L}\,\delta_{\rm L}^{{\rm true}*})\rangle_{\mathcal{K}}}{\sqrt{\langle|\delta_{\rm L}|^2\rangle_{\mathcal{K}}\langle|\delta_{\rm L}^{\rm true}|^2\rangle_{\mathcal{K}}}},
\label{eq:burnin_tk_rk}
\end{equation}
and retain samples only once both quantities are stationary in every shell. We discard the first third of each chain on this basis.

\subsubsection{Posterior predictive checks}

Finally, we compare the posterior with the mock data and with the reference simulation. The residual $\mathcal{B}_qF-d$ of individual posterior samples is checked against the assumed noise through its root-mean-square and its power spectrum at the scales resolved by the likelihood. A residual in excess of the noise would signal a poor fit, and one well below it would signal that the field is absorbing noise. The posterior matter and flux fields are then compared with the simulation's own dark-matter density and noiseless flux, which the sampler never sees, through the transfer function and cross-correlation coefficient of Eqs.~\eqref{eq:transfer} and \eqref{eq:cross_correlation}. Figure~\ref{fig:fli_spectra} shows that individual samples retain the power of the true fields at all resolved wavenumbers, while their correlation with the truth falls from unity on the largest scales to zero by $k\sim3$--$4\,h\,{\rm Mpc}^{-1}$.

\section{Discussion and Conclusions}
\label{sec:conclusions}

We have introduced \texttt{platypus}, a compact, fully differentiable forward model for the \lya forest, and demonstrated that it can serve simultaneously as a fast mock generator, a field-level reconstruction engine, and the likelihood of a joint cosmological and astrophysical inference. Its defining choice is to retain the physical redshift-space line-of-sight optical-depth integral rather than replacing it with a local density-to-flux mapping. Matter density and velocity from a particle-mesh evolution are mapped to smoothed baryon density and temperature fields, the neutral fraction is evaluated from a precomputed ionization-equilibrium table, and peculiar velocities and thermal Doppler broadening enter at the point where the observable is actually formed. The scatter--add implementation of the line integral (Sec.~\ref{subsec:LyaForest}) reduces the memory footprint from $\mathcal{O}(N_{\rm cells}N_{\rm pixels})$ to $\mathcal{O}(N_{\rm cells}N_{\rm win})$ and makes the calculation of Eq.~\eqref{eq:tau_discrete} practical in JAX at the resolutions and volumes required for reconstruction and sampling, relative to the dense cell-by-pixel formulation of the original THALAS implementation.

The Nyx resolution sequence in Sec.~\ref{subsec:nyxfit} and Table~\ref{tab:nyx_res} identifies where the additional physics matters most for \lya statistics. At coarse particle-mesh resolution the input velocity dynamics carry little small-scale information, and \texttt{platypus} and the FGPA are indistinguishable in field-space error. As the matched resolution increases, the FGPA residual saturates while the \texttt{platypus} residual continues to fall. At $z=3$ and $512^3$ the mean-squared error improves from 0.0261 to 0.0078, a factor of 3.3, and at $z=2$ the improvement reaches approximately a factor of five. The slice, transfer-function and cross-correlation comparisons consistently locate the gain in resolved small-scale structure rather than in a change to the large-scale phases, which both models recover. This is the expected signature of a model that captures the density dependence of the neutral fraction and the thermal and velocity broadening of narrow features, none of which a single power law in $(1+\delta)$ can represent simultaneously.

The tests in Sec.~\ref{subsec:multisim} illustrate the flexibility of the parameterization and its limits. Against the SPH-based CROCODILE run, in a $100\,h^{-1}$Mpc box with a very different hydrodynamics scheme and feedback model, \texttt{platypus} halves the field-space RMSE relative to FGPA and better reproduces the transfer function, cross-correlation, flux PDF and absorber-level statistics. \texttt{platypus} carries an explicit temperature field into the optical-depth integral so it recovers both the column-density distribution in the optically thin regime and the location and width of the Doppler-parameter distribution, whereas the FGPA field, which has no thermal degree of freedom and acquires its line widths only from density smoothing and the particle-displacement RSD scheme, produces a broad, bimodal $p(b)$ and an excess of intermediate-strength lines. These are limitations of the present calibration rather than of the framework. We show in Appendix \ref{app:LLS} that high-column-density enhancements can be added at the intermediate $(\rho_b,T)$ stage without breaking differentiability to allow efficient joint fitting.

%The feedback-dominated TNG50 case, by contrast, shows that a single smooth temperature--density mapping cannot absorb the thermal and density structure imprinted by strong galactic and AGN feedback, and both prescriptions under-produce the strongest absorbers when $A_{\rm LLS}=0$. These are limitations of the present calibration rather than of the framework: high-column-density enhancements, stochastic temperature scatter and environmental dependence can each be added at the intermediate $(\rho_b,T)$ stage without breaking differentiability, and the cross-simulation tests provide a direct means of deciding which extensions are actually required.

The integration with the TARDIS reconstruction formalism in Sec.~\ref{sec:tardis} (Figs.~\ref{fig:tardis_slices} and \ref{fig:tardis_stats}) demonstrates that our forward model can also be used efficiently for inverse reconstruction. With identical particle-mesh dynamics, sampling, and optimization procedures, the \texttt{platypus}-based reconstruction performs comparably to FGPA on the largest scales, where the sparse skewer data already provide strong constraints on the phases. At intermediate and small scales, however, \texttt{platypus} yields higher cross-correlations with the true field and recovers substantially more power, with roughly twice the recovered amplitude at wavenumbers of a few $h\,{\rm Mpc}^{-1}$. This improvement cannot be explained solely by a better fit to the hydrodynamical target. Although different flux prescriptions may reproduce similar large-scale statistics, they can yield different gradients with respect to the initial conditions, and hence favor different three-dimensional structures in the regions between sightlines. This suggests that a more accurate redshift-space mapping is important not only for reproducing the observed flux field, but also for recovering the underlying initial density field.

Finally, Sec.~\ref{sec:fli} and Fig.~\ref{fig:fli_corner} demonstrate a joint field-level inference of cosmological and astrophysical parameters from a set of Ly$\alpha$ mock skewers derived from a Nyx hydrodynamical simulation. Sampling the $\mathcal{O}(10^6)$ initial-condition modes of an $L=25 \,h^{-1}\,{\rm Mpc}$, $128^3$ volume together with $(\Omega_{\rm m},\sigma_8)$ and the painting parameters $(\gamma,\sigma_t,\sigma_r)$ with NUTS, we recover $\sigma_8$ and $\Omega_{\rm m}$ in line with the simulated truth. To our knowledge, this is the first attempt--- even with simulated data---  at a hierarchical analysis in which the data are the output of a hydrodynamical simulation rather than of an adopted bias model used in the likelihood or HOD-style mock. We applied several ingredients to make the sampling problem tractable that are of independent use: (i) the differentiable mean-flux conditioning (Eq.~\eqref{eq:mean_flux_conditioning}) removes the amplitude direction shared by the photoionization rate, $\Omega_{\rm b}$ and the gas normalization, (ii) the measured per-$k$ preconditioning (Eqs.~\eqref{eq:shell_curvature}--\eqref{eq:preconditioning_amplitude}), reduces the condition number of the field Hessian from $\mathcal{O}(10^5)$ to $\mathcal{O}(10)$, and (iii) the two-stage warm-up with a frozen metric (Sec.~\ref{subsec:sampling}) prevents the cosmology transient from collapsing the field variance estimate.
In this exercise, we tested on a $L=25 \,h\,{\rm Mpc}^{-1}$ simulation volume with a relatively high sightline density (equivalent to $\sim 1600\,\mathrm{deg}^{-2}$) in order to reduce computation costs. Such a survey would be easily achievable with the ELTs (e.g. \citealt{Japelj2019}), but comparable cosmological constraints should be achievable with sparser sightline sampling but over larger volumes, such as with the LATIS Survey \citep{Newman:2025} or Subaru PFS \citep{pfs-greene_2022}. This will be the focus of a follow-up paper.

Beyond accuracy, the main advantage of this approach is modularity. Matter evolution, IGM painting, ionization table, line-of-sight integration, mean-flux calibration and likelihood are all differentiable components that can be replaced or extended independently, and the same forward model supports gradient-based point estimation, Fisher forecasts, Hamiltonian Monte Carlo and iterative density reconstruction without modification. The model is thereby suitable for rapid calibration to new hydrodynamical suites, survey mock generation for tomographic surveys such as Subaru PFS, and the covariance estimation and forecasting needed by DESI-scale Ly-$\alpha$ forest analyses.

Several possible extensions follow directly from our results. On the modeling side, the feedback-dominated regime calls for a controlled treatment of high-column-density systems and gas temperature scatter, and the parameter stability of the painting across redshift and ultraviolet-background choices should be quantified so that fitted values can be interpreted physically rather than as effective quantities. It is currently unclear how well a field level analysis could be used to constrain actual feedback processes. On the inference side, the joint fit should be extended with coverage tests across parameter space, marginalization over the additional systematics that enter real spectra (continuum errors, noise, metal contamination and irregular sight-line sampling), and a study of how the residual model error at the true field maps onto biases in $\Omega_{\rm m}$ and $\sigma_8$ as the likelihood resolution is pushed to smaller scales. Because the forward model is fast and differentiable, each of these can be addressed within the same framework.

%The results presented here suggest that retaining the actual redshift-space construction of the forest provides a useful amount of small-scale physical fidelity at a cost compatible with iterative inference, and that this fidelity translates into measurably better reconstructions and viable joint constraints on cosmology and the intergalactic medium from hydrodynamical data.

\section*{Acknowledgement}
BH acknowledges support from JSPS KAKENHI grant JP26K17190. KGL acknowledges support from JSPS KAKENHI grants JP19K14755, and JP24H00241. KN acknowledges support from JSPS KAKENHI grants 24H00002, 24H00241, JP25K01032, and the  International Leading Research (ILR) project, JP22K21349.  KN and BH also acknowledges support from the Kavli IPMU, the World Premier Research Center Initiative (WPI), UTIAS, and the University of Tokyo.
YO acknowledges support from the Graduate School of Science, the University of Osaka.
This work used computational resources provided by the SQUID at the D3 Center of the University of Osaka, through the HPCI System Research Project (Project IDs: hp240141, hp250119, hp260040). This work made use of agentic AI (Opus 5.5 and Fable 5.2) to assist in the software development and analysis.



\bibliographystyle{mnras}
\bibliography{example,example_mm} % if your bibtex file is called example.bib

@article{Kuwayama26,
	adsurl = {https://scixplorer.org/abs/2026ApJ..1001..172K},
	archiveprefix = {arXiv},
	author = {{Kuwayama}, Yuto and {Liang}, Yongming and {Nagamine}, Kentaro and {Oku}, Yuri and {Nishihama}, Daisuke and {Toyouchi}, Daisuke and {Fukushima}, Keita and {Yajima}, Hidenobu and {Park}, Hyunbae and {Ouchi}, Masami},
	doi = {10.3847/1538-4357/ae5798},
	eid = {172},
	eprint = {2512.24966},
	journal = {\apj},
	month = apr,
	number = {2},
	pages = {172},
	primaryclass = {astro-ph.CO},
	title = {{Cosmic Himalayas in CROCODILE: Probing the Extreme Quasar Overdensities by Count-in-cells Analysis and Nearest-neighbor Distribution}},
	volume = {1001},
	year = 2026}

@article{Kihara26,
	adsurl = {https://scixplorer.org/abs/2026arXiv260909729K},
	archiveprefix = {arXiv},
	author = {{Kihara}, Kenji and {Nagamine}, Kentaro and {Bourrat}, Lissandre and {Romano}, Leonard and {Oku}, Yuri and {Toyouchi}, Daisuke},
	doi = {10.48550/arXiv.2609.09729},
	eid = {arXiv:2609.09729},
	eprint = {2609.09729},
	journal = {arXiv e-prints},
	month = sep,
	pages = {arXiv:2609.09729},
	primaryclass = {astro-ph.GA},
	title = {{CROCODILE-SIDM: Tidal Formation of Dark Matter-Deficient Galaxies as a Test Case}},
	year = 2026}

@article{Tomaru26,
	adsurl = {https://scixplorer.org/abs/2026ApJ..1002....5T},
	archiveprefix = {arXiv},
	author = {{Tomaru}, Kazuki and {Oku}, Yuri and {Toyouchi}, Daisuke and {Nagamine}, Kentaro},
	doi = {10.3847/1538-4357/ae562c},
	eid = {5},
	eprint = {2510.26513},
	journal = {\apj},
	month = may,
	number = {1},
	pages = {5},
	primaryclass = {astro-ph.GA},
	title = {{CROCODILE-DWARF: Assembly and Kinematics of Field Dwarf Galaxies with GADGET4-OSAKA}},
	volume = {1002},
	year = 2026}

@article{Zhang25,
	adsurl = {https://scixplorer.org/abs/2025ApJ...993..162Z},
	archiveprefix = {arXiv},
	author = {{Zhang}, Zhao Joseph and {Nagamine}, Kentaro and {Oku}, Yuri and {Lee}, Khee-Gan and {Fukushima}, Keita and {Tomaru}, Kazuki and {Zhang}, Bing and {Medlock}, Isabel and {Nagai}, Daisuke},
	doi = {10.3847/1538-4357/ae00c2},
	eid = {162},
	eprint = {2503.12741},
	journal = {\apj},
	month = nov,
	number = {2},
	pages = {162},
	primaryclass = {astro-ph.CO},
	title = {{Probing the Cosmic Baryon Distribution and the Impact of Active Galactic Nuclei Feedback with Fast Radio Bursts in CROCODILE Simulation}},
	volume = {993},
	year = 2025}

@ARTICLE{Granizo26,
       author = {{Granizo}, Pablo and {Oku}, Yuri and {Nagamine}, Kentaro},
        title = "{Validating the CROCODILE Model Within the AGORA Galaxy Simulation Framework}",
      journal = {Galaxies},
         year = 2026,
        month = feb,
       volume = {14},
       number = {2},
          eid = {14},
        pages = {14},
          doi = {10.3390/galaxies14020014},
archivePrefix = {arXiv},
       eprint = {2512.18945},
 primaryClass = {astro-ph.GA},
       adsurl = {https://scixplorer.org/abs/2026Galax..14...14G}
}

@ARTICLE{2022ApJ...929..160H,
       author = {{Harrington}, Peter and {Mustafa}, Mustafa and {Dornfest}, Max and {Horowitz}, Benjamin and {Luki{\'c}}, Zarija},
        title = "{Fast, High-fidelity Ly{\ensuremath{\alpha}} Forests with Convolutional Neural Networks}",
      journal = {\apj},
         year = 2022,
        month = apr,
       volume = {929},
       number = {2},
          eid = {160},
        pages = {160},
          doi = {10.3847/1538-4357/ac5faa},
archivePrefix = {arXiv},
       eprint = {2106.12662},
 primaryClass = {astro-ph.CO},
       adsurl = {https://ui.adsabs.harvard.edu/abs/2022ApJ...929..160H}
}

@article{Oku22,
	adsurl = {https://ui.adsabs.harvard.edu/abs/2022ApJS..262....9O},
	archiveprefix = {arXiv},
	author = {{Oku}, Yuri and {Tomida}, Kengo and {Nagamine}, Kentaro and {Shimizu}, Ikkoh and {Cen}, Renyue},
	doi = {10.3847/1538-4365/ac77ff},
	eid = {9},
	eprint = {2201.00970},
	journal = {\apjs},
	month = sep,
	number = {1},
	pages = {9},
	primaryclass = {astro-ph.GA},
	title = {{Osaka Feedback Model. II. Modeling Supernova Feedback Based on High-resolution Simulations}},
	volume = {262},
	year = 2022}

@article{Oku24,
	adsurl = {https://ui.adsabs.harvard.edu/abs/2024ApJ...975..183O},
	archiveprefix = {arXiv},
	author = {{Oku}, Yuri and {Nagamine}, Kentaro},
	doi = {10.3847/1538-4357/ad77d3},
	eid = {183},
	eprint = {2401.06324},
	journal = {\apj},
	month = nov,
	number = {2},
	pages = {183},
	primaryclass = {astro-ph.GA},
	title = {{Osaka Feedback Model. III. Cosmological Simulation CROCODILE}},
	volume = {975},
	year = 2024}

@ARTICLE{2022arXiv221114788H,
       author = {{Horowitz}, Benjamin and {Melchior}, Peter},
        title = "{Plausible Adversarial Attacks on Direct Parameter Inference Models in Astrophysics}",
      journal = {arXiv e-prints},
         year = 2022,
        month = nov,
          eid = {arXiv:2211.14788},
        pages = {arXiv:2211.14788},
          doi = {10.48550/arXiv.2211.14788},
archivePrefix = {arXiv},
       eprint = {2211.14788},
 primaryClass = {astro-ph.CO},
       adsurl = {https://ui.adsabs.harvard.edu/abs/2022arXiv221114788H}
}

@ARTICLE{croft1998,
       author = {{Croft}, Rupert A.~C. and {Weinberg}, David H. and {Katz}, Neal and {Hernquist}, Lars},
        title = "{Recovery of the Power Spectrum of Mass Fluctuations from Observations of the Ly{\ensuremath{\alpha}} Forest}",
      journal = {\apj},
         year = 1998,
        month = mar,
       volume = {495},
       number = {1},
        pages = {44-62},
          doi = {10.1086/305289},
archivePrefix = {arXiv},
       eprint = {astro-ph/9708018},
 primaryClass = {astro-ph},
       adsurl = {https://ui.adsabs.harvard.edu/abs/1998ApJ...495...44C}
}

@ARTICLE{2017ApJ...837..106O,
       author = {{O{\~n}orbe}, Jose and {Hennawi}, Joseph F. and {Luki{\'c}}, Zarija},
        title = "{Self-consistent Modeling of Reionization in Cosmological Hydrodynamical Simulations}",
      journal = {\apj},
         year = 2017,
        month = mar,
       volume = {837},
       number = {2},
          eid = {106},
        pages = {106},
          doi = {10.3847/1538-4357/aa6031},
archivePrefix = {arXiv},
       eprint = {1607.04218},
 primaryClass = {astro-ph.CO},
       adsurl = {https://ui.adsabs.harvard.edu/abs/2017ApJ...837..106O}
}

@ARTICLE{2023MNRAS.524.1008H,
       author = {{Hadzhiyska}, Boryana and {Font-Ribera}, A. and {Cuceu}, A. and {Chabanier}, S. and {Aguilar}, J. and {Brooks}, D. and {de la Macorra}, A. and {Doel}, P. and {Eisenstein}, D.~J. and {Forero-Romero}, J.~E. and {Gontcho A Gontcho}, S. and {Honscheid}, K. and {Kehoe}, R. and {Landriau}, M. and {Miquel}, R. and {Nie}, Jundan and {Percival}, W.~J. and {Rossi}, G. and {Tarl{\'e}}, Gregory and {Zhou}, Zhimin},
        title = "{Planting a Lyman alpha forest on ABACUSSUMMIT}",
      journal = {\mnras},
         year = 2023,
        month = sep,
       volume = {524},
       number = {1},
        pages = {1008-1024},
          doi = {10.1093/mnras/stad1920},
archivePrefix = {arXiv},
       eprint = {2305.08899},
 primaryClass = {astro-ph.CO},
       adsurl = {https://ui.adsabs.harvard.edu/abs/2023MNRAS.524.1008H}
}

@ARTICLE{Haardt2012,
   author = {{Haardt}, F. and {Madau}, P.},
    title = "{Radiative Transfer in a Clumpy Universe. IV. New Synthesis Models of the Cosmic UV/X-Ray Background}",
  journal = {\apj},
archivePrefix = "arXiv",
   eprint = {1105.2039},
     year = 2012,
    month = feb,
   volume = 746,
      eid = {125},
    pages = {125},
      doi = {10.1088/0004-637X/746/2/125},
   adsurl = {http://adsabs.harvard.edu/abs/2012ApJ...746..125H}
}

@ARTICLE{Rogers2020,
       author = {{Rogers}, Keir K. and {Peiris}, Hiranya V.},
        title = "{Strong bound on canonical ultra-light axion dark matter from the Lyman-alpha forest}",
      journal = {arXiv e-prints},
         year = 2020,
        month = jul,
          eid = {arXiv:2007.12705},
        pages = {arXiv:2007.12705},
archivePrefix = {arXiv},
       eprint = {2007.12705}
}

@ARTICLE{Boera2019,
       author = {{Boera}, Elisa and {Becker}, George D. and {Bolton}, James S. and
         {Nasir}, Fahad},
        title = "{Revealing Reionization with the Thermal History of the Intergalactic Medium: New Constraints from the Ly{\ensuremath{\alpha}} Flux Power Spectrum}",
      journal = {\apj},
         year = 2019,
        month = feb,
       volume = {872},
       number = {1},
          eid = {101},
        pages = {101},
          doi = {10.3847/1538-4357/aafee4},
archivePrefix = {arXiv},
       eprint = {1809.06980},
 primaryClass = {astro-ph.CO},
       adsurl = {https://ui.adsabs.harvard.edu/abs/2019ApJ...872..101B}
}

@ARTICLE{PDB2020,
       author = {{Palanque-Delabrouille}, Nathalie and {Y{\`e}che}, Christophe and
         {Sch{\"o}neberg}, Nils and {Lesgourgues}, Julien and
         {Walther}, Michael and {Chabanier}, Sol{\`e}ne and {Armengaud}, Eric},
        title = "{Hints, neutrino bounds, and WDM constraints from SDSS DR14 Lyman-{\ensuremath{\alpha}} and Planck full-survey data}",
      journal = {\jcap},
         year = 2020,
        month = apr,
       volume = {2020},
       number = {4},
          eid = {038},
        pages = {038},
          doi = {10.1088/1475-7516/2020/04/038},
archivePrefix = {arXiv},
       eprint = {1911.09073}
}

@ARTICLE{Walther2021,
       author = {{Walther}, Michael and {Armengaud}, Eric and {Ravoux}, Corentin and {Palanque-Delabrouille}, Nathalie and {Y{\`e}che}, Christophe and {Luki{\'c}}, Zarija},
        title = "{Simulating intergalactic gas for DESI-like small scale Lyman{\ensuremath{\alpha}} forest observations}",
      journal = {\jcap},
         year = 2021,
        month = apr,
       volume = {2021},
       number = {4},
          eid = {059},
        pages = {059},
          doi = {10.1088/1475-7516/2021/04/059},
archivePrefix = {arXiv},
       eprint = {2012.04008},
 primaryClass = {astro-ph.CO},
       adsurl = {https://ui.adsabs.harvard.edu/abs/2021JCAP...04..059W}
}

@ARTICLE{Walther2019,
       author = {{Walther}, Michael and {O{\~n}orbe}, Jose and {Hennawi}, Joseph F. and {Luki{\'c}}, Zarija},
        title = "{New Constraints on IGM Thermal Evolution from the Ly{\ensuremath{\alpha}} Forest Power Spectrum}",
      journal = {\apj},
         year = 2019,
        month = feb,
       volume = {872},
       number = {1},
          eid = {13},
        pages = {13},
          doi = {10.3847/1538-4357/aafad1},
archivePrefix = {arXiv},
       eprint = {1808.04367},
 primaryClass = {astro-ph.CO},
       adsurl = {https://ui.adsabs.harvard.edu/abs/2019ApJ...872...13W}
}

@ARTICLE{Coc2013,
       author = {{Coc}, Alain and {Uzan}, Jean-Philippe and {Vangioni}, Elisabeth},
        title = "{Standard Big-Bang Nucleosynthesis after Planck}",
      journal = {arXiv e-prints},
         year = 2013,
        month = jul,
          eid = {arXiv:1307.6955},
        pages = {arXiv:1307.6955},
archivePrefix = {arXiv},
       eprint = {1307.6955},
 primaryClass = {astro-ph.CO},
       adsurl = {https://ui.adsabs.harvard.edu/abs/2013arXiv1307.6955C}
}

@article{Lukic2014,
    author = {Lukić, Zarija and Stark, Casey W. and Nugent, Peter and White, Martin and Meiksin, Avery A. and Almgren, Ann},
    title = "{The Lyman alpha forest in optically thin hydrodynamical simulations}",
    journal = {Monthly Notices of the Royal Astronomical Society},
    volume = {446},
    number = {4},
    pages = {3697-3724},
    year = {2014},
    month = {12},
    issn = {0035-8711},
    doi = {10.1093/mnras/stu2377},
    url = {https://doi.org/10.1093/mnras/stu2377},
    eprint = {https://academic.oup.com/mnras/article-pdf/446/4/3697/9387800/stu2377.pdf},
}

@article{McQuinn2016,
author = {McQuinn, Matthew},
title = {The Evolution of the Intergalactic Medium},
journal = {Annual Review of Astronomy and Astrophysics},
volume = {54},
number = {1},
pages = {313-362},
year = {2016},
doi = {10.1146/annurev-astro-082214-122355},
URL = { 
        https://doi.org/10.1146/annurev-astro-082214-122355},
eprint = { 
        https://doi.org/10.1146/annurev-astro-082214-122355}
}

@ARTICLE{2024A&C....4800858D,
       author = {{Ding}, J. and {Horowitz}, B. and {Luki{\'c}}, Z.},
        title = "{TensorFlow Hydrodynamics Analysis for Ly-{\ensuremath{\alpha}} Simulations}",
      journal = {Astronomy and Computing},
         year = 2024,
        month = jul,
       volume = {48},
          eid = {100858},
        pages = {100858},
          doi = {10.1016/j.ascom.2024.100858},
archivePrefix = {arXiv},
       eprint = {2407.16009},
 primaryClass = {astro-ph.CO},
       adsurl = {https://ui.adsabs.harvard.edu/abs/2024A&C....4800858D}
}

@ARTICLE{2011arXiv1105.2039H,
       author = {{Haardt}, Francesco and {Madau}, Piero},
        title = "{Radiative transfer in a clumpy universe: IV. New synthesis models of the cosmic UV/X-ray background}",
      journal = {arXiv e-prints},
         year = 2011,
        month = may,
          eid = {arXiv:1105.2039},
        pages = {arXiv:1105.2039},
          doi = {10.48550/arXiv.1105.2039},
archivePrefix = {arXiv},
       eprint = {1105.2039},
 primaryClass = {astro-ph.CO},
       adsurl = {https://ui.adsabs.harvard.edu/abs/2011arXiv1105.2039H}
}

@ARTICLE{Planck2020,
       author = {{Planck Collaboration} and {Aghanim}, N. and {Akrami}, Y. and {Ashdown}, M. and {Aumont}, J. and {Baccigalupi}, C. and {Ballardini}, M. and {Banday}, A.~J. and {Barreiro}, R.~B. and {Bartolo}, N. and {Basak}, S. and {Battye}, R. and {Benabed}, K. and {Bernard}, J. -P. and {Bersanelli}, M. and {Bielewicz}, P. and {Bock}, J.~J. and {Bond}, J.~R. and {Borrill}, J. and {Bouchet}, F.~R. and {Boulanger}, F. and {Bucher}, M. and {Burigana}, C. and {Butler}, R.~C. and {Calabrese}, E. and {Cardoso}, J. -F. and {Carron}, J. and {Challinor}, A. and {Chiang}, H.~C. and {Chluba}, J. and {Colombo}, L.~P.~L. and {Combet}, C. and {Contreras}, D. and {Crill}, B.~P. and {Cuttaia}, F. and {de Bernardis}, P. and {de Zotti}, G. and {Delabrouille}, J. and {Delouis}, J. -M. and {Di Valentino}, E. and {Diego}, J.~M. and {Dor{\'e}}, O. and {Douspis}, M. and {Ducout}, A. and {Dupac}, X. and {Dusini}, S. and {Efstathiou}, G. and {Elsner}, F. and {En{\ss}lin}, T.~A. and {Eriksen}, H.~K. and {Fantaye}, Y. and {Farhang}, M. and {Fergusson}, J. and {Fernandez-Cobos}, R. and {Finelli}, F. and {Forastieri}, F. and {Frailis}, M. and {Fraisse}, A.~A. and {Franceschi}, E. and {Frolov}, A. and {Galeotta}, S. and {Galli}, S. and {Ganga}, K. and {G{\'e}nova-Santos}, R.~T. and {Gerbino}, M. and {Ghosh}, T. and {Gonz{\'a}lez-Nuevo}, J. and {G{\'o}rski}, K.~M. and {Gratton}, S. and {Gruppuso}, A. and {Gudmundsson}, J.~E. and {Hamann}, J. and {Handley}, W. and {Hansen}, F.~K. and {Herranz}, D. and {Hildebrandt}, S.~R. and {Hivon}, E. and {Huang}, Z. and {Jaffe}, A.~H. and {Jones}, W.~C. and {Karakci}, A. and {Keih{\"a}nen}, E. and {Keskitalo}, R. and {Kiiveri}, K. and {Kim}, J. and {Kisner}, T.~S. and {Knox}, L. and {Krachmalnicoff}, N. and {Kunz}, M. and {Kurki-Suonio}, H. and {Lagache}, G. and {Lamarre}, J. -M. and {Lasenby}, A. and {Lattanzi}, M. and {Lawrence}, C.~R. and {Le Jeune}, M. and {Lemos}, P. and {Lesgourgues}, J. and {Levrier}, F. and {Lewis}, A. and {Liguori}, M. and {Lilje}, P.~B. and {Lilley}, M. and {Lindholm}, V. and {L{\'o}pez-Caniego}, M. and {Lubin}, P.~M. and {Ma}, Y. -Z. and {Mac{\'\i}as-P{\'e}rez}, J.~F. and {Maggio}, G. and {Maino}, D. and {Mandolesi}, N. and {Mangilli}, A. and {Marcos-Caballero}, A. and {Maris}, M. and {Martin}, P.~G. and {Martinelli}, M. and {Mart{\'\i}nez-Gonz{\'a}lez}, E. and {Matarrese}, S. and {Mauri}, N. and {McEwen}, J.~D. and {Meinhold}, P.~R. and {Melchiorri}, A. and {Mennella}, A. and {Migliaccio}, M. and {Millea}, M. and {Mitra}, S. and {Miville-Desch{\^e}nes}, M. -A. and {Molinari}, D. and {Montier}, L. and {Morgante}, G. and {Moss}, A. and {Natoli}, P. and {N{\o}rgaard-Nielsen}, H.~U. and {Pagano}, L. and {Paoletti}, D. and {Partridge}, B. and {Patanchon}, G. and {Peiris}, H.~V. and {Perrotta}, F. and {Pettorino}, V. and {Piacentini}, F. and {Polastri}, L. and {Polenta}, G. and {Puget}, J. -L. and {Rachen}, J.~P. and {Reinecke}, M. and {Remazeilles}, M. and {Renzi}, A. and {Rocha}, G. and {Rosset}, C. and {Roudier}, G. and {Rubi{\~n}o-Mart{\'\i}n}, J.~A. and {Ruiz-Granados}, B. and {Salvati}, L. and {Sandri}, M. and {Savelainen}, M. and {Scott}, D. and {Shellard}, E.~P.~S. and {Sirignano}, C. and {Sirri}, G. and {Spencer}, L.~D. and {Sunyaev}, R. and {Suur-Uski}, A. -S. and {Tauber}, J.~A. and {Tavagnacco}, D. and {Tenti}, M. and {Toffolatti}, L. and {Tomasi}, M. and {Trombetti}, T. and {Valenziano}, L. and {Valiviita}, J. and {Van Tent}, B. and {Vibert}, L. and {Vielva}, P. and {Villa}, F. and {Vittorio}, N. and {Wandelt}, B.~D. and {Wehus}, I.~K. and {White}, M. and {White}, S.~D.~M. and {Zacchei}, A. and {Zonca}, A.},
        title = "{Planck 2018 results. VI. Cosmological parameters}",
      journal = {\aap},
         year = 2020,
        month = sep,
       volume = {641},
          eid = {A6},
        pages = {A6},
          doi = {10.1051/0004-6361/201833910},
archivePrefix = {arXiv},
       eprint = {1807.06209},
 primaryClass = {astro-ph.CO},
       adsurl = {https://ui.adsabs.harvard.edu/abs/2020A&A...641A...6P}
}

@ARTICLE{Gunn1965,
       author = {{Gunn}, James E. and {Peterson}, Bruce A.},
        title = "{On the Density of Neutral Hydrogen in Intergalactic Space.}",
      journal = {\apj},
         year = 1965,
        month = nov,
       volume = {142},
        pages = {1633-1636},
          doi = {10.1086/148444},
       adsurl = {https://ui.adsabs.harvard.edu/abs/1965ApJ...142.1633G}
}

@ARTICLE{2021TARDISII,
       author = {{Horowitz}, Benjamin and {Zhang}, Benjamin and {Lee}, Khee-Gan and {Kooistra}, Robin},
        title = "{TARDIS. II. Synergistic Density Reconstruction from Ly{\ensuremath{\alpha}} Forest and Spectroscopic Galaxy Surveys with Applications to Protoclusters and the Cosmic Web}",
      journal = {\apj},
         year = 2021,
        month = jan,
       volume = {906},
       number = {2},
          eid = {110},
        pages = {110},
          doi = {10.3847/1538-4357/abca35},
archivePrefix = {arXiv},
       eprint = {2007.15994},
 primaryClass = {astro-ph.CO},
       adsurl = {https://ui.adsabs.harvard.edu/abs/2021ApJ...906..110H}
}

@ARTICLE{2019TARDIS,
   author = {{Horowitz}, B. and {Lee}, K.-G. and {White}, M. and {Krolewski}, A. and 
	{Ata}, M.},
    title = "{TARDIS Paper I: A Constrained Reconstruction Approach to Modeling the z\~{}2.5 Cosmic Web Probed by Lyman-alpha Forest Tomography}",
  journal = {arXiv e-prints},
archivePrefix = "arXiv",
   eprint = {1903.09049},
     year = 2019,
    month = mar,
   adsurl = {http://adsabs.harvard.edu/abs/2019arXiv190309049H}
}

@article{Lee2017,
	Adsurl = {http://adsabs.harvard.edu/abs/2018ApJS..237...31L},
	Archiveprefix = {arXiv},
	Arxivurl = {http://arxiv.org/abs/1710.02894},
	Author = {{Lee}, K.-G. and {Krolewski}, A. and {White}, M. and {Schlegel}, D. and {Nugent}, P.~E. and {Hennawi}, J.~F. and {M{\"u}ller}, T. and {Pan}, R. and {Prochaska}, J.~X. and {Font-Ribera}, A. and {Suzuki}, N. and {Glazebrook}, K. and {Kacprzak}, G.~G. and {Kartaltepe}, J.~S. and {Koekemoer}, A.~M. and {Le F{\`e}vre}, O. and {Lemaux}, B.~C. and {Maier}, C. and {Nanayakkara}, T. and {Rich}, R.~M. and {Sanders}, D.~B. and {Salvato}, M. and {Tasca}, L. and {Tran}, K.-V.~H.},
	Doi = {10.3847/1538-4365/aace58},
	Eid = {31},
	Eprint = {1710.02894},
	Journal = {\apjs},
	Month = aug,
	Pages = {31},
	Title = {{First Data Release of the COSMOS Ly{$\alpha$} Mapping and Tomography Observations: 3D Ly{$\alpha$} Forest Tomography at 2.05{\nbsp}$\lt${\nbsp}z{\nbsp}$\lt${\nbsp}2.55}},
	Volume = 237,
	Year = 2018}

@article{lee:2015PDF,
	Adsurl = {http://adsabs.harvard.edu/abs/2015ApJ...799..196L},
	Archiveprefix = {arXiv},
	Arxivurl = {http://arxiv.org/abs/1405.1072},
	Author = {{Lee}, K.-G. and {Hennawi}, J.~F. and {Spergel}, D.~N. and {Weinberg}, D.~H. and {Hogg}, D.~W. and {Viel}, M. and {Bolton}, J.~S. and {Bailey}, S. and {Pieri}, M.~M. and {Carithers}, W. and {Schlegel}, D.~J. and {Lundgren}, B. and {Palanque-Delabrouille}, N. and {Suzuki}, N. and {Schneider}, D.~P. and {Y{\`e}che}, C.},
	Doi = {10.1088/0004-637X/799/2/196},
	Eid = {196},
	Eprint = {1405.1072},
	Journal = {\apj},
	Month = feb,
	Pages = {196},
	Title = {{IGM Constraints from the SDSS-III/BOSS DR9 Ly{$\alpha$} Forest Transmission Probability Distribution Function}},
	Volume = 799,
	Year = 2015}

@article{2018Horowitz,
	Adsurl = {http://adsabs.harvard.edu/abs/2018arXiv181000503H},
	Archiveprefix = {arXiv},
	Author = {{Horowitz}, B. and {Seljak}, U. and {Aslanyan}, G.},
	Eprint = {1810.00503},
	Journal = {ArXiv e-prints},
	Month = sep,
	Title = {{Efficient Optimal Reconstruction of Linear Fields and Band-powers from Cosmological Data}},
	Year = 2018}

@article{2013nyx,
	Adsurl = {http://adsabs.harvard.edu/abs/2013ApJ...765...39A},
	Archiveprefix = {arXiv},
	Author = {{Almgren}, A.~S. and {Bell}, J.~B. and {Lijewski}, M.~J. and {Luki{\'c}}, Z. and {Van Andel}, E.},
	Doi = {10.1088/0004-637X/765/1/39},
	Eid = {39},
	Eprint = {1301.4498},
	Journal = {\apj},
	Month = mar,
	Pages = {39},
	Primaryclass = {astro-ph.IM},
	Title = {{Nyx: A Massively Parallel AMR Code for Computational Cosmology}},
	Volume = 765,
	Year = 2013}

@article{2015nyxlya,
	Adsurl = {http://adsabs.harvard.edu/abs/2015MNRAS.446.3697L},
	Archiveprefix = {arXiv},
	Author = {{Luki{\'c}}, Z. and {Stark}, C.~W. and {Nugent}, P. and {White}, M. and {Meiksin}, A.~A. and {Almgren}, A.},
	Doi = {10.1093/mnras/stu2377},
	Eprint = {1406.6361},
	Journal = {\mnras},
	Month = feb,
	Pages = {3697-3724},
	Title = {{The Lyman {$\alpha$} forest in optically thin hydrodynamical simulations}},
	Volume = 446,
	Year = 2015}

@article{seljak2017towards,
	Adsurl = {http://adsabs.harvard.edu/abs/2017arXiv170606645S},
	Archiveprefix = {arXiv},
	Author = {{Seljak}, U. and {Aslanyan}, G. and {Feng}, Y. and {Modi}, C.},
	Eprint = {1706.06645},
	Journal = {ArXiv e-prints},
	Month = jun,
	Title = {{Towards optimal extraction of cosmological information from nonlinear data}},
	Year = 2017}

@article{Lee2014Theory,
	Author = {{Lee}, K.-G. and {Hennawi}, J.~F. and {White}, M. and {Croft}, R.~A.~C. and {Ozbek}, M.},
	Journal = {\apj},
	Month = jun,
	Pages = {49},
	Title = {{Observational Requirements for Ly{$\alpha$} Forest Tomographic Mapping of Large-scale Structure at z \~{} 2}},
	Volume = 788,
	Year = 2014}

@ARTICLE{davies2019,
       author = {{Davies}, Frederick B. and {Hennawi}, Joseph F. and
         {Eilers}, Anna-Christina},
        title = "{Time-dependent behaviour of quasar proximity zones at z ̃ 6}",
      journal = {\mnras},
         year = "2019",
        month = "Nov",
        pages = {2958},
          doi = {10.1093/mnras/stz3303},
archivePrefix = {arXiv},
       eprint = {1903.12346},
 primaryClass = {astro-ph.CO},
       adsurl = {https://ui.adsabs.harvard.edu/abs/2019MNRAS.tmp.2958D}
}

@ARTICLE{Japelj2019,
       author = {{Japelj}, J. and {Laigle}, C. and {Puech}, M. and {Pichon}, C. and {Rahmani}, H. and {Dubois}, Y. and {Devriendt}, J.~E.~G. and {Petitjean}, P. and {Hammer}, F. and {Gendron}, E. and {Kaper}, L. and {Morris}, S. and {Pirzkal}, N. and {S{\'a}nchez-Janssen}, R. and {Slyz}, A. and {Vergani}, S.~D. and {Yang}, Y.},
        title = "{Simulating MOS science on the ELT: Ly{\ensuremath{\alpha}} forest tomography}",
      journal = {\aap},
         year = 2019,
        month = dec,
       volume = {632},
          eid = {A94},
        pages = {A94},
          doi = {10.1051/0004-6361/201936048},
archivePrefix = {arXiv},
       eprint = {1911.00021},
 primaryClass = {astro-ph.GA},
       adsurl = {https://scixplorer.org/abs/2019A&A...632A..94J}
}

@ARTICLE{Newman:2025,
       author = {{Newman}, Andrew B. and {Rudie}, Gwen C. and {Blanc}, Guillermo A. and {Kelson}, Daniel D. and {Chartab}, Nima and {Congiu}, Enrico and {P{\'e}rez}, Victoria and {Qezlou}, Mahdi and {Bird}, Simeon and {Lemaux}, Brian C. and {Cucciati}, Olga},
        title = "{LATIS Data Release: {\ensuremath{\sim}}4200 Spectra of z {\ensuremath{\sim}} 2─3 Galaxies, Redshifts, and Intergalactic Medium Tomography Maps}",
      journal = {\apjs},
         year = 2025,
        month = dec,
       volume = {281},
       number = {2},
          eid = {32},
        pages = {32},
          doi = {10.3847/1538-4365/ae0cc5},
archivePrefix = {arXiv},
       eprint = {2510.08815},
 primaryClass = {astro-ph.GA},
       adsurl = {https://scixplorer.org/abs/2025ApJS..281...32N}
}

@ARTICLE{pfs-greene_2022,
       author = {{Greene}, Jenny and {Bezanson}, Rachel and {Ouchi}, Masami and {Silverman}, John and {the PFS Galaxy Evolution Working Group}},
        title = "{The Prime Focus Spectrograph Galaxy Evolution Survey}",
      journal = {arXiv e-prints},
         year = 2022,
        month = jun,
          eid = {arXiv:2206.14908},
        pages = {arXiv:2206.14908},
          doi = {10.48550/arXiv.2206.14908},
archivePrefix = {arXiv},
       eprint = {2206.14908},
 primaryClass = {astro-ph.GA},
       adsurl = {https://scixplorer.org/abs/2022arXiv220614908G}
}

@ARTICLE{2025arXiv251019224H,
       author = {{Horowitz}, Benjamin and {Cuesta-Lazaro}, Carolina and {Yehia}, Omar},
        title = "{BaryonBridge: Stochastic Interpolant Model for Fast Hydrodynamical Simulations}",
      journal = {arXiv e-prints},
         year = 2025,
        month = oct,
          eid = {arXiv:2510.19224},
        pages = {arXiv:2510.19224},
          doi = {10.48550/arXiv.2510.19224},
archivePrefix = {arXiv},
       eprint = {2510.19224},
 primaryClass = {astro-ph.CO},
       adsurl = {https://ui.adsabs.harvard.edu/abs/2025arXiv251019224H}
}

@ARTICLE{2022ApJ...941...42H,
       author = {{Horowitz}, Benjamin and {Dornfest}, Max and {Luki{\'c}}, Zarija and {Harrington}, Peter},
        title = "{HYPHY: Deep Generative Conditional Posterior Mapping of Hydrodynamical Physics}",
      journal = {\apj},
         year = 2022,
        month = dec,
       volume = {941},
       number = {1},
          eid = {42},
        pages = {42},
          doi = {10.3847/1538-4357/ac9ea7},
archivePrefix = {arXiv},
       eprint = {2106.12675},
 primaryClass = {astro-ph.CO},
       adsurl = {https://ui.adsabs.harvard.edu/abs/2022ApJ...941...42H}
}

@ARTICLE{2022ApJ...938..123K,
       author = {{Kooistra}, Robin and {Lee}, Khee-Gan and {Horowitz}, Benjamin},
        title = "{Constraining the Fluctuating Gunn-Peterson Approximation using Ly{\ensuremath{\alpha}} Forest Tomography at z = 2}",
      journal = {\apj},
         year = 2022,
        month = oct,
       volume = {938},
       number = {2},
          eid = {123},
        pages = {123},
          doi = {10.3847/1538-4357/ac92e8},
archivePrefix = {arXiv},
       eprint = {2201.10169},
 primaryClass = {astro-ph.CO},
       adsurl = {https://ui.adsabs.harvard.edu/abs/2022ApJ...938..123K}
}

@ARTICLE{2024Sinigaglia,
       author = {{Sinigaglia}, F. and {Kitaura}, F.-S. and {Nagamine}, K. and {Oku}, Y. and {Balaguera-Antol{\'\i}nez}, A.},
        title = "{Field-level Lyman-{\ensuremath{\alpha}} forest modeling in redshift space via augmented nonlocal Fluctuating Gunn-Peterson Approximation}",
      journal = {\aap},
         year = 2024,
        month = feb,
       volume = {682},
          eid = {A21},
        pages = {A21},
          doi = {10.1051/0004-6361/202346931},
archivePrefix = {arXiv},
       eprint = {2305.10428},
 primaryClass = {astro-ph.CO},
       adsurl = {https://ui.adsabs.harvard.edu/abs/2024A&A...682A..21S}
}

@ARTICLE{2022Sinigaglia,
       author = {{Sinigaglia}, Francesco and {Kitaura}, Francisco-Shu and {Balaguera-Antol{\'\i}nez}, Andr{\'e}s and {Shimizu}, Ikkoh and {Nagamine}, Kentaro and {S{\'a}nchez-Benavente}, Manuel and {Ata}, Metin},
        title = "{Mapping the Three-dimensional Ly{\ensuremath{\alpha}} Forest Large-scale Structure in Real and Redshift Space}",
      journal = {\apj},
         year = 2022,
        month = mar,
       volume = {927},
       number = {2},
          eid = {230},
        pages = {230},
          doi = {10.3847/1538-4357/ac5112},
archivePrefix = {arXiv},
       eprint = {2107.07917},
 primaryClass = {astro-ph.CO},
       adsurl = {https://ui.adsabs.harvard.edu/abs/2022ApJ...927..230S}
}

@ARTICLE{2013A&A...556A.140Z,
       author = {{Zafar}, Tayyaba and {Popping}, Attila and {P{\'e}roux}, C{\'e}line},
        title = "{The ESO UVES advanced data products quasar sample. I. Dataset and new N$_{H I}$ measurements of damped absorbers}",
      journal = {\aap},
         year = 2013,
        month = aug,
       volume = {556},
          eid = {A140},
        pages = {A140},
          doi = {10.1051/0004-6361/201321153},
archivePrefix = {arXiv},
       eprint = {1307.0678},
 primaryClass = {astro-ph.CO},
       adsurl = {https://ui.adsabs.harvard.edu/abs/2013A&A...556A.140Z}
}

@ARTICLE{2012A&A...547L...1N,
       author = {{Noterdaeme}, P. and {Petitjean}, P. and {Carithers}, W.~C. and {P{\^a}ris}, I. and {Font-Ribera}, A. and {Bailey}, S. and {Aubourg}, E. and {Bizyaev}, D. and {Ebelke}, G. and {Finley}, H. and et al.},
        title = "{Column density distribution and cosmological mass density of neutral gas: Sloan Digital Sky Survey-III Data Release 9}",
      journal = {\aap},
         year = 2012,
        month = nov,
       volume = {547},
          eid = {L1},
        pages = {L1},
          doi = {10.1051/0004-6361/201220259},
archivePrefix = {arXiv},
       eprint = {1210.1213},
 primaryClass = {astro-ph.CO},
       adsurl = {https://ui.adsabs.harvard.edu/abs/2012A&A...547L...1N}
}

@ARTICLE{2019MNRAS.490.3234N,
       author = {{Nelson}, Dylan and {Pillepich}, Annalisa and {Springel}, Volker and {Pakmor}, R{\"u}diger and {Weinberger}, Rainer and {Genel}, Shy and {Torrey}, Paul and {Vogelsberger}, Mark and {Marinacci}, Federico and {Hernquist}, Lars},
        title = "{First results from the TNG50 simulation: galactic outflows driven by supernovae and black hole feedback}",
      journal = {\mnras},
         year = 2019,
        month = dec,
       volume = {490},
       number = {3},
        pages = {3234-3261},
          doi = {10.1093/mnras/stz2306},
archivePrefix = {arXiv},
       eprint = {1902.05554},
 primaryClass = {astro-ph.GA},
       adsurl = {https://ui.adsabs.harvard.edu/abs/2019MNRAS.490.3234N}
}

@software{2019ascl.soft09010S,
       author = {{Springel}, Volker and {Pakmor}, R{\"u}diger and {Weinberger}, Rainer},
        title = "{AREPO: Cosmological magnetohydrodynamical moving-mesh simulation code}",
 howpublished = {Astrophysics Source Code Library, record ascl:1909.010},
         year = 2019,
        month = sep,
          eid = {ascl:1909.010},
archivePrefix = {ascl},
       eprint = {1909.010},
       adsurl = {https://ui.adsabs.harvard.edu/abs/2019ascl.soft09010S}
}

@ARTICLE{2010MNRAS.401..791S,
       author = {{Springel}, Volker},
        title = "{E pur si muove: Galilean-invariant cosmological hydrodynamical simulations on a moving mesh}",
      journal = {\mnras},
         year = 2010,
        month = jan,
       volume = {401},
       number = {2},
        pages = {791-851},
          doi = {10.1111/j.1365-2966.2009.15715.x},
archivePrefix = {arXiv},
       eprint = {0901.4107},
 primaryClass = {astro-ph.CO},
       adsurl = {https://ui.adsabs.harvard.edu/abs/2010MNRAS.401..791S}
}

@ARTICLE{2019ComAC...6....2N,
       author = {{Nelson}, Dylan and {Springel}, Volker and {Pillepich}, Annalisa and {Rodriguez-Gomez}, Vicente and {Torrey}, Paul and {Genel}, Shy and {Vogelsberger}, Mark and {Pakmor}, Ruediger and {Marinacci}, Federico and {Weinberger}, Rainer and {Kelley}, Luke and {Lovell}, Mark and {Diemer}, Benedikt and {Hernquist}, Lars},
        title = "{The IllustrisTNG simulations: public data release}",
      journal = {Computational Astrophysics and Cosmology},
         year = 2019,
        month = may,
       volume = {6},
       number = {1},
          eid = {2},
        pages = {2},
          doi = {10.1186/s40668-019-0028-x},
archivePrefix = {arXiv},
       eprint = {1812.05609},
 primaryClass = {astro-ph.GA},
       adsurl = {https://ui.adsabs.harvard.edu/abs/2019ComAC...6....2N}
}

@ARTICLE{2018MNRAS.473.4077P,
       author = {{Pillepich}, Annalisa and {Springel}, Volker and {Nelson}, Dylan and {Genel}, Shy and {Naiman}, Jill and {Pakmor}, R{\"u}diger and {Hernquist}, Lars and {Torrey}, Paul and {Vogelsberger}, Mark and {Weinberger}, Rainer and {Marinacci}, Federico},
        title = "{Simulating galaxy formation with the IllustrisTNG model}",
      journal = {\mnras},
         year = 2018,
        month = jan,
       volume = {473},
       number = {3},
        pages = {4077-4106},
          doi = {10.1093/mnras/stx2656},
archivePrefix = {arXiv},
       eprint = {1703.02970},
 primaryClass = {astro-ph.GA},
       adsurl = {https://ui.adsabs.harvard.edu/abs/2018MNRAS.473.4077P}
}

@ARTICLE{2013A&A...552A..77K,
       author = {{Kim}, T.-S. and {Partl}, A.~M. and {Carswell}, R.~F. and {M{\"u}ller}, V.},
        title = "{The evolution of H I and C IV quasar absorption line systems at 1.9 < z < 3.2}",
      journal = {\aap},
         year = 2013,
        month = apr,
       volume = {552},
          eid = {A77},
        pages = {A77},
          doi = {10.1051/0004-6361/201220042},
archivePrefix = {arXiv},
       eprint = {1302.6622},
 primaryClass = {astro-ph.CO},
       adsurl = {https://ui.adsabs.harvard.edu/abs/2013A&A...552A..77K}
}

@article{Geyer92,
  title={Practical markov chain monte carlo},
  author={Geyer, Charles J},
  journal={Statistical science},
  pages={473--483},
  year={1992},
  publisher={JSTOR}
}

@ARTICLE{Vehtari21,
       author = {{Vehtari}, Aki and {Gelman}, Andrew and {Simpson}, Daniel and {Carpenter}, Bob and {B{\"u}rkner}, Paul-Christian},
        title = "{Rank-normalization, folding, and localization: An improved R-hat for assessing convergence of MCMC (with Discussion)}",
      journal = {Bayesian Analysis},
         year = 2021,
        month = jun,
       volume = {16},
       number = {2},
        pages = {667-718},
          doi = {10.1214/20-BA1221},
archivePrefix = {arXiv},
       eprint = {1903.08008},
 primaryClass = {stat.CO},
       adsurl = {https://ui.adsabs.harvard.edu/abs/2021BayAn..16..667V}
}

@ARTICLE{GelmanRubin92,
       author = {{Gelman}, Andrew and {Rubin}, Donald B.},
        title = "{Inference from Iterative Simulation Using Multiple Sequences}",
      journal = {Statistical Science},
         year = 1992,
        month = jan,
       volume = {7},
        pages = {457-472},
          doi = {10.1214/ss/1177011136},
       adsurl = {https://ui.adsabs.harvard.edu/abs/1992StaSc...7..457G}
}

@ARTICLE{newman2020,
       author = {{Newman}, Andrew B. and {Rudie}, Gwen C. and {Blanc}, Guillermo A. and {Kelson}, Daniel D. and {Rhoades}, Sunny and {Hare}, Tyson and {P{\'e}rez}, Victoria and {Benson}, Andrew J. and {Dressler}, Alan and {Gonzalez}, Valentino and {Kollmeier}, Juna A. and {Konidaris}, Nicholas P. and {Mulchaey}, John S. and {Rauch}, Michael and {Le F{\`e}vre}, Olivier and {Lemaux}, Brian C. and {Cucciati}, Olga and {Lilly}, Simon J.},
        title = "{LATIS: The Ly{\ensuremath{\alpha}} Tomography IMACS Survey}",
      journal = {\apj},
         year = 2020,
        month = mar,
       volume = {891},
       number = {2},
          eid = {147},
        pages = {147},
          doi = {10.3847/1538-4357/ab75ee},
archivePrefix = {arXiv},
       eprint = {2002.10676},
 primaryClass = {astro-ph.CO},
       adsurl = {https://ui.adsabs.harvard.edu/abs/2020ApJ...891..147N}
}

@ARTICLE{desi2016,
       author = {{DESI Collaboration} and {Aghamousa}, Amir and {Aguilar}, Jessica and {Ahlen}, Steve and {Alam}, Shadab and {Allen}, Lori E. and {Allende Prieto}, Carlos and {Annis}, James and {Bailey}, Stephen and {Balland}, Christophe and {Ballester}, Otger and {Baltay}, Charles and {Beaufore}, Lucas and {Bebek}, Chris and {Beers}, Timothy C. and {Bell}, Eric F. and {Bernal}, Jos{\'e} Luis and {Besuner}, Robert and {Beutler}, Florian and {Blake}, Chris and {Bleuler}, Hannes and {Blomqvist}, Michael and {Blum}, Robert and {Bolton}, Adam S. and {Briceno}, Cesar and {Brooks}, David and {Brownstein}, Joel R. and {Buckley-Geer}, Elizabeth and {Burden}, Angela and {Burtin}, Etienne and {Busca}, Nicolas G. and {Cahn}, Robert N. and {Cai}, Yan-Chuan and {Cardiel-Sas}, Laia and {Carlberg}, Raymond G. and {Carton}, Pierre-Henri and {Casas}, Ricard and {Castander}, Francisco J. and {Cervantes-Cota}, Jorge L. and {Claybaugh}, Todd M. and {Close}, Madeline and {Coker}, Carl T. and {Cole}, Shaun and {Comparat}, Johan and {Cooper}, Andrew P. and {Cousinou}, M.-C. and {Crocce}, Martin and {Cuby}, Jean-Gabriel and {Cunningham}, Daniel P. and {Davis}, Tamara M. and {Dawson}, Kyle S. and {de la Macorra}, Axel and {De Vicente}, Juan and {Delubac}, Timoth{\'e}e and {Derwent}, Mark and {Dey}, Arjun and {Dhungana}, Govinda and {Ding}, Zhejie and {Doel}, Peter and {Duan}, Yutong T. and {Ealet}, Anne and {Edelstein}, Jerry and {Eftekharzadeh}, Sarah and {Eisenstein}, Daniel J. and {Elliott}, Ann and {Escoffier}, St{\'e}phanie and {Evatt}, Matthew and {Fagrelius}, Parker and {Fan}, Xiaohui and {Fanning}, Kevin and {Farahi}, Arya and {Farihi}, Jay and {Favole}, Ginevra and {Feng}, Yu and {Fernandez}, Enrique and {Findlay}, Joseph R. and {Finkbeiner}, Douglas P. and {Fitzpatrick}, Michael J. and {Flaugher}, Brenna and {Flender}, Samuel and {Font-Ribera}, Andreu and {Forero-Romero}, Jaime E. and {Fosalba}, Pablo and {Frenk}, Carlos S. and {Fumagalli}, Michele and {Gaensicke}, Boris T. and {Gallo}, Giuseppe and {Garcia-Bellido}, Juan and {Gaztanaga}, Enrique and {Pietro Gentile Fusillo}, Nicola and {Gerard}, Terry and {Gershkovich}, Irena and {Giannantonio}, Tommaso and {Gillet}, Denis and {Gonzalez-de-Rivera}, Guillermo and {Gonzalez-Perez}, Violeta and {Gott}, Shelby and {Graur}, Or and {Gutierrez}, Gaston and {Guy}, Julien and {Habib}, Salman and {Heetderks}, Henry and {Heetderks}, Ian and {Heitmann}, Katrin and {Hellwing}, Wojciech A. and {Herrera}, David A. and {Ho}, Shirley and {Holland}, Stephen and {Honscheid}, Klaus and {Huff}, Eric and {Hutchinson}, Timothy A. and {Huterer}, Dragan and {Hwang}, Ho Seong and {Illa Laguna}, Joseph Maria and {Ishikawa}, Yuzo and {Jacobs}, Dianna and {Jeffrey}, Niall and {Jelinsky}, Patrick and {Jennings}, Elise and {Jiang}, Linhua and {Jimenez}, Jorge and {Johnson}, Jennifer and {Joyce}, Richard and {Jullo}, Eric and {Juneau}, St{\'e}phanie and {Kama}, Sami and {Karcher}, Armin and {Karkar}, Sonia and {Kehoe}, Robert and {Kennamer}, Noble and {Kent}, Stephen and {Kilbinger}, Martin and {Kim}, Alex G. and {Kirkby}, David and {Kisner}, Theodore and {Kitanidis}, Ellie and {Kneib}, Jean-Paul and {Koposov}, Sergey and {Kovacs}, Eve and {Koyama}, Kazuya and {Kremin}, Anthony and {Kron}, Richard and {Kronig}, Luzius and {Kueter-Young}, Andrea and {Lacey}, Cedric G. and {Lafever}, Robin and {Lahav}, Ofer and {Lambert}, Andrew and {Lampton}, Michael and {Landriau}, Martin and {Lang}, Dustin and {Lauer}, Tod R. and {Le Goff}, Jean-Marc and {Le Guillou}, Laurent and {Le Van Suu}, Auguste and {Lee}, Jae Hyeon and {Lee}, Su-Jeong and {Leitner}, Daniela and {Lesser}, Michael and {Levi}, Michael E. and {L'Huillier}, Benjamin and {Li}, Baojiu and {Liang}, Ming and {Lin}, Huan and {Linder}, Eric and {Loebman}, Sarah R. and {Luki{\'c}}, Zarija and {Ma}, Jun and {MacCrann}, Niall and {Magneville}, Christophe and {Makarem}, Laleh and {Manera}, Marc and {Manser}, Christopher J. and {Marshall}, Robert and {Martini}, Paul and {Massey}, Richard and {Matheson}, Thomas and {McCauley}, Jeremy and {McDonald}, Patrick and {McGreer}, Ian D. and {Meisner}, Aaron and {Metcalfe}, Nigel and {Miller}, Timothy N. and {Miquel}, Ramon and {Moustakas}, John and {Myers}, Adam and {Naik}, Milind and {Newman}, Jeffrey A. and {Nichol}, Robert C. and {Nicola}, Andrina and {Nicolati da Costa}, Luiz and {Nie}, Jundan and {Niz}, Gustavo and {Norberg}, Peder and {Nord}, Brian and {Norman}, Dara and {Nugent}, Peter and {O'Brien}, Thomas and {Oh}, Minji and {Olsen}, Knut A.~G.},
        title = "{The DESI Experiment Part I: Science,Targeting, and Survey Design}",
      journal = {arXiv e-prints},
         year = 2016,
        month = oct,
          eid = {arXiv:1611.00036},
        pages = {arXiv:1611.00036},
          doi = {10.48550/arXiv.1611.00036},
archivePrefix = {arXiv},
       eprint = {1611.00036},
 primaryClass = {astro-ph.IM},
       adsurl = {https://ui.adsabs.harvard.edu/abs/2016arXiv161100036D}
}

@ARTICLE{2021PhRvD.103h3533A,
       author = {{Alam}, Shadab and {Aubert}, Marie and {Avila}, Santiago and {Balland}, Christophe and {Bautista}, Julian E. and {Bershady}, Matthew A. and {Bizyaev}, Dmitry and {Blanton}, Michael R. and {Bolton}, Adam S. and {Bovy}, Jo and {Brinkmann}, Jonathan and {Brownstein}, Joel R. and {Burtin}, Etienne and {Chabanier}, Sol{\`e}ne and {Chapman}, Michael J. and {Choi}, Peter Doohyun and {Chuang}, Chia-Hsun and {Comparat}, Johan and {Cousinou}, Marie-Claude and {Cuceu}, Andrei and {Dawson}, Kyle S. and {de la Torre}, Sylvain and {de Mattia}, Arnaud and {Agathe}, Victoria de Sainte and {des Bourboux}, H{\'e}lion du Mas and {Escoffier}, Stephanie and {Etourneau}, Thomas and {Farr}, James and {Font-Ribera}, Andreu and {Frinchaboy}, Peter M. and {Fromenteau}, Sebastien and {Gil-Mar{\'\i}n}, H{\'e}ctor and {Le Goff}, Jean-Marc and {Gonzalez-Morales}, Alma X. and {Gonzalez-Perez}, Violeta and {Grabowski}, Kathleen and {Guy}, Julien and {Hawken}, Adam J. and {Hou}, Jiamin and {Kong}, Hui and {Parker}, James and {Klaene}, Mark and {Kneib}, Jean-Paul and {Lin}, Sicheng and {Long}, Daniel and {Lyke}, Brad W. and {de la Macorra}, Axel and {Martini}, Paul and {Masters}, Karen and {Mohammad}, Faizan G. and {Moon}, Jeongin and {Mueller}, Eva-Maria and {Mu{\~n}oz-Guti{\'e}rrez}, Andrea and {Myers}, Adam D. and {Nadathur}, Seshadri and {Neveux}, Richard and {Newman}, Jeffrey A. and {Noterdaeme}, Pasquier and {Oravetz}, Audrey and {Oravetz}, Daniel and {Palanque-Delabrouille}, Nathalie and {Pan}, Kaike and {Paviot}, Romain and {Percival}, Will J. and {P{\'e}rez-R{\`a}fols}, Ignasi and {Petitjean}, Patrick and {Pieri}, Matthew M. and {Prakash}, Abhishek and {Raichoor}, Anand and {Ravoux}, Corentin and {Rezaie}, Mehdi and {Rich}, James and {Ross}, Ashley J. and {Rossi}, Graziano and {Ruggeri}, Rossana and {Ruhlmann-Kleider}, Vanina and {S{\'a}nchez}, Ariel G. and {S{\'a}nchez}, F. Javier and {S{\'a}nchez-Gallego}, Jos{\'e} R. and {Sayres}, Conor and {Schneider}, Donald P. and {Seo}, Hee-Jong and {Shafieloo}, Arman and {Slosar}, An{\v{z}}e and {Smith}, Alex and {Stermer}, Julianna and {Tamone}, Amelie and {Tinker}, Jeremy L. and {Tojeiro}, Rita and {Vargas-Maga{\~n}a}, Mariana and {Variu}, Andrei and {Wang}, Yuting and {Weaver}, Benjamin A. and {Weijmans}, Anne-Marie and {Y{\`e}che}, Christophe and {Zarrouk}, Pauline and {Zhao}, Cheng and {Zhao}, Gong-Bo and {Zheng}, Zheng},
        title = "{Completed SDSS-IV extended Baryon Oscillation Spectroscopic Survey: Cosmological implications from two decades of spectroscopic surveys at the Apache Point Observatory}",
      journal = {\prd},
         year = 2021,
        month = apr,
       volume = {103},
       number = {8},
          eid = {083533},
        pages = {083533},
          doi = {10.1103/PhysRevD.103.083533},
archivePrefix = {arXiv},
       eprint = {2007.08991},
 primaryClass = {astro-ph.CO},
       adsurl = {https://ui.adsabs.harvard.edu/abs/2021PhRvD.103h3533A}
}

@ARTICLE{2017A&A...603A..12B,
       author = {{Bautista}, Julian E. and {Busca}, Nicol{\'a}s G. and {Guy}, Julien and {Rich}, James and {Blomqvist}, Michael and {du Mas des Bourboux}, H{\'e}lion and {Pieri}, Matthew M. and {Font-Ribera}, Andreu and {Bailey}, Stephen and {Delubac}, Timoth{\'e}e and {Kirkby}, David and {Le Goff}, Jean-Marc and {Margala}, Daniel and {Slosar}, An{\v{z}}e and {Vazquez}, Jose Alberto and {Brownstein}, Joel R. and {Dawson}, Kyle S. and {Eisenstein}, Daniel J. and {Miralda-Escud{\'e}}, Jordi and {Noterdaeme}, Pasquier and {Palanque-Delabrouille}, Nathalie and {P{\^a}ris}, Isabelle and {Petitjean}, Patrick and {Ross}, Nicholas P. and {Schneider}, Donald P. and {Weinberg}, David H. and {Y{\`e}che}, Christophe},
        title = "{Measurement of baryon acoustic oscillation correlations at z = 2.3 with SDSS DR12 Ly{\ensuremath{\alpha}}-Forests}",
      journal = {\aap},
         year = 2017,
        month = jun,
       volume = {603},
          eid = {A12},
        pages = {A12},
          doi = {10.1051/0004-6361/201730533},
archivePrefix = {arXiv},
       eprint = {1702.00176},
 primaryClass = {astro-ph.CO},
       adsurl = {https://ui.adsabs.harvard.edu/abs/2017A&A...603A..12B}
}

@ARTICLE{2011MNRAS.410.1096B,
       author = {{Becker}, George D. and {Bolton}, James S. and {Haehnelt}, Martin G. and {Sargent}, Wallace L.~W.},
        title = "{Detection of extended He II reionization in the temperature evolution of the intergalactic medium}",
      journal = {\mnras},
         year = 2011,
        month = jan,
       volume = {410},
       number = {2},
        pages = {1096-1112},
          doi = {10.1111/j.1365-2966.2010.17507.x},
archivePrefix = {arXiv},
       eprint = {1008.2622},
 primaryClass = {astro-ph.CO},
       adsurl = {https://ui.adsabs.harvard.edu/abs/2011MNRAS.410.1096B}
}

@ARTICLE{2013PhRvD..88d3502V,
       author = {{Viel}, Matteo and {Becker}, George D. and {Bolton}, James S. and {Haehnelt}, Martin G.},
        title = "{Warm dark matter as a solution to the small scale crisis: New constraints from high redshift Lyman-{\ensuremath{\alpha}} forest data}",
      journal = {\prd},
         year = 2013,
        month = aug,
       volume = {88},
       number = {4},
          eid = {043502},
        pages = {043502},
          doi = {10.1103/PhysRevD.88.043502},
archivePrefix = {arXiv},
       eprint = {1306.2314},
 primaryClass = {astro-ph.CO},
       adsurl = {https://ui.adsabs.harvard.edu/abs/2013PhRvD..88d3502V}
}

@ARTICLE{2005ApJ...635..761M,
       author = {{McDonald}, Patrick and {Seljak}, Uro{\v{s}} and {Cen}, Renyue and {Shih}, David and {Weinberg}, David H. and {Burles}, Scott and {Schneider}, Donald P. and {Schlegel}, David J. and {Bahcall}, Neta A. and {Briggs}, John W. and {Brinkmann}, J. and {Fukugita}, Masataka and {Ivezi{\'c}}, {\v{Z}}eljko and {Kent}, Stephen and {Vanden Berk}, Daniel E.},
        title = "{The Linear Theory Power Spectrum from the Ly{\ensuremath{\alpha}} Forest in the Sloan Digital Sky Survey}",
      journal = {\apj},
         year = 2005,
        month = dec,
       volume = {635},
       number = {2},
        pages = {761-783},
          doi = {10.1086/497563},
archivePrefix = {arXiv},
       eprint = {astro-ph/0407377},
 primaryClass = {astro-ph},
       adsurl = {https://ui.adsabs.harvard.edu/abs/2005ApJ...635..761M}
}

@ARTICLE{1987MNRAS.227....1K,
       author = {{Kaiser}, Nick},
        title = "{Clustering in real space and in redshift space}",
      journal = {\mnras},
         year = 1987,
        month = jul,
       volume = {227},
        pages = {1-21},
          doi = {10.1093/mnras/227.1.1},
       adsurl = {https://ui.adsabs.harvard.edu/abs/1987MNRAS.227....1K}
}

@ARTICLE{2017JSS....76....1C,
       author = {{Carpenter}, Bob and {Gelman}, Andrew and {Hoffman}, Matthew D. and {Lee}, Daniel and {Goodrich}, Ben and {Betancourt}, Michael and {Brubaker}, Marcus and {Guo}, Jiqiang and {Li}, Peter and {Riddell}, Allen},
        title = "{Stan: A Probabilistic Programming Language}",
      journal = {Journal of Statistical Software},
         year = 2017,
        month = jan,
       volume = {76},
       number = {1},
        pages = {1},
       adsurl = {https://ui.adsabs.harvard.edu/abs/2017JSS....76....1C}
}

@ARTICLE{2024arXiv240210797C,
       author = {{Cabezas}, Alberto and {Corenflos}, Adrien and {Lao}, Junpeng and {Louf}, R{\'e}mi and {Carnec}, Antoine and {Chaudhari}, Kaustubh and {Cohn-Gordon}, Reuben and {Coullon}, Jeremie and {Deng}, Wei and {Duffield}, Sam and {Dur{\'a}n-Mart{\'\i}n}, Gerardo and {Elantkowski}, Marcin and {Foreman-Mackey}, Dan and {Gregori}, Michele and {Iguaran}, Carlos and {Kumar}, Ravin and {Lysy}, Martin and {Murphy}, Kevin and {Orduz}, Juan Camilo and {Patel}, Karm and {Wang}, Xi and {Zinkov}, Rob},
        title = "{BlackJAX: Composable Bayesian inference in JAX}",
      journal = {arXiv e-prints},
         year = 2024,
        month = feb,
          eid = {arXiv:2402.10797},
        pages = {arXiv:2402.10797},
          doi = {10.48550/arXiv.2402.10797},
archivePrefix = {arXiv},
       eprint = {2402.10797},
 primaryClass = {cs.MS},
       adsurl = {https://ui.adsabs.harvard.edu/abs/2024arXiv240210797C}
}

@ARTICLE{2017arXiv170102434B,
       author = {{Betancourt}, Michael},
        title = "{A Conceptual Introduction to Hamiltonian Monte Carlo}",
      journal = {arXiv e-prints},
         year = 2017,
        month = jan,
          eid = {arXiv:1701.02434},
        pages = {arXiv:1701.02434},
          doi = {10.48550/arXiv.1701.02434},
archivePrefix = {arXiv},
       eprint = {1701.02434},
 primaryClass = {stat.ME},
       adsurl = {https://ui.adsabs.harvard.edu/abs/2017arXiv170102434B}
}

@article{nesterov2009primal,
  title={Primal-dual subgradient methods for convex problems},
  author={Nesterov, Yurii},
  journal={Mathematical programming},
  volume={120},
  number={1},
  pages={221--259},
  year={2009},
  publisher={Springer}
}

@ARTICLE{2011arXiv1111.4246H,
       author = {{Hoffman}, Matthew D. and {Gelman}, Andrew},
        title = "{The No-U-Turn Sampler: Adaptively Setting Path Lengths in Hamiltonian Monte Carlo}",
      journal = {arXiv e-prints},
         year = 2011,
        month = nov,
          eid = {arXiv:1111.4246},
        pages = {arXiv:1111.4246},
          doi = {10.48550/arXiv.1111.4246},
archivePrefix = {arXiv},
       eprint = {1111.4246},
 primaryClass = {stat.CO},
       adsurl = {https://ui.adsabs.harvard.edu/abs/2011arXiv1111.4246H}
}

@ARTICLE{2013MNRAS.432..894J,
       author = {{Jasche}, Jens and {Wandelt}, Benjamin D.},
        title = "{Bayesian physical reconstruction of initial conditions from large-scale structure surveys}",
      journal = {\mnras},
         year = 2013,
        month = jun,
       volume = {432},
       number = {2},
        pages = {894-913},
          doi = {10.1093/mnras/stt449},
archivePrefix = {arXiv},
       eprint = {1203.3639},
 primaryClass = {astro-ph.CO},
       adsurl = {https://ui.adsabs.harvard.edu/abs/2013MNRAS.432..894J}
}

@ARTICLE{2025arXiv250909673A,
       author = {{Akitsu}, Kazuyuki and {Simonovi{\'c}}, Marko and {Chen}, Shi-Fan and {Cabass}, Giovanni and {Zaldarriaga}, Matias},
        title = "{Cosmology inference with perturbative forward modeling at the field level: a comparison with joint power spectrum and bispectrum analyses}",
      journal = {arXiv e-prints},
         year = 2025,
        month = sep,
          eid = {arXiv:2509.09673},
        pages = {arXiv:2509.09673},
          doi = {10.48550/arXiv.2509.09673},
archivePrefix = {arXiv},
       eprint = {2509.09673},
 primaryClass = {astro-ph.CO},
       adsurl = {https://ui.adsabs.harvard.edu/abs/2025arXiv250909673A}
}

@ARTICLE{2026A&A...711A..94A,
       author = {{Andrews}, A. and {Jasche}, J. and {Lavaux}, G. and {Leclercq}, F. and {Finelli}, F. and {Akrami}, Y. and {Ballardini}, M. and {Karagiannis}, D. and {Valiviita}, J. and {Bartolo}, N. and {Ca{\~n}as-Herrera}, G. and {Casas}, S. and {Granett}, B.~R. and {Pace}, F. and {Paoletti}, D. and {Porqueres}, N. and {Sakr}, Z. and {Sapone}, D. and {Aghanim}, N. and {Amara}, A. and {Andreon}, S. and {Baccigalupi}, C. and {Baldi}, M. and {Bardelli}, S. and {Bonino}, D. and {Branchini}, E. and {Brescia}, M. and {Brinchmann}, J. and {Camera}, S. and {Capobianco}, V. and {Carbone}, C. and {Carretero}, J. and {Castellano}, M. and {Castignani}, G. and {Cavuoti}, S. and {Cimatti}, A. and {Colodro-Conde}, C. and {Congedo}, G. and {Conselice}, C.~J. and {Conversi}, L. and {Copin}, Y. and {Courbin}, F. and {Courtois}, H.~M. and {Da Silva}, A. and {Degaudenzi}, H. and {De Lucia}, G. and {Di Giorgio}, A.~M. and {Dinis}, J. and {Dubath}, F. and {Duncan}, C.~A.~J. and {Dupac}, X. and {Dusini}, S. and {Farina}, M. and {Farrens}, S. and {Faustini}, F. and {Ferriol}, S. and {Frailis}, M. and {Franceschi}, E. and {Galeotta}, S. and {Gillis}, B. and {Giocoli}, C. and {G{\'o}mez-Alvarez}, P. and {Grazian}, A. and {Grupp}, F. and {Haugan}, S.~V.~H. and {Holmes}, W. and {Hormuth}, F. and {Hornstrup}, A. and {Hudelot}, P. and {Ili{\'c}}, S. and {Jahnke}, K. and {Jhabvala}, M. and {Joachimi}, B. and {Keih{\"a}nen}, E. and {Kermiche}, S. and {Kiessling}, A. and {Kubik}, B. and {Kunz}, M. and {Kurki-Suonio}, H. and {Ligori}, S. and {Lilje}, P.~B. and {Lindholm}, V. and {Lloro}, I. and {Maiorano}, E. and {Mansutti}, O. and {Marggraf}, O. and {Markovic}, K. and {Martinelli}, M. and {Martinet}, N. and {Marulli}, F. and {Massey}, R. and {Medinaceli}, E. and {Mei}, S. and {Mellier}, Y. and {Meneghetti}, M. and {Merlin}, E. and {Meylan}, G. and {Moresco}, M. and {Moscardini}, L. and {Neissner}, C. and {Niemi}, S.-M. and {Nightingale}, J.~W. and {Padilla}, C. and {Paltani}, S. and {Pasian}, F. and {Pedersen}, K. and {Pettorino}, V. and {Pires}, S. and {Polenta}, G. and {Poncet}, M. and {Popa}, L.~A. and {Pozzetti}, L. and {Raison}, F. and {Rebolo}, R. and {Renzi}, A. and {Rhodes}, J. and {Riccio}, G. and {Romelli}, E. and {Roncarelli}, M. and {Saglia}, R. and {S{\'a}nchez}, A.~G. and {Sartoris}, B. and {Schirmer}, M. and {Schneider}, P. and {Schrabback}, T. and {Secroun}, A. and {Sefusatti}, E. and {Serrano}, S. and {Sirignano}, C. and {Sirri}, G. and {Stanco}, L. and {Steinwagner}, J. and {Tallada-Cresp{\'\i}}, P. and {Taylor}, A.~N. and {Tereno}, I. and {Toledo-Moreo}, R. and {Torradeflot}, F. and {Tutusaus}, I. and {Valenziano}, L. and {Vassallo}, T. and {Verdoes Kleijn}, G. and {Veropalumbo}, A. and {Wang}, Y. and {Weller}, J. and {Zamorani}, G. and {Zucca}, E. and {Burigana}, C. and {Scottez}, V. and {Spurio Mancini}, A. and {Viel}, M.},
        title = "{Euclid: Field-level inference of primordial non-Gaussianity and cosmic initial conditions}",
      journal = {\aap},
         year = 2026,
        month = jul,
       volume = {711},
          eid = {A94},
        pages = {A94},
          doi = {10.1051/0004-6361/202553802},
archivePrefix = {arXiv},
       eprint = {2412.11945},
 primaryClass = {astro-ph.CO},
       adsurl = {https://ui.adsabs.harvard.edu/abs/2026A&A...711A..94A}
}

@ARTICLE{2024PhRvL.133v1006N,
       author = {{Nguyen}, Nhat-Minh and {Schmidt}, Fabian and {Tucci}, Beatriz and {Reinecke}, Martin and {Kosti{\'c}}, Andrija},
        title = "{How Much Information Can Be Extracted from Galaxy Clustering at the Field Level?}",
      journal = {\prl},
         year = 2024,
        month = nov,
       volume = {133},
       number = {22},
          eid = {221006},
        pages = {221006},
          doi = {10.1103/PhysRevLett.133.221006},
archivePrefix = {arXiv},
       eprint = {2403.03220},
 primaryClass = {astro-ph.CO},
       adsurl = {https://ui.adsabs.harvard.edu/abs/2024PhRvL.133v1006N}
}

@ARTICLE{2025JCAP...12..039S,
       author = {{Simon}, Hugo and {Lanusse}, Fran{\c{c}}ois and {de Mattia}, Arnaud},
        title = "{Benchmarking field-level cosmological inference from galaxy redshift surveys}",
      journal = {\jcap},
         year = 2025,
        month = dec,
       volume = {2025},
       number = {12},
          eid = {039},
        pages = {039},
          doi = {10.1088/1475-7516/2025/12/039},
archivePrefix = {arXiv},
       eprint = {2504.20130},
 primaryClass = {astro-ph.CO},
       adsurl = {https://ui.adsabs.harvard.edu/abs/2025JCAP...12..039S}
}

@ARTICLE{2022ApJS..263...27H,
       author = {{Horowitz}, Benjamin and {Lee}, Khee-Gan and {Ata}, Metin and {M{\"u}ller}, Thomas and {Krolewski}, Alex and {Prochaska}, J. Xavier and {Hennawi}, Joseph F. and {White}, Martin and {Schlegel}, David and {Rich}, R. Michael and {Nugent}, Peter E. and {Suzuki}, Nao and {Kashino}, Daichi and {Koekemoer}, Anton M. and {Lemaux}, Brian C.},
        title = "{Second Data Release of the COSMOS Ly{\ensuremath{\alpha}} Mapping and Tomography Observations: The First 3D Maps of the Detailed Cosmic Web at 2.05 < z < 2.55}",
      journal = {\apjs},
         year = 2022,
        month = dec,
       volume = {263},
       number = {2},
          eid = {27},
        pages = {27},
          doi = {10.3847/1538-4365/ac982d},
archivePrefix = {arXiv},
       eprint = {2109.09660},
 primaryClass = {astro-ph.CO},
       adsurl = {https://ui.adsabs.harvard.edu/abs/2022ApJS..263...27H}
}

%\begin{thebibliography}{99}
%\end{thebibliography}

%%%%%%%%%%%%%%%%%%%%%%%%%%%%%%%%%%%%%%%%%%%%%%%%%%

%%%%%%%%%%%%%%%%% APPENDICES %%%%%%%%%%%%%%%%%%%%%

\appendix

\section{High-column-density absorbers}
\label{app:LLS}

The baseline \texttt{platypus} model reproduces much of the diffuse Ly$\alpha$ forest but underpredicts the abundance of strong absorbers, as illustrated in Fig.~\ref{fig:osaka_absorbers}. Here we explore extensions that increase the neutral-hydrogen content of dense regions through various analytical extension models based on enhanced gas density, self-shielding, or a cold gas component. These prescriptions act on the intermediate gas fields before the line-of-sight optical-depth calculation, allowing them to be incorporated into the same differentiable forward model.

Our tests compare both the resulting \lya flux field and the column-density distribution. These diagnostics provide complementary information on the forward model performance. Once an absorption feature is saturated, a substantial increase in its neutral-hydrogen column can produce little change in its central transmitted flux. Consequently, an improved field-level fit does not by itself establish that the abundance of Lyman limit systems (LLSs) or damped Ly$\alpha$ systems (DLAs) has been recovered.

\subsection{Dense-gas prescriptions}
\label{app:LLS_models}

We denote the neutral-hydrogen number density returned by the ionization-equilibrium table (as in Sec. \ref{subsec:LyaForest}) as $n_{\rm HI}^{\rm tab}(\rho_b,T)$, and the temperature assigned by the baseline temperature--density relation as $T_{\rm hot}$. We write $\Delta=1+\delta$ for the input matter density relative to its mean. We consider five prescriptions for dense-gas neutral hydrogen augmentation.

The first two enhance the density passed to the equilibrium table while retaining $T_{\rm hot}$. A thresholded linear enhancement gives
\begin{equation}
\begin{split}
    n_{\rm HI}^{\texttt{relu}}
    &= n_{\rm HI}^{\rm tab}
       \left(\rho_b B_{\rm relu},T_{\rm hot}\right),\\
    B_{\rm relu}
    &= 1+E\max(\Delta-\Delta_c,0),
\end{split}
\label{eq:lls_relu}
\end{equation}
where $E$ controls the enhancement above $\Delta_c$. A smooth power-law alternative is
\begin{equation}
\begin{split}
    n_{\rm HI}^{\texttt{powerlaw}}
    &= n_{\rm HI}^{\rm tab}
       \left(\rho_b B_{\rm power},T_{\rm hot}\right),\\
    B_{\rm power}
    &=1+\left(\frac{\Delta}{\Delta_c}\right)^p.
\end{split}
\label{eq:lls_powerlaw}
\end{equation}
These prescriptions extend the density-enhancement term in Eq.~\eqref{eq:platypus_rho}, without introducing an independent cold phase.

The \texttt{selfshield} prescription instead combines a transition towards a cold temperature $T_c$ with an attenuation of the photoionization rate:
\begin{align}
    \log T
    &=(1-s)\log T_{\rm hot}+s\log T_c,
    \label{eq:lls_cooling}\\
    s&=s(\Delta;\Delta_{\rm cool},w),\nonumber\\
    n_{\rm HI}^{\texttt{selfshield}}
    &=n_{\rm HI}^{\rm tab}(\rho_b,T)
      \frac{\eta(n_{\rm H},T,\Gamma_{\rm ss})}
           {\eta(n_{\rm H},T,\Gamma_{\rm UVB})}.
    \label{eq:lls_selfshield}
\end{align}
Here $s$ is a smooth switch from zero to unity, with transition density $\Delta_{\rm cool}$ and width $w$; $n_{\rm H}$ is the total hydrogen number density; and $\eta(n_{\rm H},T,\Gamma)$ is the equilibrium neutral fraction for photoionization rate $\Gamma$. The attenuated rate $\Gamma_{\rm ss}$ replaces the unshielded ultraviolet-background rate $\Gamma_{\rm UVB}$, with $n_0$ setting the density scale of the attenuation prescription.

The remaining models introduce a cold component with mixing fraction
\begin{equation}
    f_c=f_{\max}s(\Delta;\Delta_c,w).
    \label{eq:lls_cold_fraction}
\end{equation}
For \texttt{coldmix\_ss}, the neutral-hydrogen density is
\begin{equation}
\begin{split}
    n_{\rm HI}^{\texttt{coldmix\_ss}}
    ={}&(1-f_c)n_{\rm HI}^{\rm tab}(\rho_b,T_{\rm hot})\\
       &+f_c\,\eta(n_{\rm H},T_c,\Gamma_{\rm ss})n_{\rm H}.
\end{split}
\label{eq:lls_coldmix_ss}
\end{equation}
The \texttt{coldmix\_neutral} variant assumes that the cold component is fully neutral:
\begin{equation}
\begin{split}
    n_{\rm HI}^{\texttt{coldmix\_neutral}}
    ={}&(1-f_c)n_{\rm HI}^{\rm tab}(\rho_b,T_{\rm hot})\\
       &+f_c n_{\rm H}.
\end{split}
\label{eq:lls_coldmix_neutral}
\end{equation}
For both mixing prescriptions, the temperature used for Doppler broadening is the neutral-hydrogen-weighted mean,
\begin{equation}
    T_{\rm broad}
    =\frac{n_{{\rm HI},{\rm hot}}T_{\rm hot}
          +n_{{\rm HI},{\rm cold}}T_c}
         {n_{{\rm HI},{\rm hot}}+n_{{\rm HI},{\rm cold}}},
    \label{eq:lls_mixed_temperature}
\end{equation}
where the two neutral-hydrogen contributions are the corresponding terms in Eq.~\eqref{eq:lls_coldmix_ss} or Eq.~\eqref{eq:lls_coldmix_neutral}. This represents the mixture with a single effective broadening temperature rather than separate hot and cold line profiles.

All five prescriptions retain the input peculiar velocity field and use the same line-of-sight integration machinery as the baseline model. They modify the painted gas state without evolving additional gas dynamics.

\subsection{Calibration and column-density statistics}
\label{app:LLS_results}

Table~\ref{tab:lls_parameters} lists the fitted parameters from the Osaka simulation used in Sec \ref{subsec:multisim}. The column-density comparison reveals substantial differences between prescriptions with similar flux-field performance.

\begin{figure}
    \centering
    \includegraphics[width=0.99\linewidth]
        {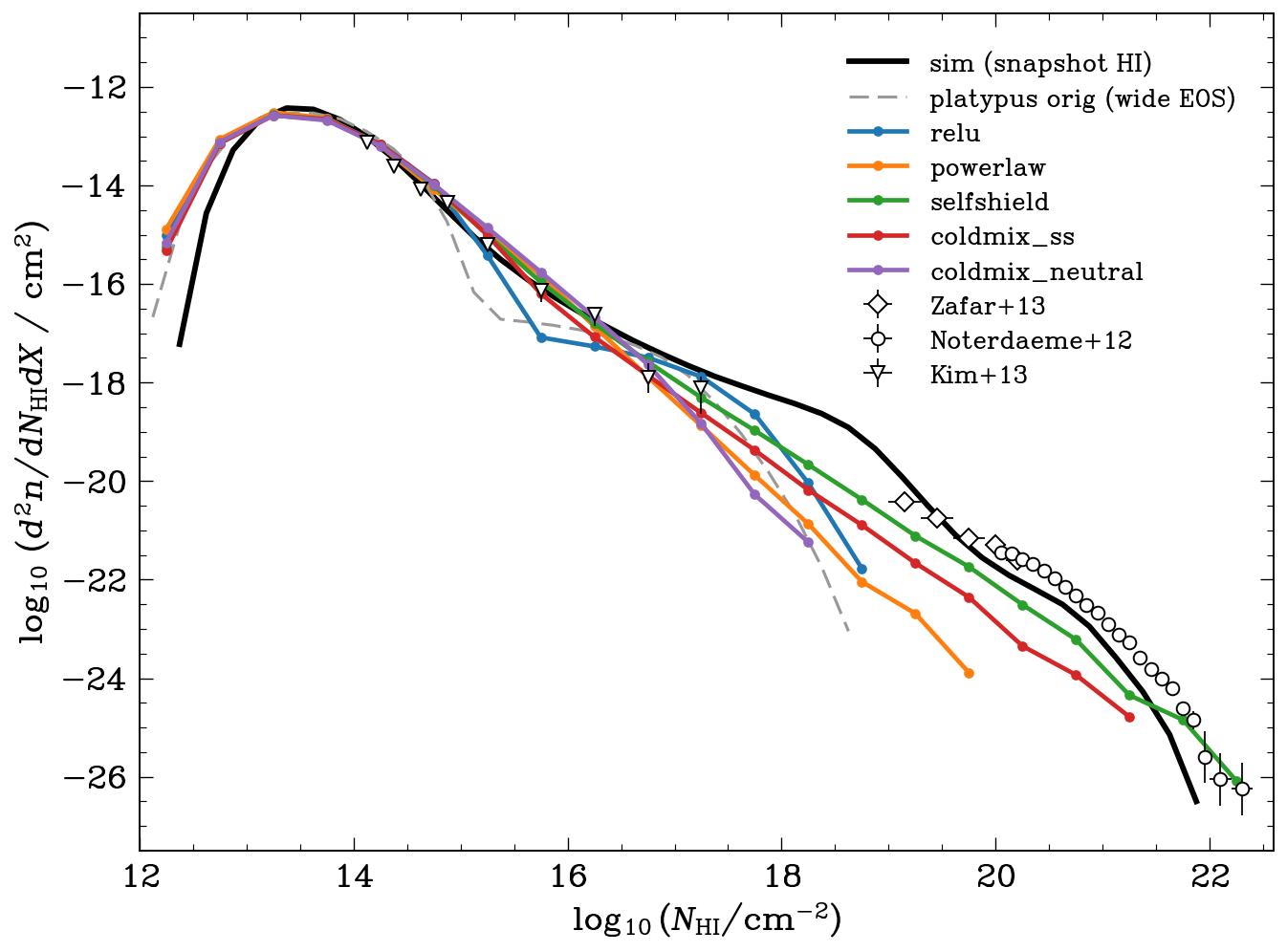}
    \caption{
    Neutral-hydrogen column-density distribution,
    $f(N_{\rm HI})={\rm d}^2n/({\rm d}N_{\rm HI}\,{\rm d}X)$,
    for the simulation reference (black), the original
    \texttt{platypus} model (grey dashed), and the five fitted
    dense-gas prescriptions. Open symbols show the observational
    measurements identified in the legend. The extensions give
    similar predictions over much of the low-column-density
    forest but differ substantially in their high-column tails.
    The \texttt{selfshield} model reaches the highest columns
    and approaches the reference at DLA columns, while still
    underpredicting much of the LLS and sub-DLA population.
    This absorption-distance-normalized statistic differs from
    the per-sightline line counts in
    Fig.~\ref{fig:osaka_absorbers}. Also shown are measured values from observational data found in \citep{2013A&A...556A.140Z,2012A&A...547L...1N,2013A&A...552A..77K} for comparison (not used directly in fits).
    }
    \label{fig:lls_cddf}
\end{figure}

Figure~\ref{fig:lls_cddf} shows the differential column density distribution, 
\begin{equation}
    f(N_{\rm HI})
    \equiv \frac{{\rm d}^2 n}{{\rm d}N_{\rm HI}\,{\rm d}X},
    \label{eq:lls_cddf}
\end{equation}
where $X$ is the absorption distance. The fitted extensions remain close to the simulation over approximately $10^{13}\lesssim N_{\rm HI}\lesssim10^{15}\,{\rm cm}^{-2}$, while retaining an excess at the lowest columns shown. Their principal differences emerge towards higher column densities. Relative to the original \texttt{platypus} curve, the extensions generally increase the abundance of strong systems, but none reproduces the simulation across the full high-column-density range.

The \texttt{relu} and \texttt{powerlaw} prescriptions improve the intermediate-column population but retain a rapidly declining high-column tail. The fully neutral cold-mixture model also turns down steeply, despite allowing a neutral component. Thus, providing access to neutral gas does not ensure that a flux-field fit assigns enough of it to reproduce the strongest systems.

The \texttt{selfshield} prescription produces the most extended high-column-density tail and gives the closest agreement with the simulation at DLA columns. However, it still underpredicts the abundance across much of the intervening LLS and sub-DLA range. The \texttt{coldmix\_ss} model also extends further into the high-column regime than the simple density enhancements, but remains below both the simulation and the \texttt{selfshield} prediction over much of this tail.

\begin{figure*}
    \centering
    \includegraphics[width=0.99\linewidth]
        {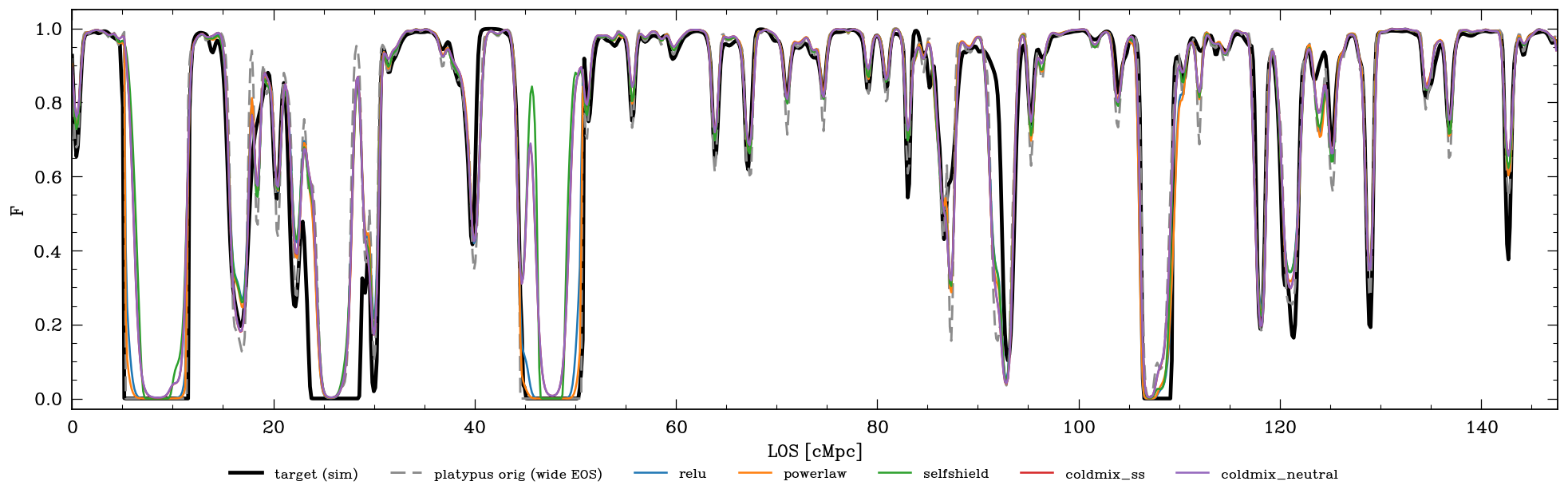}
    \caption{
    Transmitted flux along an example sightline through the
    reference simulation (black), compared with the original
    \texttt{platypus} model (grey dashed) and the five fitted
    dense-gas prescriptions. The horizontal coordinate is
    comoving line-of-sight distance. The extensions reproduce
    the main absorption complexes, with residual differences
    in trough boundaries, widths, and individual line depths.
    Their flux predictions largely overlap even where their
    high-column-density distributions differ substantially
    (Fig.~\ref{fig:lls_cddf}), illustrating the limited sensitivity
    of saturated flux to additional neutral hydrogen.
    }
    \label{fig:lls_skewer}
\end{figure*}

\begin{table*}
    \centering
    \footnotesize
    \setlength{\tabcolsep}{4pt}
    \begin{tabular}{lcccrrl}
        \toprule
        Model & $A$ & $\gamma$ & $T_0$ [$10^5$ K]
        & $\sigma_r$ & $\sigma_t$ & Model-specific parameters \\
        \midrule
        \texttt{relu}
        & 1.37 & 1.01 & 2.38 & 0.053 & 0.109
        & $\Delta_c=7.8$, $E=0.062$ \\

        \texttt{powerlaw}
        & 1.24 & 1.10 & 2.02 & 0.058 & 0.105
        & $\Delta_c=19.8$, $p=1.36$ \\

        \texttt{selfshield}
        & 1.44 & 1.07 & 2.72 & 0.052 & 0.105
        & $\Delta_{\rm cool}=293$, $w=0.60$,
          $n_0=2.1\times10^{-4}$ \\

        \texttt{coldmix\_ss}
        & 1.55 & 0.75 & 3.67 & 0.045 & 0.117
        & $\Delta_c=1510$, $w=0.046$,
          $f_{\max}=0.021$, $n_0=1.8\times10^{-2}$ \\

        \texttt{coldmix\_neutral}
        & 1.55 & 0.76 & 3.64 & 0.045 & 0.117
        & $\Delta_c=1100$, $w=0.069$,
          $f_{\max}=2.2\times10^{-5}$ \\
        \bottomrule
    \end{tabular}
    \caption{
    Fitted parameters for the dense-gas prescriptions.
    The baseline parameters follow
    Eqs.~\eqref{eq:platypus_rho}--\eqref{eq:platypus_temp};
    $\sigma_r$ and $\sigma_t$ use the same comoving units as
    the main model, and $n_0$ is in ${\rm cm}^{-3}$.
    The reported field-loss values decrease from approximately
    $0.0166$--$0.0181$ to $0.0113$--$0.0127$.
    These fits improve the flux field but do not reproduce
    the complete high-column-density distribution.
    }
    \label{tab:lls_parameters}
\end{table*}

\subsection{Flux skewers and implications}
\label{app:LLS_skewers}

Figure~\ref{fig:lls_skewer} compares the prescriptions along an example sightline. All five extensions reproduce the locations of the principal absorption complexes and much of the weaker forest structure. Differences remain in the widths and edges of saturated troughs and in the depths of individual narrow features. Several strong reference features remain too shallow or too narrow in the models, and no prescription gives the best match to every feature.

The comparison with Fig.~\ref{fig:lls_cddf} is instructive, since the predicted skewers largely overlap, their column-density distributions separate strongly at high $N_{\rm HI}$. This behavior follows from the flux transformation $F=\exp(-\tau)$: pixels with $\tau\gg1$ provide little sensitivity to further increases in optical depth. A field-level flux objective can therefore favor a model that reproduces the appearance of saturated absorption while leaving its underlying neutral-hydrogen columns poorly constrained. Similar effects can be seen in the field level optimization techniques (i.e. Sec. \ref{sec:tardis}) where high density regions are less well constrained than more diffuse structures.

The fitted cold-mixture parameters illustrate this limitation. The two variants have similar baseline painting parameters but very different cold fractions: $f_{\max}=0.021$ for \texttt{coldmix\_ss} and $f_{\max}=2.2\times10^{-5}$ for \texttt{coldmix\_neutral}. These are effective calibration parameters, and their values should not necessarily be interpreted as measurements of the physical cold-gas fraction.

These tests demonstrate that high column density extensions can improve the flux fit within the differentiable framework, with cooling and self-shielding giving the most promising high-column tail among the prescriptions considered. Recovering the full absorber population will require a calibration that more directly constrains column densities or absorber incidence (i.e. higher resolution spectra and/or larger survey volume). Moreover, the optical-depth calculation used here retains the Doppler core and reproducing the full DLA damping wings requires a Voigt-profile extension.

%%%%%%%%%%%%%%%%%%%%%%%%%%%%%%%%%%%%%%%%%%%%%%%%%%

% Don't change these lines
\bsp	% typesetting comment
\label{lastpage}
\end{document}